\documentclass[11pt,a4paper]{article}
\usepackage{jheppub}
\makeatletter
\renewcommand{\@fpheader}{}
\makeatother
\usepackage[T1]{fontenc}
\usepackage{lmodern}
\usepackage{mathtools,mathrsfs,amsthm,microtype}

\numberwithin{equation}{section}
\newtheorem{theorem}{Theorem}[section]
\newtheorem{proposition}[theorem]{Proposition}
\newtheorem{lemma}[theorem]{Lemma}
\newtheorem{corollary}[theorem]{Corollary}
\theoremstyle{definition}

\theoremstyle{remark}

\newcommand{\ZZ}{\mathbb Z}
\newcommand{\QQ}{\mathbb Q}
\newcommand{\CC}{\mathbb C}
\newcommand{\RR}{\mathbb R}
\newcommand{\FF}{\mathbb F}

\newcommand{\kk}{\mathbb F_2}
\newcommand{\MM}{\mathcal M}
\newcommand{\KK}{\mathcal K}
\newcommand{\Eprod}{\mathscr E}
\newcommand{\Dprod}{\mathscr D}
\newcommand{\dd}{\mathrm d}
\DeclareMathOperator{\CT}{CT}
\DeclareMathOperator{\Pf}{Pf}
\DeclareMathOperator{\Gal}{Gal}
\DeclareMathOperator{\Tr}{Tr}
\DeclareMathOperator{\ord}{ord}
\DeclareMathOperator{\trdeg}{trdeg}
\DeclareMathOperator{\wt}{wt}
\DeclareMathOperator{\Mer}{Mer}
\DeclareMathOperator{\pole}{pole}
\DeclareMathOperator{\Span}{span}
\DeclareMathOperator{\lcm}{lcm}
\allowdisplaybreaks[1]
\title{Differential Transcendence and Non-Holonomicity of the Three-Dimensional Ising Model}
\author[a]{Jinzheng Li,}
\author[b]{Yuqi Li,}
\author[c]{Yidi Qi,}
\author[d,e]{and Hao-Yu Sun}
\affiliation[a]{Particle Theory and Cosmology Group, Center for Theoretical Physics of the Universe, Institute for Basic Science, Daejeon 34126, Republic of Korea}
\affiliation[b]{C. N. Yang Institute for Theoretical Physics, Stony Brook University, Stony Brook, New York 11794, USA}
\affiliation[c]{John A. Paulson School of Engineering and Applied Sciences, Harvard University, Cambridge, MA, USA}
\affiliation[d]{Weinberg Institute, The University of Texas at Austin, 2515 Speedway, C1600, Austin, Texas 78712, USA}
\affiliation[e]{SpaceX, USA}
\emailAdd{jinzhengli@ibs.re.kr}
\emailAdd{yuqi.li@stonybrook.edu}
\emailAdd{yidi\_qi@seas.harvard.edu}
\emailAdd{hkdavidsun@utexas.edu}
\hypersetup{pdfauthor={Jinzheng Li, Yuqi Li, Yidi Qi, Hao-Yu Sun}}
\hypersetup{pdftitle={Differential Transcendence and Non-Holonomicity of the Three-Dimensional Ising Model},pdfkeywords={Ising model, differential algebra, lattice statistical physics}}
\abstract{\ignorespaces
We establish differential-algebraic obstructions for the zero-field nearest-neighbor Ising
model on the simple cubic lattice. For equal transverse couplings, cyclotomic poles exclude
algebraic PDEs in squared hyperbolic-tangent coordinates at high temperature, and extremal droplets
exclude algebraic ODEs in the transverse Boltzmann variable at low temperature. Both
obstructions hold for the reduced and full pressures and their exponentials over rational
function fields. At isotropic high temperature, reduction modulo two and a cyclic Igusa
tower establish non-holonomicity of both partition functions per site. Over the rational
function field, the internal energy and its first derivative are algebraically independent,
as are each pressure and its first two derivatives. Both pressures, both partition functions,
the energy and the reduced pressure derivative are individually algebraically transcendental
over globally meromorphic functions. D-finiteness of the isotropic pressures remains open.\unskip}

\begin{document}
\setcounter{tocdepth}{2}
\let\originaltableofcontents\tableofcontents
\renewcommand{\tableofcontents}{\begingroup\small\originaltableofcontents\endgroup}
\maketitle
\raggedbottom

\section{Introduction}\label{sec:introduction}

What differential equations can the thermodynamic functions of the zero-field, nearest-neighbor Ising model on the simple cubic lattice satisfy? We address this question for the pressure, the partition function per site, and certain derivatives of the pressure. The pressure is the thermodynamic limit of the logarithm of the partition function divided by the number of sites. Exponentiating the pressure gives the partition function per site. Their differential classes must be determined separately because exponentiation need not preserve satisfaction of a linear differential equation with polynomial coefficients. Derivatives of the pressure with respect to the dimensionless couplings give bond correlations and, upon further differentiation, their connected fluctuations. We study the local expansions at high and low temperature, where an algebraic differential equation would impose an identity on the entire thermodynamic series.

The square-lattice solution provides the natural point of reference. After Ising's solution of the chain \cite{ising} and Peierls's argument for low-temperature ordering \cite{peierls}, Kramers and Wannier developed transfer-matrix and duality methods \cite{kramerswannier}, leading to Onsager's exact zero-field free energy \cite{onsager} and the formulations of Kaufman and of Kac and Ward \cite{kaufman,kacward}; see also refs.~\cite{baxter,mccoymaillard}. For the simple cubic lattice an accepted closed-form zero-field free energy remains elusive \cite{viswanathan2022}. Wegner's duality relates the model to a lattice gauge theory \cite{wegner}. The critical regime is now accessible through high-precision Monte Carlo simulations \cite{ferrenberg2018}, conformal bootstrap calculations \cite{elshowk2012,kos2016,chang2025}, certified bootstrap bounds under stated spectral assumptions \cite{reehorst2026}, and studies of critical couplings and symmetry-twisted partition-function ratios \cite{yuan2026,qiu2026,matos2026}. Our question is complementary: we study the functional dependence on the microscopic couplings near the high- and low-temperature expansion points.

Series expansions provide a particularly direct approach to this question. The high-temperature expansion sums even subgraphs; the low-temperature expansion sums domain walls bounding reversed-spin regions \cite{friedli}. Low-temperature graph enumerations, high-temperature susceptibility expansions and finite-lattice methods \cite{sykes1965,sykes1972,sykes1973,guttmannenting1993,bhanot1992,arisue2003,arisue2004} have yielded extensive data, including free-energy coefficients through order 50 in the inverse temperature. Higher susceptibility series provide information on magnetic response \cite{butera2012}. Rather than comparing a proposed expression with finitely many coefficients, we derive all-order restrictions on its differential and algebraic class.

A germ $h(z)$ is \emph{D-finite}, or \emph{holonomic}, over $\CC(z)$ if its derivatives span a finite-dimensional vector space over $\CC(z)$ \cite{stanley}. Equivalently, a nonzero finite-order homogeneous linear differential operator with polynomial coefficients in $z$ annihilates it. The germ is \emph{differentially algebraic} if it satisfies a polynomial relation among finitely many derivatives, with the function itself counted as the derivative of order zero,
\[
 Q\bigl(h,h',\ldots,h^{(m)}\bigr)=0
 \quad\text{for some }m\ge0
 \text{ and }0\ne Q\in\CC(z)[Y_0,\ldots,Y_m].
\]
Differential transcendence excludes all such relations. With two independent variables we consider polynomial relations among finitely many mixed derivatives over the rational function field in those variables. For the multivariate D-finite framework see ref.~\cite{lipshitz1989}, and for differential algebra and classical examples of differential transcendence see refs.~\cite{kolchin,rubel}.

The mathematical statements of this paper have been formalized in Lean~4 using MerLean \cite{ren2026merlean}, except for the explicit low-order coefficient enumeration in \eqref{lt:eq:small} and the accompanying enumeration paragraph. This formalization provides additional machine-checked support for the stated results; it verifies the mathematical statements rather than the written proofs line by line. The repository for the Lean formalization evidence is \url{https://github.com/DavetheSlayer/3d-ising-formalization-evidence}.

We organize the results around three physically distinct expansions.

\paragraph{Anisotropic high temperature.}
With an independent longitudinal coupling and two equal transverse couplings, the decoupled limit consists of independent chains. In $q=\tanh^2 K_1$, $u=\tanh^2 K_\perp$, retaining $q$ exactly exposes resonances of longitudinal propagation in the coefficients of the transverse expansion. This approach is related to the inversion and symmetry relations of Jaekel and Maillard \cite{jaekel1982,jaekel1983,jaekel1985}, the analysis of Hansel, Maillard, Oitmaa and Velgakis \cite{hansel}, the solvability tests of Guttmann and Enting and of Guttmann \cite{guttmannenting,guttmann2000,viswanathan2022}, and Rechnitzer's use of cyclotomic poles in anisotropic generating functions \cite{rechnitzer2003,rechnitzer}. Tu establishes the first cyclotomic poles for arbitrary positive transverse weight ratios and derives multivariate and generic one-variable non-D-finiteness, including generic physical temperature paths \cite{tu2026}. The pole mechanism is shared; Tu treats a broader class of transverse weightings and generic rays. Our Theorem~\ref{aniso:main} excludes nonlinear as well as linear algebraic differential relations in the equal-transverse family: every finite family of distinct mixed derivatives (including order zero) of each of the reduced and full pressures and their exponentials is algebraically independent over $\CC(q,u)$. The first nonzero linearization of a hypothetical relation, together with the unbounded number of primitive roots at successive resonances, gives the contradiction. Corollary~\ref{aniso:slice} also treats fixed transcendental longitudinal parameters. These results do not specialize directly to the isotropic diagonal.

\paragraph{Anisotropic low temperature.}
For ferromagnetic couplings and plus boundary conditions, the same anisotropy assigns independent weights to the longitudinal and transverse broken bonds. The maximal longitudinal degree at fixed transverse boundary cost is attained by a balanced rectangular droplet in a single transverse plane. Its contribution survives the logarithm of the partition function. Theorem~\ref{lt:thm:main} uses the resulting quadratic degree growth to exclude algebraic ordinary differential equations in the transverse Boltzmann variable; Corollaries~\ref{lt:cor:thermo} and \ref{lt:cor:slices} extend the result to other observables and transcendental fixed longitudinal parameters. This argument is related to the droplet and arithmetic-growth obstructions of Luo and Tian at nonzero magnetic field \cite{luotian2026a,luotian2026b}, but here the independent weight measures broken bonds rather than droplet volume. Connected even subgraphs and contour cluster expansions \cite{koteckypreiss,ueltschi,fernandezprocacci} identify the formal series with analytic thermodynamic germs on explicit domains; for complementary and improved analyticity results see refs.~\cite{ott2020,ottlow2020,nguyen2026}.

\paragraph{Isotropic high temperature.}
When the couplings are identified, the transverse coefficients combine and the pole argument no longer suffices. A different structure becomes visible in the integral series of the normalized partition function per site $G(z)$, where $z=\tanh(\beta J)$ and $J\ne0$. The finite-particle contributions to the square-lattice susceptibility illustrate the importance of distinguishing observables: they are D-finite, admit diagonal representations, and their singularities motivate a natural-boundary conjecture for the full susceptibility \cite{nickel1999,nickel2000,orrick2001,bostan2013}; arithmetic reductions also probe the full series \cite{guttmannmaillard2015,guttmannetal2016}. General arithmetic restrictions on differentially algebraic series are studied in refs.~\cite{sibuyasperber,krattenthaler2026}. For the cubic model, reduction modulo two converts the even-subgraph polynomial to a determinant and links the thermodynamic unit to a lattice-walk Mahler measure. Its normalized Hasse derivatives generate a rational base change of the cyclic Igusa tower, with unbounded finite-level degrees. This gives non-holonomicity of the normalized and full partition functions per site (Theorem~\ref{thm:nonhol}). A stronger weighted-growth estimate gives algebraic independence of the energy and its first derivative; logarithmic separation extends this to each pressure and its first two derivatives (Theorem~\ref{thm:indep}). Theorem~\ref{thm:mer} establishes an additional individual algebraic obstruction over the field of functions meromorphic on the entire complex plane for the two pressures, their exponentials, the energy and the reduced pressure derivative. Whether the isotropic pressure is D-finite remains open.

The conclusions apply to representations that entail the specified differential or algebraic properties, not to all possible exact representations. Computational complexity results address families of partition-function problems \cite{istrail2000}, and the Grassmann sign obstruction of ref.~\cite{nw} concerns a particular bilinear construction. Grassmann loop and surface expansions \cite{gattringer1999} and higher-genus Pfaffian formulas \cite{regge2000} are exact reformulations whose thermodynamic reduction to a fixed-size Gaussian formula requires a separate argument. Exact solutions at special imaginary couplings \cite{wanghazzard2023} concern a different regime. The conjectures of Z.-D.~Zhang \cite{zhang2007} were challenged in refs.~\cite{wumccoy2008,perk2009,perk2012}, while the separate proposal of D.~Zhang \cite{dzhang2021} prompted a comment and reply \cite{perk2023,dzhang2023}. Recent proposals include a spinless-fermion construction \cite{zhangfermions2025} and an approximate transfer-matrix treatment \cite{szasz2026}. Section~\ref{sec:discussion} specifies the constraints imposed by our theorems and the questions left open. An exact solution of the three-dimensional Ising model based on an arithmetic construction will be presented in a separate work \cite{li2026arithmeticconstruction}.
\section{The anisotropic model at high temperature}\label{aniso:section}

\subsection{High-temperature expansion and the decoupled-chain limit}

We study the high-temperature germ of the zero-field nearest-neighbor Ising model on the simple cubic lattice, with equal couplings in the two transverse directions and an independent longitudinal coupling. Setting the transverse coupling to zero leaves independent longitudinal chains. We expand away from this limit while retaining the full dependence on the longitudinal coupling. The resulting transverse coefficients reveal the poles used below.

Let $K_i=\beta J_i$ denote the dimensionless nearest-neighbor couplings along the three coordinate directions, and put $x_i=\tanh K_i$. For a finite subgraph $X$ of the simple cubic lattice, write $E_i(X)$ for its edges in direction $i$. Expanding the bond factors and summing over spins removes any bond set with odd incidence at a site, because an odd power of that spin sums to zero. The surviving even subgraphs, which may contain intersecting loops, define the high-temperature polynomial
\begin{equation}\label{eq:general-high-temperature}
 \begin{aligned}
 D_X(x_1,x_2,x_3)
 &=\sum_{\substack{A\subseteq E(X)\\\partial A=\varnothing}}
       \prod_{i=1}^3x_i^{|A\cap E_i(X)|},\\
 \partial A&=\{v\in V(X):\deg_A(v)\text{ is odd}\},
 \end{aligned}
\end{equation}
and the finite spin partition sum takes the form
\begin{equation}\label{eq:spin-normalization}
 \mathfrak Z_X(K_1,K_2,K_3)
 =2^{|V(X)|}\prod_{i=1}^3(\cosh K_i)^{|E_i(X)|}
     D_X(x_1,x_2,x_3).
\end{equation}
This is the standard high-temperature expansion of section~3.7, eq.~(3.45) of ref.~\cite{friedli}.

Every even edge set crosses each coordinate cut an even number of times. Hence \eqref{eq:general-high-temperature} is even in each activity. Setting $t_i=x_i^2$, we define the reduced pressure by the free-box limit
\begin{equation}\label{eq:general-reduced-pressure}
 f(t_1,t_2,t_3)
 =\lim_{L\to\infty}\frac{1}{L^3}
       \log D_{[L]^3}(\sqrt{t_1},\sqrt{t_2},\sqrt{t_3}),
\end{equation}
where the logarithm vanishes at the origin and evenness makes the expression independent of the square roots. Taking the logarithm selects contributions with connected support. At any fixed order there are finitely many translation classes of such supports, and their placement counts per unit volume converge. Lemma~\ref{aniso:analytic} further establishes local uniform convergence in the high-temperature polydisc.

For equal transverse couplings, we take direction $1$ to be longitudinal and directions $2$ and $3$ to be transverse, and set
\begin{equation}\label{eq:anisotropic-definitions}
 \begin{aligned}
 q&=t_1,\qquad u=t_2=t_3,\\
 \mathscr F(q,u)&=f(q,u,u),\qquad
 \mathscr G(q,u)=e^{\mathscr F(q,u)},\\
 \mathscr P(q,u)&=\log2-\frac12\log(1-q)-\log(1-u)+\mathscr F(q,u),\\
 \mathscr Z(q,u)&=e^{\mathscr P(q,u)}
   =\frac{2\mathscr G(q,u)}{(1-q)^{1/2}(1-u)}.
 \end{aligned}
\end{equation}
Here $\mathscr P$ is the dimensionless pressure, and its exponential $\mathscr Z$ is the thermodynamic limit obtained by raising the spin partition sum to the reciprocal of the box volume. The terms added to $\mathscr F$ restore the spin entropy at zero coupling and the bond factors in \eqref{eq:spin-normalization}. At $u=0$ the longitudinal chains have no nonempty even edge sets in a free box, so $\mathscr F$ vanishes. Its transverse expansion is
\begin{equation}\label{eq:anisotropic-coefficient-expansion}
 \mathscr F(q,u)=\sum_{n\ge1}T_n(q)u^n,
 \qquad T_n(q)\in\QQ(q),
\end{equation}
with $T_n(q)$ summing, at each fixed transverse order, contributions of arbitrarily large longitudinal extent. Lemma~\ref{aniso:rationality} obtains these rational coefficients from a four-box difference of the logarithms of the vacuum eigenvalues of the finite transverse transfer matrices.

\subsection{Differential transcendence of the thermodynamic functions}

We consider polynomial relations among finitely many mixed derivatives in the independent variables $q$ and $u$. The Euler operator $\delta=u\partial_u$ preserves transverse order, so it is suited to the expansion in \eqref{eq:anisotropic-coefficient-expansion}. Its iterates and the ordinary $u$-derivatives are related by an invertible triangular change over $\CC(q,u)$: for $a\ge0$, $\delta^a=\sum_{k=0}^a S(a,k)u^k\partial_u^k$, where $S(a,k)$ are the Stirling numbers of the second kind. This follows by induction from the product rule and $S(a+1,k)=kS(a,k)+S(a,k-1)$, starting with $S(0,0)=1$; the diagonal coefficient is $u^a\ne0$ in $\CC(q,u)$.

\begin{theorem}[Anisotropic differential transcendence]\label{aniso:main}
Let the four thermodynamic functions be given by \eqref{eq:anisotropic-definitions}.
For each \(A,B\ge0\) and each
\(h\in\{\mathscr F,\mathscr P,\mathscr G,\mathscr Z\}\), the functions
\[
 \bigl\{(u\partial_u)^a\partial_q^b h:0\le a\le A,\ 0\le b\le B\bigr\}
\]
are algebraically independent over \(\CC(q,u)\).
These assertions concern high-temperature germs, which are holomorphic
for \(|q|,|u|<121/10000\).
\end{theorem}

For each function, every finite family of distinct mixed Euler derivatives lies in a rectangle of the form appearing in the theorem. By the triangular change of derivatives, the same independence holds for ordinary mixed derivatives. The result therefore excludes every finite-order algebraic partial differential equation over $\CC(q,u)$, including linear equations. Section~\ref{aniso:pole-argument} first proves the result for $\mathscr F$ using poles in its rational transverse coefficients. It then uses Lemma~\ref{aniso:jet-growth} to transfer the obstruction to $\mathscr P$, $\mathscr G$ and $\mathscr Z$ by comparing the growth of their mixed-jet fields.

The rational coefficients also permit the longitudinal variable to be fixed at any transcendental value. The resulting ordinary differential statement in $u$ holds formally, independently of convergence.

\begin{corollary}[Transcendental longitudinal specializations]\label{aniso:slice}
For every transcendental \(q_0\in\CC\), the formal series
\[
 \mathscr F(q_0,u)=\sum_{n\ge1}T_n(q_0)u^n
\]
satisfies no nonzero algebraic ordinary differential equation over \(\CC(u)\).
Whenever \(|q_0|<121/10000\), this series defines a convergent specialization of the thermodynamic
germ; in particular, the conclusion applies at
\(q_0=\tanh^2(1/10)\).
\end{corollary}

Before specialization, the monomials in a putative ordinary differential equation are linearly independent by Theorem~\ref{aniso:main}. As shown in Section~\ref{aniso:pole-argument}, their coefficient matrix therefore has a nonzero finite minor in $\QQ(q)$. No nonzero rational function over $\QQ$ has a zero or pole at a transcendental $q_0$, so the minor remains nonzero after specialization, even when the equation has arbitrary complex coefficients. Lemma~\ref{aniso:analytic} supplies the analytic realization within its stated domain. This fixed-slice statement does not address equal varying couplings, which are treated separately in Section~\ref{sec:isotropic}.

\subsection{Longitudinal resonances and cyclotomic poles}

The transfer matrix propagates even sets of occupied longitudinal bonds between transverse layers. At zero transverse coupling the empty set is the vacuum state, and a state with $2h$ occupied bonds has eigenvalue $q^h$. Summing over longitudinal propagation lengths gives denominators of the form $1/(1-q^h)$. At a root of unity a nonempty state can have the same eigenvalue as the vacuum. Since the pressure sums connected contributions, one must still determine whether the pole survives that sum.

Proposition~\ref{aniso:first-pole} locates and proves nonvanishing of the first pole. For every $r\ge2$ and every primitive $r$th root of unity $\zeta$,
\begin{equation}\label{eq:intro-first-poles}
 \begin{gathered}
 T_n(q)\text{ is regular at }\zeta\quad(n<2r-1),\\
 T_{2r-1}(q)\text{ has a nonzero simple pole at }\zeta.
 \end{gathered}
\end{equation}

The first contribution from a vacuum resonance creates $2r$ occupied longitudinal bonds and then removes them. In the connected resonant normal form, each term in either minimum-order transition is supported on a tree with $2r$ vertices, all of odd degree. Lemma~\ref{aniso:residue-formula} expresses the finite-section residue as a sum over pairs of such trees, including different trees on the same vertex set. At the principal root $\zeta_r=e^{2\pi i/r}$ the tree amplitudes have a common sign, so their products are positive. An explicit allowed tree contributes a strictly positive product to the bulk sum, and the first pole therefore survives the bulk limit. Because $T_{2r-1}$ is rational over $\QQ$, Galois conjugation carries nonvanishing to every primitive $r$th root.

These poles belong to individual transverse coefficients at complex longitudinal coupling, not to a claimed global continuation of the thermodynamic pressure. Lemma~\ref{aniso:analytic} supplies the separate analytic realization near zero coupling. The reason that these poles exclude a differential relation of arbitrary finite order is the linearization argument below.

Reference~\cite{tu2026} also proves a simple first pole and its noncancellation through resonant trees. The linearization in Section~\ref{aniso:pole-argument} makes this mechanism an obstruction to nonlinear algebraic partial differential equations in the equal-transverse model of Theorem~\ref{aniso:main}.

\subsection{Differential transcendence from cyclotomic poles}
\label{aniso:pole-argument}

For the high-temperature series \(\mathscr F(q,u)\), set
\(\delta=u\partial_u\). Both \(\delta\) and \(\partial_q\) preserve
\(u\)-adic order, so the first nonzero linearization of a hypothetical
differential relation can be used to compare a single new coefficient \(T_n\)
with earlier ones. At the first pole identified in
Proposition~\ref{aniso:first-pole}, those earlier coefficients are regular.

\begin{proof}[Proof of Theorem~\ref{aniso:main} for \(\mathscr F\)]
Suppose that a nonzero relation exists. After clearing denominators, choose a
polynomial
\[
 P\in\CC[q,u][Y_{ab}]
\]
of minimal total degree in its finitely many jet variables satisfying
\(P((\delta^a\partial_q^b\mathscr F)_{a,b})=0\). This degree is necessarily
positive; in characteristic zero, any nonconstant polynomial possesses a
nonzero partial derivative, and every nonzero polynomial partial derivative of
\(P\) must evaluate to a nonzero series at the jets, lest its vanishing produce
a relation of smaller total degree.

Let \(\lambda\) denote the least \(u\)-order among the nonzero evaluated
partial derivatives, and set
\[
 d_{ab}(q)=[u^\lambda]
 \frac{\partial P}{\partial Y_{ab}}
          ((\delta^a\partial_q^b\mathscr F)_{a,b}).
\]
At least one \(d_{ab}\) is nonzero, and each belongs to \(\CC(q)\)
independently of \(n\). For \(n>\lambda\), write
\(\Phi_n=\sum_{j<n}T_j(q)u^j\) and
\(\Psi_n=\mathscr F-\Phi_n=O(u^n)\).
Expanding in a Taylor series in the jet variables gives
\[
 0=P(\operatorname{jet}\Phi_n)
   +\sum_{a,b}P_{Y_{ab}}(\operatorname{jet}\Phi_n)
                 \delta^a\partial_q^b\Psi_n+O(u^{2n}).
\]
Since the partial derivatives contain no terms below \(u^\lambda\) and have
coefficients \(d_{ab}\) at that order, extracting the coefficient of
\(u^{n+\lambda}\) (with \(n+\lambda<2n\)) yields
\begin{equation}\label{aniso:linearized-recurrence}
 \sum_{a,b}d_{ab}(q)n^aT_n^{(b)}(q)=H_n(q).
\end{equation}
Here \(H_n\) is a polynomial over \(\CC[q]\) in the \(q\)-derivatives of the
earlier coefficients \(T_j\), \(j<n\), while coefficients of the tail beyond
\(T_n\) multiply gradient coefficients below order \(\lambda\) and therefore
vanish.

Now take \(n=2r-1>\lambda\) and let \(\zeta\) be a primitive \(r\)-th root of
unity. By Proposition~\ref{aniso:first-pole}, all earlier coefficients, their
derivatives, \(H_n\), and the functions \(d_{ab}\) are regular at \(\zeta\).
Set
\[
 J=\max\{b:d_{ab}\ne0\text{ for some }a\},\qquad
 B_J(n,q)=\sum_a d_{aJ}(q)n^a.
\]
Because \(T_n=c_\zeta(q-\zeta)^{-1}+O(1)\) with \(c_\zeta\ne0\), its \(J\)-th
derivative has leading term \((-1)^JJ!c_\zeta(q-\zeta)^{-J-1}\), a pole order
attained by no lower derivative. Equation~\eqref{aniso:linearized-recurrence}
therefore forces
\[
 B_J(2r-1,\zeta)=0
\]
at every primitive \(r\)-th root of unity, including the case \(J=0\).

Choosing a fixed reduced common denominator for the \(d_{aJ}\), write
\(B_J(n,q)=N(n,q)/D(q)\) with \(N\in\CC[n,q]\) nonzero. Its degree in \(q\)
admits a fixed upper bound \(\Delta\), independent of \(n\), and only finitely
many values of \(n\) can make \(N(n,q)\) vanish identically as a polynomial in
\(q\). Selecting \(r\) so that \(2r-1\) avoids these values and
\(\varphi(r)>\Delta\), we obtain a nonzero polynomial \(N(2r-1,q)\) of degree
at most \(\Delta\) that vanishes at all \(\varphi(r)\) primitive roots, a
contradiction.
\end{proof}

To extend the result from the reduced pressure to the other functions in
Section~\ref{aniso:section}, we compare their fields of derivatives. Restoring
the bond normalization or passing from a pressure to its exponential changes
how the derivatives enter a proposed relation. The following finite-jet bound
quantifies the growth permitted by a single partial differential relation.

\begin{lemma}[Growth of a dependent jet field]\label{aniso:jet-growth}
Let \(K=\CC(q,u)\) be equipped with the commuting derivations
\(\delta=u\partial_u\) and \(\partial_q\). For an element \(h\) of a
differential field extension, set
\[
 J_N(h)=\{\delta^a\partial_q^bh:a+b\le N\}.
\]
If \(h\) satisfies a nonzero algebraic partial differential equation over
\(K\), then
\[
 \operatorname{trdeg}_K K(J_N(h))=O(N),
\]
whereas if it satisfies none, this transcendence degree equals
\((N+1)(N+2)/2\).
\end{lemma}
\begin{proof}
In the absence of a relation, algebraic independence makes the
transcendence degree equal to the size of the finite jet set. To bound it
in the presence of a relation, order the indices \((a,b)\) by total order and then
lexicographically, forming a translation-compatible orderly ranking. Choose a
vanishing polynomial with minimal leader index \(\alpha\) and, subject to this,
minimal degree in its leader; its initial and separant both have nonzero
evaluations, since the vanishing of either would violate one of these
minimality conditions.

The chosen equation renders the leader jet algebraic over the lower-ranked
jets. For every nonzero derivative index \(\beta\), differentiating the
relation yields
\[
 S(h)\,\delta^{\alpha_1+\beta_1}
          \partial_q^{\alpha_2+\beta_2}h+R_\beta=0,
 \qquad S(h)\ne0,
\]
where \(R_\beta\) involves only lower-ranked jets. Consequently, all subsequent
jets in the cone \(\alpha+\mathbb N^2\) are rational functions of lower-ranked
jets, and by induction they are algebraic over the jets lying outside this
cone; the initial leader itself need only be algebraic over that field.

For any jet of order at most \(N\), this induction appeals only to jets of
order at most \(N\). Outside the cone, the indices satisfy \(a<\alpha_1\) or
\(b<\alpha_2\), and at most \((\alpha_1+\alpha_2)(N+1)\) such indices satisfy
\(a+b\le N\). Because algebraic extensions do not increase transcendence
degree, the bound follows.
\end{proof}

\begin{proof}[Completion of the proof of Theorem~\ref{aniso:main}]
The difference between the reduced and full pressures is known explicitly.
Write
\[
 h_0=\log2-\frac12\log(1-q)-\log(1-u),\qquad
 \mathscr P=\mathscr F+h_0.
\]
Every positive-order mixed jet of \(h_0\) lies in \(K\). Were \(\mathscr P\)
to satisfy a differential relation, Lemma~\ref{aniso:jet-growth} would imply
\[
 \operatorname{trdeg}_K K(J_N(\mathscr F))
 \le\operatorname{trdeg}_K K(J_N(\mathscr P))+1=O(N),
\]
contradicting the quadratic count already established for \(\mathscr F\).

Likewise, every positive-order jet of \(\log\mathscr G=\mathscr F\) is a
rational function of \(\mathscr G\) and its jets of no greater order, and the
same holds for \(\mathscr F=\log\mathscr Z-h_0\) because the positive-order
jets of \(h_0\) are rational. A differential relation for either \(\mathscr G\)
or \(\mathscr Z\) would therefore yield the same \(O(N)+1\) bound for the jets
of \(\mathscr F\), again producing a contradiction. The analytic assertion
follows from Lemma~\ref{aniso:analytic}.
\end{proof}

\begin{proof}[Proof of Corollary~\ref{aniso:slice}]
Every \(T_n\in\QQ(q)\) is defined at a transcendental \(q_0\). Work first
with the formal specialization, for which this condition alone suffices.
After denominators are cleared, any hypothetical ordinary differential
equation for \(\mathscr F(q_0,u)\) takes the form of a complex linear relation
among a finite set of distinct monomials
\[
 \mu=u^i\prod_a(\delta^a\mathscr F)^{e_a}.
\]
By Theorem~\ref{aniso:main}, these monomials are linearly independent over
\(\CC(q)\) prior to specialization. The matrix whose rows are indexed by
\(N\ge0\), whose columns are indexed by these monomials, and whose entries are
\([u^N]\mu\) has entries in \(\QQ(q)\), and therefore admits a nonzero square
minor \(\Delta(q)\in\QQ(q)\) of full column size; in particular, the row
\(N=0\) is retained to accommodate the constant monomial.

Because coefficient extraction in any fixed row involves only finitely many
\(T_n\), it commutes with specialization at \(q_0\). A nonzero rational
function over \(\QQ\) can neither vanish nor have a pole at a transcendental
number, whence \(\Delta(q_0)\ne0\); this rules out the proposed relation even
when its coefficients are arbitrary complex numbers. Ordinary derivatives and
Euler derivatives are interconverted triangularly over \(\CC(u)\).

For the stated real example, were \(\tanh(1/10)\) algebraic, then
\[
 e^{1/5}=\frac{1+\tanh(1/10)}{1-\tanh(1/10)}
\]
would also be algebraic, contradicting the Hermite--Lindemann theorem
\cite{steinbergredheffer}. Its square is therefore transcendental as well, and
satisfies \(\tanh^2(1/10)<1/100<121/10000\); Lemma~\ref{aniso:analytic}
supplies the convergent thermodynamic interpretation.
\end{proof}
\section{The anisotropic model at low temperature}\label{lt:section}

\subsection{Low-temperature expansion and droplet energies}

At low temperature, plus boundary conditions select the all-plus ground state of the zero-field model. Reversing a finite set of spins costs twice the exchange energy of each bond crossing its boundary, so the resulting Peierls contours \cite{peierls,friedli} carry different weights according to the orientation of their faces.

For ferromagnetic couplings in the equal-transverse family, put $K_1=K_x>0$ and $K_2=K_3=K_\perp>0$. The expansion uses the longitudinal and transverse variables
\begin{equation}\label{lt:eq:variables}
 Q=e^{-4K_x},\qquad V=e^{-4K_\perp},\qquad
 \delta_{\mathrm{LT}}=V\partial_V.
\end{equation}
The formal analysis treats $Q$ and $V$ as independent, holding $Q$ fixed under $\delta_{\mathrm{LT}}$. On $\Lambda_L=\{1,\ldots,L\}^3$ with all exterior spins fixed to plus, divide the finite partition sum by its all-plus ground-state contribution and denote the resulting polynomial by $\Xi_L(Q,V)$. The reduced pressure is
\begin{equation}\label{lt:eq:pressure}
 \mathscr F_{\mathrm{LT}}(Q,V)
 =\lim_{L\to\infty}L^{-3}\log\Xi_L(Q,V),
 \qquad \log\Xi_L(0,0)=0.
\end{equation}
Restoring the ground-state contribution gives
\begin{equation}\label{lt:eq:normalizations}
 \begin{aligned}
 \mathscr G_{\mathrm{LT}}&=e^{\mathscr F_{\mathrm{LT}}},\\
 \mathscr P_{\mathrm{LT}}
 &=-\frac14\log Q-\frac12\log V+\mathscr F_{\mathrm{LT}},\\
 \mathscr Z_{\mathrm{LT}}&=e^{\mathscr P_{\mathrm{LT}}}
 =Q^{-1/4}V^{-1/2}\mathscr G_{\mathrm{LT}}.
 \end{aligned}
\end{equation}

The reduced pressure and its exponential are holomorphic at $(Q,V)=(0,0)$. The full pressure and partition function per site instead require compatible local branches away from the coordinate axes, chosen to agree with the physical values for positive $Q$ and $V$ in the low-temperature domain \eqref{lt:eq:domain}. The ordered germ is constructed directly from the ground-state expansion; no analytic continuation from the high-temperature regime is needed.

For a set $S\subseteq\Lambda_L$ of minus spins, let $\partial_iS$ denote the direction-$i$ nearest-neighbor bonds with exactly one endpoint in $S$, including bonds to the fixed exterior. Counting the broken bonds separately in the longitudinal and transverse directions gives
\begin{equation}\label{lt:eq:weights}
\begin{aligned}
 A(S)&=\frac{|\partial_xS|}{2},\qquad
 B(S)=\frac{|\partial_yS|+|\partial_zS|}{2},\\
 \Xi_L(Q,V)&=\sum_{S\subseteq\Lambda_L}Q^{A(S)}V^{B(S)}.
\end{aligned}
\end{equation}
On each coordinate line, the occupied sites form intervals, each with one boundary bond at either endpoint. Every directional boundary therefore has even cardinality, and the exponents in \eqref{lt:eq:weights} are integers. A broken direction-$i$ bond changes its Boltzmann factor by $e^{-2K_i}$, giving the stated monomial after division by the all-plus weight. The empty set contributes one.

\subsection{Differential transcendence in the transverse coupling}

As the transverse order increases, the highest longitudinal degree of the pressure coefficient grows quadratically. Its exact value and nonzero leading coefficient give an obstruction to algebraic ordinary differential equations in the transverse variable.

\begin{theorem}[Low-temperature differential transcendence]\label{lt:thm:main}
The coefficientwise limit \eqref{lt:eq:pressure} exists and has the form
\[
\mathscr F_{\mathrm{LT}}(Q,V)=\sum_{m\ge2}A_m(Q)V^m\in\QQ[Q][[V]].
\]
Writing $d(m)=\lfloor m^2/4\rfloor$, one has, for every $m\ge2$,
\begin{equation}\label{lt:eq:degree}
\deg_Q  A_m=d(m),\qquad
[Q^{d(m)}]A_m(Q)=
\begin{cases}1,&m\text{ even},\\2,&m\text{ odd}.\end{cases}
\end{equation}
The limit is locally uniform and holomorphic on
\begin{equation}\label{lt:eq:domain}
|Q|<e^{-24},\qquad |V|<e^{-24}.
\end{equation}
For every $r\ge0$ and every nonzero $P\in\CC(Q,V)[Y_0,\ldots,Y_r]$,
\begin{equation}\label{lt:eq:nonrelation}
P(\mathscr F_{\mathrm{LT}},\delta_{\mathrm{LT}} \mathscr F_{\mathrm{LT}},\ldots,\delta_{\mathrm{LT}}^r \mathscr F_{\mathrm{LT}})\ne0.
\end{equation}
Equivalently, $\mathscr F_{\mathrm{LT}}$ is differentially transcendental in $V$ over $\CC(Q,V)$ for the ordinary derivation $\partial_V$.
\end{theorem}

Proposition~\ref{lt:prop:coefficients} proves the coefficientwise limit and shows that the extremal droplet contribution survives in the pressure. Lemma~\ref{lt:lem:formal} turns the exact degree into the formal obstruction, while the contour expansion in appendix~\ref{lt:analytic} identifies the series with the analytic pressure in the stated domain. The polydisc is a sufficient convergence domain, not a prediction for the phase boundary.

\begin{corollary}\label{lt:cor:thermo}
The normalized partition function per site $\mathscr G_{\mathrm{LT}}=e^{\mathscr F_{\mathrm{LT}}}$, the full partition function per site
\[
\mathscr Z_{\mathrm{LT}}=Q^{-1/4}V^{-1/2}\mathscr G_{\mathrm{LT}},
\]
and the full pressure \eqref{lt:eq:fullpressure} are differentially transcendental in $V$ over $\CC(Q,V)$. The same holds for every $\delta_{\mathrm{LT}}^j \mathscr F_{\mathrm{LT}}$, $j\ge1$, and for the transverse response
\[
\frac{\partial\mathscr P_{\mathrm{LT}}}{\partial K_\perp}
=2-4\delta_{\mathrm{LT}} \mathscr F_{\mathrm{LT}},
\]
where both transverse couplings vary together. In particular all these functions are non-D-finite in $V$ over $\CC(Q,V)$.
\end{corollary}

\begin{corollary}[Transcendental longitudinal parameters]\label{lt:cor:slices}
For every transcendental $Q_0\in\CC$, the formal series $\mathscr F_{\mathrm{LT}}(Q_0,V)$ is differentially transcendental over $\CC(V)$. If $|Q_0|<e^{-24}$, it is the convergent thermodynamic specialization on $|V|<e^{-24}$. The conclusions of Corollary~\ref{lt:cor:thermo} also hold on the corresponding local branches away from the coordinate axes, chosen as above.
\end{corollary}

The proofs in appendix~\ref{lt:consequences} use logarithmic differentiation to transfer the obstruction to the partition functions and a nonzero coefficient minor to retain it at a fixed transcendental $Q_0$. These are ordinary differential statements in $V$. Within the analytic regime, the transverse response is taken at fixed longitudinal coupling, with the two equal transverse couplings varied together.

\subsection{The extremal droplet geometry}\label{lt:geometry}

A reversed-spin droplet filling an $a\times b$ rectangle in a single plane perpendicular to the longitudinal direction has Boltzmann weight $Q^{ab}V^{a+b}$. With the normalizations in \eqref{lt:eq:weights}, the longitudinal exponent is the area and the transverse exponent is the half-perimeter. At transverse order $a+b=m$, the area is largest when the side lengths are as nearly equal as possible. For odd $m$, the two orientations relative to the fixed transverse axes give distinct translation classes; for even $m$, the square gives one.

The transverse broken bonds lie within slices perpendicular to the $x$ direction. We first bound the area of a single slice in terms of its boundary and write $d(m)=\lfloor m^2/4\rfloor$ for the resulting bound at half-boundary size $m$.

\begin{lemma}[Planar area at fixed boundary]\label{lt:lem:planar}
For a nonempty finite set $T\subset\ZZ^2$, let $b(T)=|\partial T|/2$. Then
\[
b(T)\ge2,\qquad |T|\le d(b(T)).
\]
Equality holds exactly for a filled axis-aligned rectangle with side lengths $\lfloor b(T)/2\rfloor$ and $\lceil b(T)/2\rceil$.
\end{lemma}
\begin{proof}
Let $r,s$ be the numbers of distinct coordinate values in the two projections of $T$. Each occupied coordinate line contains at least one interval, and each interval contributes two boundary bonds in the direction of the line. Counting the occupied lines in each direction and bounding the area by the size of the product of the projections gives
\[
b(T)\ge r+s,\qquad |T|\le rs\le d(r+s)\le d(b(T)).
\]
As $d$ is strictly increasing on the integers at least two, equality forces $r+s=b(T)$. It also forces $r,s$ to differ by at most one and $T$ to fill the Cartesian product of its projections. Each occupied line must then contain exactly one interval, so both projections are consecutive intervals. Conversely, each rectangle with the stated side lengths attains equality.
\end{proof}

For transverse half-boundary budgets $a,b\ge2$, the area bound is strictly superadditive:
\begin{equation}\label{lt:eq:strictsuper}
d(a)+d(b)\le d(a+b)-2<d(a+b).
\end{equation}
Indeed, $(a^2+b^2)/4=(a+b)^2/4-ab/2\le(a+b)^2/4-2$, and the left side of \eqref{lt:eq:strictsuper} is an integer.

\begin{lemma}[Three-dimensional bound and equality]\label{lt:lem:droplet}
For every nonempty finite $S\subset\ZZ^3$,
\begin{equation}\label{lt:eq:dropletbound}
A(S)\le |S|\le d(B(S)).
\end{equation}
Equality $A(S)=d(B(S))$ holds exactly for a filled balanced rectangle in a single plane $x=\mathrm{constant}$, with transverse side lengths $\lfloor B(S)/2\rfloor$ and $\lceil B(S)/2\rceil$.
\end{lemma}
\begin{proof}
Each occupied interval on an $x$-parallel line contains at least one site of $S$, so the interval count $A(S)$ is at most $|S|$. The transverse boundary can be counted slice by slice. For each nonempty slice
\[
T_j=\{(y,z):(j,y,z)\in S\},\qquad b_j=|\partial T_j|/2,
\]
one has $b_j\ge2$ and $B(S)=\sum_jb_j$. Lemma~\ref{lt:lem:planar} gives
\[
A(S)\le |S|=\sum_j|T_j|\le\sum_jd(b_j)\le d\Bigl(\sum_jb_j\Bigr).
\]
With at least two nonempty slices, \eqref{lt:eq:strictsuper} makes the final inequality strict. Equality therefore forces $S$ into one slice, where each occupied $x$-parallel line contains one site and $A(S)=|S|$. The planar equality condition gives the stated rectangle. The bound applies to disconnected sets as well.
\end{proof}

\subsection{The coefficientwise thermodynamic pressure}\label{lt:coefficients}

At fixed transverse order, the connected-set expansion below bounds the size of every contributing cluster. This gives a finite enumeration up to translation and controls the thermodynamic limit coefficient by coefficient. Section~\ref{lt:analytic} will use boundary surfaces to prove convergence of the resulting series.

A polymer $\gamma$ is a nonempty finite nearest-neighbor connected set of sites, with weight
\[
w(\gamma)=Q^{A(\gamma)}V^{B(\gamma)}.
\]
Two polymers are incompatible if they overlap or if a nearest-neighbor bond joins them, so a polymer is incompatible with itself. The connected components of any minus set form a unique compatible collection. Their boundary counts add because no nearest-neighbor bond joins the components. Thus the finite hard-core polymer polynomial is precisely \eqref{lt:eq:weights}.

For an ordered tuple $(\gamma_1,\ldots,\gamma_n)$, repetitions allowed, set $\eta_{ij}=-1$ for incompatible pairs and zero otherwise. Put
\[
\phi(\gamma_1,\ldots,\gamma_n)
=\sum_{\substack{G\text{ connected graph}\\V(G)=\{1,\ldots,n\}}}
\prod_{\{i,j\}\in E(G)}\eta_{ij},\qquad \phi(\gamma_1)=1.
\]
The formal connected-graph identity reads
\begin{equation}\label{lt:eq:mayer}
\log\Xi_L
=\sum_{n\ge1}\frac1{n!}
\sum_{\gamma_1,\ldots,\gamma_n\subseteq\Lambda_L}
\phi(\gamma_1,\ldots,\gamma_n)
Q^{\sum_iA(\gamma_i)}V^{\sum_iB(\gamma_i)}.
\end{equation}
To obtain \eqref{lt:eq:mayer}, write the partition polynomial as a sum over ordered tuples with factor $1/n!$ and pair product $\prod_{i<j}(1+\eta_{ij})$. The product vanishes on incompatible tuples, including repetitions, and the factorial cancels the ordering multiplicity of each compatible collection. Expanding the pair product sums all labeled graphs. The resulting graph weights factor over connected components, so the exponential of the connected-graph sum recovers the partition polynomial. The lower bound $B(\gamma)\ge2$ limits the tuple lengths at every fixed order in $V$. Hence the identity holds formally.

\begin{proposition}\label{lt:prop:coefficients}
The coefficientwise limit \eqref{lt:eq:pressure} exists in $\QQ[Q][[V]]$ and satisfies \eqref{lt:eq:degree}.
\end{proposition}
\begin{proof}
Fix $m\ge2$. A contributing tuple has $n\le m/2$ and $\sum_iB(\gamma_i)=m$. If $\phi\ne0$, its incompatibility graph is connected. Therefore the site union $U=\bigcup_i\gamma_i$ is nearest-neighbor connected. Lemma~\ref{lt:lem:droplet} and \eqref{lt:eq:strictsuper} give
\begin{equation}\label{lt:eq:clustersize}
|U|\le\sum_i|\gamma_i|\le\sum_i d(B(\gamma_i))\le d(m),\qquad
\sum_i A(\gamma_i)\le d(m).
\end{equation}
A connected site set with at most $d(m)$ sites lies in the $\ell^1$ ball of radius $d(m)-1$ around any of its sites. Together with the bound on tuple length, this leaves finitely many contributing ordered tuples up to translation. The union $U$ localizes the support, while the exponents are sums over individual polymer occurrences, including overlaps and repetitions.

For a translation class $C$ of such tuples, let $s_x,s_y,s_z$ be the coordinate spans of its union (the maximum minus the minimum of the corresponding coordinate). Its exact placement count in the cube is
\[
N_L(C)=(L-s_x)_+(L-s_y)_+(L-s_z)_+,
\qquad x_+=\max\{x,0\}.
\]
There is no nonzero translational stabilizer of a finite nonempty support. Grouping \eqref{lt:eq:mayer} into this finite list gives
\[
\frac{[V^m]\log\Xi_L}{L^3}
=\sum_C\frac{N_L(C)}{L^3}\frac{\phi(C)}{n(C)!}
Q^{\sum_i A(\gamma_i)}.
\]
For each $C$, $N_L(C)/L^3\to1$, so the boundary corrections vanish as the box grows. Since the sum contains finitely many translation classes of bounded longitudinal degree, the limit at each transverse order is a polynomial in $Q$. This also gives coefficientwise convergence in the two variables.

If a tuple has at least two occurrences, every $B(\gamma_i)\ge2$ and \eqref{lt:eq:strictsuper} gives
\[
\sum_i A(\gamma_i)\le\sum_i d(B(\gamma_i))<d(m).
\]
Thus $Q^{d(m)}V^m$ can arise only from singleton polymers with $A(\gamma)=d(B(\gamma))$. Lemma~\ref{lt:lem:droplet} identifies them as the balanced rectangles in one transverse plane. Each has connected coefficient one. For $m=2k$ the $k\times k$ rectangle gives one translation class. For $m=2k+1$ the $k\times(k+1)$ and $(k+1)\times k$ rectangles give two classes, since the transverse coordinate directions are fixed. Each class has limiting placement density one, which yields \eqref{lt:eq:degree}.
\end{proof}

The first three transverse coefficients illustrate the result:
\begin{equation}\label{lt:eq:small}
A_2=Q,\qquad A_3=2Q^2,\qquad
A_4=Q-\frac72Q^2+6Q^3+Q^4.
\end{equation}
The enumeration at transverse order four in \eqref{lt:eq:small} also includes contributions below the maximal longitudinal degree. The singleton polymers comprise an $x$-domino, six planar triomino classes, and a planar square. A two-polymer tuple consists of two one-site polymers. Per site there is one repeated-site ordered pair and six ordered nearest-neighbor pairs. Each has connected coefficient $-1$, and division by the factorial $2$ gives the contribution $-7Q^2/2$.

Extremal droplets and cluster subtractions also enter the nonzero-field differential-transcendence results of refs.~\cite{luotian2026a,luotian2026b}. In the zero-field model studied here, the independent weight measures the longitudinal broken-bond count. The sharp bound is controlled by a two-dimensional cross-section of a three-dimensional droplet.

\subsection{Differential transcendence from coefficient degree growth}\label{lt:formal}

The degree formula alone gives the ordinary differential obstruction when the coefficients are polynomials in the independent parameter $Q$. The argument compares the degree of a new transverse coefficient with the largest degree that products of earlier coefficients can reach.

\begin{lemma}\label{lt:lem:formal}
Let $g(Q,V)=\sum_{n\ge2}b_n(Q)V^n\in\CC[Q][[V]]$ with $\deg_Q  b_n=d(n)=\lfloor n^2/4\rfloor$ for every $n\ge2$. Then $g$ is differentially transcendental in $V$ over $\CC(Q,V)$.
\end{lemma}
\begin{proof}
To bound the degree of a product of earlier coefficients, we use the discrete convexity identity
\begin{equation}\label{lt:eq:increments}
d(t)-d(t-1)=\lfloor t/2\rfloor\qquad(t\ge1).
\end{equation}
It implies the following capped bound. If $0\le R\le M$, $0\le m_j\le M$, and $\sum_jm_j\le M+R$, then
\begin{equation}\label{lt:eq:capped}
\sum_jd(m_j)\le d(M)+d(R).
\end{equation}
Indeed, transferring one unit from a smaller positive entry to a larger entry below $M$ never decreases the sum, by \eqref{lt:eq:increments}. Continue until all but at most one positive entry equal $M$. With total at most $M+R$, the resulting sum is bounded by $d(M)+d(R)$, including the endpoint $R=M$ where two entries can reach the cap. For an empty list or $M=0$ the bound is immediate.

Suppose a differential relation exists. After clearing denominators, choose a nonzero relation
\[
P\in\CC[Q,V,Y_0,\ldots,Y_r],\qquad
P(g,\delta_{\mathrm{LT}} g,\ldots,\delta_{\mathrm{LT}}^rg)=0,
\]
of minimum total degree in the $Y_i$ at the given finite order $r$. The degree is positive because a nonzero polynomial in $Q,V$ cannot vanish formally. Let $P_i=\partial P/\partial Y_i$ and
\[
G_i=P_i(g,\delta_{\mathrm{LT}} g,\ldots,\delta_{\mathrm{LT}}^rg).
\]
Characteristic zero guarantees a nonzero $P_i$. Every nonzero $P_i$ has nonzero evaluation, since otherwise it would give a relation of smaller total degree. Thus
\[
h=\min_i\ord_V G_i<\infty,\qquad
g_i(Q)=[V^h]G_i,\qquad L(Q,T)=\sum_i g_i(Q)T^i
\]
define a nonzero polynomial $L\in\CC[Q,T]$. If $b=\deg_Q  L$, its highest $Q$ coefficient is a nonzero polynomial in $T$. Consequently
\begin{equation}\label{lt:eq:nonzeroL}
L(Q,N)\ne0,\qquad \deg_Q L(Q,N)=b
\end{equation}
for every sufficiently large integer $N$. Thus the combined multiplier $L(Q,N)$ retains the fixed longitudinal degree $b$, even if the linearized derivative terms cancel in part.

For an integer $N\ge h+3$, put
\[
H_N=\sum_{2\le n<N}b_n(Q)V^n,\qquad R_N=g-H_N.
\]
Every $\delta_{\mathrm{LT}}^iR_N$ has $V$-order at least $N$. Finite polynomial Taylor expansion in the jet variables gives
\[
0=P(\operatorname{jet}H_N)
+\sum_iP_i(\operatorname{jet}H_N)\delta_{\mathrm{LT}}^iR_N+O(V^{2N}).
\]
Only the jet variables are varied in this expansion; $Q$ and $V$ are held fixed. The truncated gradient agrees with $G_i$ modulo $V^N$, so its coefficients below $h$ vanish and the coefficient at $h$ is $g_i$. In the linear term the Euler derivatives multiply $b_N(Q)$ by powers of $N$. Extracting $V^{N+h}$ therefore gives
\begin{equation}\label{lt:eq:recurrence}
L(Q,N)b_N(Q)=-[V^{N+h}]P(H_N,\delta_{\mathrm{LT}} H_N,\ldots,\delta_{\mathrm{LT}}^rH_N).
\end{equation}
The quadratic remainder contributes nothing because $2N>N+h$. A tail term $b_{N+j}$ with $j>0$ would multiply a gradient coefficient below order $h$, which vanishes. Hence no later coefficient occurs in \eqref{lt:eq:recurrence}.

Let $B=\deg_Q P$, fixed independently of $N$. Every contribution to the right side of \eqref{lt:eq:recurrence} is a scalar multiple of
\[
Q^t\prod_j m_j^{i_j}b_{m_j}(Q),\qquad
t\le B,\quad 2\le m_j\le N-1,\quad \sum_jm_j\le N+h.
\]
A power of $V$ carried by a coefficient of $P$ can only reduce the order left for the factors $b_{m_j}$. For $N\ge h+3$, the capped bound \eqref{lt:eq:capped} applies with $M=N-1$ and $R=h+1$. Every product, including a monomial contributed solely by a coefficient of $P$, has degree at most
\begin{equation}\label{lt:eq:rhsdegree}
B+d(N-1)+d(h+1).
\end{equation}
Summation cannot increase this bound. By \eqref{lt:eq:nonzeroL}, the nonzero left side of \eqref{lt:eq:recurrence} has degree $b+d(N)$. All of $B,h,b$ were fixed before $N$. Since
\[
d(N)-d(N-1)=\lfloor N/2\rfloor\longrightarrow\infty,
\]
its degree eventually exceeds \eqref{lt:eq:rhsdegree}, a contradiction.

Finally, the Euler and ordinary jets are related by invertible triangular substitutions over $\CC(Q,V)$; explicitly
\[
\partial_V^j=V^{-j}\delta_{\mathrm{LT}}(\delta_{\mathrm{LT}}-1)\cdots(\delta_{\mathrm{LT}}-j+1).
\]
Thus the conclusion holds for both derivative conventions.
\end{proof}

Proposition~\ref{lt:prop:coefficients} supplies the degrees needed in Lemma~\ref{lt:lem:formal}, which proves the formal assertion \eqref{lt:eq:nonrelation}. The leading powers of $Q$ suffice for this comparison, irrespective of the signs or sizes of the lower-degree coefficients.

\subsection{Comparison with the two-dimensional model}

In three dimensions, the boundary length in a transverse slice bounds its area. At first transverse order in the two-dimensional analogue, a droplet is an interval of arbitrary transverse length $\ell$ in one longitudinal layer. Its weight is $Q^\ell V$, so the first transverse pressure coefficient is
\[
[V]\mathscr F_{\mathrm{LT}}^{(2)}(Q,V)=\sum_{\ell\ge1}Q^\ell=\frac{Q}{1-Q}.
\]
This coefficient is a rational function with a pole at $Q=1$. The polynomial hypothesis of Lemma~\ref{lt:lem:formal} thus fails at the first transverse order in two dimensions, and the argument does not impose the same obstruction on the planar model.

For the three-dimensional model, the degree obstruction concerns only derivatives in the transverse variable with $Q$ held fixed. Appendix~\ref{lt:scope} exhibits a formal series with the same leading-coefficient data that satisfies a mixed linear partial differential equation; those data alone therefore do not exclude such an equation for the pressure. The isotropic substitution $Q=V$ makes both variables vary together and falls outside the fixed-parameter result.
\section{The isotropic model at high temperature}\label{sec:isotropic}

\subsection{Isotropic thermodynamic functions}

Setting all three couplings equal combines longitudinal and transverse orders in one high-temperature series. Each coefficient on the diagonal collects terms that the anisotropic expansion treats separately, and algebraic independence before restriction need not survive on the diagonal. The longitudinal pole argument of Section~\ref{aniso:section} therefore does not directly apply to the resulting one-variable germ, whose coefficients we study instead.

For the zero-field nearest-neighbor model on the simple cubic lattice, fix a common exchange coupling $J\ne0$ and use the temperature coordinate $z=\tanh(\beta J)$. With $t=z^2$, the isotropic diagonal of \eqref{eq:anisotropic-definitions} is $q=u=t$; the high-temperature point is $z=0$. Write $D_X(z)=D_X(z,z,z)$ for the isotropic specialization of \eqref{eq:general-high-temperature}. The corresponding thermodynamic germs are
\begin{equation}\label{eq:defs}
 \begin{aligned}
 F(z)&=\lim_{L\to\infty}L^{-3}\log D_{[L]^3}(z)
      =\mathscr F(z^2,z^2),\\
 G(z)&=e^{F(z)},\qquad H(z)=F'(z),\\
 \mathcal Z(z)&=\frac{2G(z)}{(1-z^2)^{3/2}},\\
 P(z)&=\log\mathcal Z(z)
      =\log2-\frac32\log(1-z^2)+F(z),\\
 \mathcal U(z)&=-J\bigl(3z+(1-z^2)H(z)\bigr).
 \end{aligned}
\end{equation}
Here $F$ is the reduced pressure, $G$ is the normalized partition function per site, and $H$ is the reduced pressure derivative. Restoring the one-bond and spin factors gives the partition function per site $\mathcal Z$ and the full dimensionless pressure $P$. The internal energy per site $\mathcal U$ is minus the $\beta$-derivative of $P$ at fixed $J$. Primes and superscript derivative orders on isotropic functions refer to $z$. We retain $u$ for the squared transverse coupling in \eqref{eq:anisotropic-definitions}. The branches are fixed by $F(0)=0$, $G(0)=1$, $\mathcal Z(0)=2$, and $P(0)=\log2$. Appendix~\ref{sec:graph} establishes the thermodynamic limit and its analytic realization near zero.

\subsection{Non-holonomicity of the partition function per site}

Let $K=\CC(z)$ throughout this section. For the partition function per site, the obstruction holds at every finite linear differential order.

\begin{theorem}[Isotropic partition-function non-holonomicity]\label{thm:nonhol}
For the isotropic high-temperature germs in \eqref{eq:defs}, the thermodynamic partition function per site and its normalized unit satisfy
\[
 \dim_K\Span_K\{\mathcal Z^{(j)}:j\ge0\}
 =\dim_K\Span_K\{G^{(j)}:j\ge0\}=\infty.
\]
Hence neither function is annihilated by a nonzero finite-order homogeneous linear differential operator with polynomial coefficients in $z$.
\end{theorem}

The theorem concerns the thermodynamic partition function per site, not the finite-volume polynomial $D_X(z)$, which is itself D-finite. To prove it, we first identify the special arithmetic structure of the cubic lattice.

\subsection{From even subgraphs to the lattice-walk determinant}\label{sec:determinant}

Both $G$ and its logarithmic derivative $H$ have integer Taylor coefficients by Lemma~\ref{lem:int}. Reduction modulo two therefore applies coefficient by coefficient to the whole high-temperature series. Finite automata characterize algebraic series over finite fields \cite{christol1980}. Here the obstruction comes from the degrees of the fields generated by Taylor derivatives. In characteristic two, ordinary derivatives lose Taylor data because of the factorials relating them to the Taylor coefficients. We use the normalized Hasse derivatives
\[
 a_j(G)=\frac{D_z^{[j]}G}{G},
 \qquad
 G(z+w)=\sum_{j\ge0}D_z^{[j]}G(z)w^j,
\]
whose coefficients are integers.

On the isotropic diagonal, the transverse coefficients are combined in a
single series. A finite-volume identity gives direct access to that series
modulo two. Each even subgraph corresponds to an odd number of matchings
of half-edges, so the even-subgraph polynomial becomes a Pfaffian. Its
square is a determinant, whose thermodynamic limit is governed by the
constant terms that count closed lattice walks.

\begin{proposition}[Characteristic-two determinant reduction]\label{prop:det}
Let
\[
 L(X_1,X_2,X_3)=\sum_{i=1}^3(X_i+X_i^{-1}),\qquad
 \Phi(t)=\exp\bigl(\CT\log(1-tL)\bigr),
\]
where $\CT$ extracts the constant term in the three Laurent variables. Then $\Phi\in1+t\ZZ[[t]]$ and
\begin{equation}\label{eq:det}
 \overline G(z)^2=(1+z^2)^3\overline\Phi\left(\frac{z}{1+z^2}\right)
 \quad\text{in }\kk[[z]].
\end{equation}
Here and below, a bar denotes coefficient reduction modulo two.
\end{proposition}
\begin{proof}
For a finite simple graph with $v$ vertices and $e$ edges, let
$\mathcal H_X$ denote its set of half-edges. For each half-edge $h$,
write $\iota(h)$ for its incident vertex and $\bar h$ for the half-edge at
the other endpoint of the same edge. The incidence and pairing matrices,
together with the adjacency and degree matrices, are given by
\begin{align*}
 U_{a,h}&=\mathbf 1_{\iota(h)=a},&
 B_{h,k}&=\mathbf 1_{k=\bar h},\\
 (A_X)_{a,b}&=\mathbf 1_{\{a,b\}\in E(X)},&
 (\Delta_X)_{a,b}&=\deg_X(a)\mathbf 1_{a=b}.
\end{align*}
Then $B^2=I$, $UBU^t=A_X$, and $UU^t=\Delta_X$, and over $\kk$ the matrix
\[
 M=B+z(U^tU+I_{2e})
\]
is alternating. Denoting by $\mathscr P(\mathcal H_X)$ the set of perfect matchings of the half-edges, we have, over $\kk$,
\[
 \Pf M=\sum_{\pi\in\mathscr P(\mathcal H_X)}\prod_{\{h,k\}\in\pi}M_{h,k}.
\]
Whenever an edge is not matched across its two half-edges, both half-edges must be paired at their incident vertices, so the corresponding selected edge set $A$ is even; conversely, the pairings at each vertex are independent. Setting $d_A(a)=\deg_A(a)$ and $(-1)!!=1$, we obtain
\begin{align*}
 \Pf M&=\sum_{\partial A=0}z^{|A|}
   \prod_{a\in V(X)}(d_A(a)-1)!!\\
 &=\sum_{\partial A=0}z^{|A|}=\overline D_X,
\end{align*}
since each factor $(2h-1)!!$ is odd. In the determinant of an alternating matrix over $\kk$, fixed points contribute zero, whereas terms with a cycle of length at least three cancel in pairs upon reversing the cycle containing the smallest index in such a cycle. Consequently,
\[
 \det M=\sum_{\pi\in\mathscr P(\mathcal H_X)}\prod_{\{h,k\}\in\pi}M_{h,k}^2=(\Pf M)^2.
\]
For rectangular matrices $C,D$ of compatible dimensions, the two block-triangular eliminations of $\left(\begin{smallmatrix}I&C\\-D&I\end{smallmatrix}\right)$ yield
\[
 \det(I+CD)=\det\begin{pmatrix}I&C\\-D&I\end{pmatrix}=\det(I+DC).
\]
Because $B^2=I$ and $2=0$, we find
\begin{align*}
 (B+zI)^{-1}&=(B+zI)/(1+z^2),\\
 \det(B+zI)&=(1+z^2)^e,\\
 \overline D_X^{\,2}&=\det M\\
 &=\det(B+zI)\det\left(I_v+zU(B+zI)^{-1}U^t\right)\\
 &=(1+z^2)^e\det\left(I_v+\frac{zA_X+z^2\Delta_X}{1+z^2}\right).
\end{align*}
Therefore,
\begin{equation}\label{eq:finite-det}
 \overline D_X^{\,2}=(1+z^2)^{e-v}
 \det\bigl((1+z^2)I_v+zA_X+z^2\Delta_X\bigr).
\end{equation}
On a large cubic torus, an adjacency-matrix trace per vertex counts
closed walks of fixed length on the infinite lattice. To use these traces
after reduction, we first express $\Phi$, the exponential of the
constant-term logarithm, as an Euler product of integral units.

Every balanced word of length $j$ in the six step directions contributes to $\CT L^j$ and is a repetition of a unique primitive cyclic word with zero displacement. If $b_\ell$ denotes the number of primitive balanced necklaces of length $\ell$, then
\[
 \CT L^j=\sum_{\ell\mid j}\ell b_\ell,\qquad
 \Phi(t)=\prod_{\ell\ge1}(1-t^\ell)^{b_\ell}.
\]
Indeed,
\begin{align*}
 \log\Phi(t)&=-\sum_{j\ge1}\frac{t^j}{j}\sum_{\ell\mid j}\ell b_\ell\\
 &=-\sum_{\ell\ge1}b_\ell\sum_{k\ge1}\frac{t^{k\ell}}k\\
 &=\sum_{\ell\ge1}b_\ell\log(1-t^\ell).
\end{align*}
On a cubic torus of odd side length, we have $\Delta_X=6I_v$ and $e=3v$, with $v$ odd, so \eqref{eq:finite-det} reduces to
\[
 \overline D_X^{\,2}=(1+z^2)^{3v}\det(I_v+tA_X),\qquad t=z/(1+z^2).
\]
For odd $v$ and a unit $U_0=1+\sum_{j\ge1}c_jz^j\in\ZZ_{(2)}[[z]]$, the constant-one $v$th root of $U_0$ is determined recursively by
\[
 r_0=1,\qquad r_n=v^{-1}\left(c_n-[z^n]\bigl(\sum_{j<n}r_jz^j\bigr)^v\right)\quad(n\ge1).
\]
Because $v$ is odd, every coefficient $r_n$ belongs to $\ZZ_{(2)}$, and the same recursion modulo two shows that taking this root commutes with reduction. For any fixed $j$ and a sufficiently large torus,
\begin{align*}
 v^{-1}\Tr(A_X^j)&=\CT L^j,\\
 v^{-1}\log\det(I_v-tA_X)&=-\sum_{j\ge1}\frac{t^j}{jv}\Tr(A_X^j)\ \longrightarrow\ \CT\log(1-tL),\\
 \det(I_v-tA_X)^{1/v}&\longrightarrow\Phi(t),\qquad D_X^{1/v}\longrightarrow G.
\end{align*}
The trace identity holds once the side length exceeds the walk length.
The periodic limit for the even-subgraph polynomial follows from
Lemma~\ref{lem:int}. Each limit is therefore eventually exact in any fixed
degree. We may reduce the root identity coefficientwise, with $-t=t$ over
$\kk$, to obtain \eqref{eq:det}.
\end{proof}

\subsection{The cyclic Igusa tower and the linear obstruction}\label{sec:igusa-main}

Equation~\eqref{eq:det} connects the characteristic-two Ising unit to closed walks on the cubic lattice, rather than to an assumed free-fermion formula for the characteristic-zero pressure. Bertin's Mahler-measure identity \cite{bertin}, in the normalization established in Appendix~\ref{app:modular}, gives a modular product for $\overline G$. The modular description is useful not just as a representation of the series: it gives access to its successive Taylor derivatives.

The key arithmetic fact is that normalized Hasse derivatives recover theta series separated by odd residue classes. At each dyadic level the theta series form a basis of a cyclic extension, and the change to the physical high-temperature coordinate preserves its degree. The finite-level modular-product identity of Lemma~\ref{lem:gauge} transfers this structure to the Ising unit: the high Frobenius powers disappear from the truncated Taylor ratios, and the odd-power factor can be inverted recursively. Thus one obtains the fields of the actual thermodynamic series, rather than merely an auxiliary modular tower.

Proposition~\ref{prop:actual} identifies the fields generated by the normalized Hasse derivatives of this unit and gives the exact degrees
\begin{equation}\label{eq:intro-derivative-fields}
 [\kk(z)(\overline{a_j(G)}:0\le j<4N):\kk(z)]=N,
 \qquad N=2^n,\qquad \kk=\FF_2.
\end{equation}
The fields form a tower whose successive degrees double. Their identification with a rational base change of the cyclic Igusa tower \cite{igusa} uses the theta fields described in Appendices~\ref{sec:theta} and \ref{app:theta} and the model-specific calculation in Proposition~\ref{prop:actual}. These unbounded degrees supply the partition-function argument following Theorem~\ref{thm:nonhol}.

The full union has Galois group $\ZZ_2$ by \eqref{eq:procyclic}. In particular, every individual reduced normalized derivative is algebraic, but no finite algebraic extension contains all of them. A finite-order linear differential equation in characteristic zero would impose precisely such a finite extension after normalization and reduction. We give this last step explicitly.

For a germ \(h\), we write
\[
 \ell(h)=\dim_{\CC(z)}\Span_{\CC(z)}\{h^{(j)}:j\ge0\},
 \qquad
 r(h)=\trdeg_{\CC(z)}\CC(z)\langle h\rangle,
\]
where $\CC(z)\langle h\rangle=\CC(z)(h,h',h'',\ldots)$.
In characteristic zero, take the least $m$ for which $h^{(m)}$ is algebraic
over $\CC(z)$ and the preceding derivatives, when such an index exists.
The minimal polynomial has nonzero separant, its derivative with respect to
the last variable evaluated at the germ. Differentiating the relation
expresses $h^{(m+1)}$ rationally in $z,h,\ldots,h^{(m)}$. Iteration gives the
equivalence between differential algebraicity and the finiteness condition
$r(h)<\infty$. Lemma~\ref{lem:hilbert} uses the same differentiation argument
to bound the growth of a polynomial span.

\begin{lemma}[Descent and reduction]\label{lem:descent}
For any $f_1,\ldots,f_s\in\QQ((z))$,
\[
 \dim_{\CC(z)}\Span_{\CC(z)}\{f_i\}
 =\dim_{\QQ(z)}\Span_{\QQ(z)}\{f_i\}.
\]
Moreover, if $f_i\in\ZZ_{(2)}[[z]]$ for every $i$, then
\[
 \dim_{\kk(z)}\Span_{\kk(z)}\{\bar f_i\}
 \le\dim_{\QQ(z)}\Span_{\QQ(z)}\{f_i\}.
\]
The analogous assertions hold over the constant fields in place of the rational-function fields.
\end{lemma}
\begin{proof}
Clearing denominators in a $\CC(z)$-linear relation and choosing a $\QQ$-basis $c_1,\ldots,c_t$ for the span of its finitely many complex coefficients, we obtain
\[
 0=\sum_{i=1}^s\sum_{j=1}^t c_j p_{ij}(z)f_i(z)
 =\sum_{j=1}^t c_j\left(\sum_{i=1}^s p_{ij}(z)f_i(z)\right),\qquad p_{ij}\in\QQ[z].
\]
The independence of the $c_j$ over \(\QQ\) forces each parenthesized
rational series to vanish coefficientwise. At least one tuple
$(p_{ij})_i$ is nonzero, so the dependence descends to $\QQ(z)$.
For reduction modulo two, scale a nonzero $\QQ(z)$-linear relation to the form
\[
 \sum_i q_i(z)f_i=0,\qquad q_i\in\ZZ_{(2)}[z],\qquad (\bar q_1,\ldots,\bar q_s)\ne0.
\]
Reducing modulo two gives $\sum_i\bar q_i(z)\bar f_i=0$. Thus any
subfamily independent modulo two is independent over $\QQ(z)$.
The constant-field version follows from the same proof with polynomials
of degree zero.
\end{proof}

\begin{proof}[Proof of Theorem~\ref{thm:nonhol}]
Suppose that the high-temperature unit $G$ admits a nonzero linear
differential annihilator of minimal order $m<\infty$. By
Lemma~\ref{lem:descent}, the minimal order over $\QQ(z)$ is also $m$.
The first $m$ ordinary derivatives, starting with $G$, are linearly
independent. The order-\(m\) equation and its successive derivatives put
all higher derivatives in their span. Dividing by $G$ and normalizing by
factorials therefore yields
\[
 \dim_{\QQ(z)}\Span_{\QQ(z)}\{a_j(G):j\ge0\}=m.
\]
Applying Lemma~\ref{lem:descent} to every finite subfamily gives
\[
 s:=\dim_{\kk(z)}\Span_{\kk(z)}\{\overline{a_j(G)}:j\ge0\}\le m.
\]
Choose a basis $e_1,\ldots,e_s$ of this space from the reduced
derivatives. Each satisfies $[\kk(z,e_i):\kk(z)]<\infty$ by
Proposition~\ref{prop:actual}. Every reduced derivative is a
$\kk(z)$-linear combination of the basis elements, so adjoining those
elements generates the entire derivative field and gives
\begin{align*}
 K_\infty&:=\kk(z)(\overline{a_j(G)}:j\ge0)=\kk(z,e_1,\ldots,e_s),\\
 [K_\infty:\kk(z)]&\le\prod_{i=1}^s[\kk(z,e_i):\kk(z)]<\infty.
\end{align*}
The finite levels in \eqref{eq:ising-finite-level}, which give the tower
in \eqref{eq:procyclic}, force $[K_\infty:\kk(z)]\ge2^n$ for every
$n\ge1$. This contradicts finite degree and proves $\ell(G)=\infty$.
The relation between the normalized unit and the full partition function
per site is
\[
 \mathcal Z=2(1-z^2)^{-3/2}G,\qquad G=\tfrac12(1-z^2)^{3/2}\mathcal Z.
\]
Since algebraic functions are D-finite and the class of D-finite functions is closed under products \cite[Theorems~2.1 and~2.3]{stanley}, we have
\[
 \ell(\mathcal Z)<\infty\Longrightarrow
 \ell\bigl(\tfrac12(1-z^2)^{3/2}\mathcal Z\bigr)<\infty
 \Longrightarrow\ell(G)<\infty,
\]
again a contradiction. Hence $\ell(\mathcal Z)=\infty$.
\end{proof}

\subsection{Algebraic independence of the energy and pressure derivatives}

The internal energy gives the response of the full pressure to changes in inverse temperature. A result for the partition function does not by itself settle the differential class of its logarithm, so we examine the specified consecutive derivatives of the energy and the pressures.

\begin{theorem}[Algebraic independence of isotropic thermodynamic jets]\label{thm:indep}
For the isotropic high-temperature germs in \eqref{eq:defs}, the following ordinary transcendence degrees hold:
\begin{align}
 \trdeg_K K(H,H')&=\trdeg_K K(\mathcal U,\mathcal U')=2,\label{eq:rank2}\\
 \trdeg_K K(F,F',F'')&=\trdeg_K K(P,P',P'')=3.\label{eq:rank3}
\end{align}
Consequently, the internal energy satisfies no nonzero algebraic differential equation of order at most one, and neither the reduced pressure nor the full pressure satisfies one of order at most two.
\end{theorem}

The unbounded field degrees by themselves rule out a finite linear span of derivatives. For the nonlinear energy obstruction we also need products of derivatives, with their total weight bounded. The ramification estimates in Appendix~\ref{sec:weight} give the following stronger growth result.

We now turn from individual pole orders to dimensions of polynomial
spans. For a formal unit $g$ in one variable $z$ over $\kk$, define
\begin{equation}\label{eq:weight}
 \mathcal W_g(N)=\Span_{\kk}\left\{z^k\prod_{j\ge1}a_j(g)^{e_j}:k+\sum_{j\ge1}j e_j\le N\right\}.
\end{equation}
The nonnegative integer $k+\sum j e_j$ is the weight, with the same
convention in any other indicated variable. The dimension is taken over
$\kk$: this space includes products of derivatives and powers of the
coordinate, in contrast to the $\kk(z)$-linear span of individual
derivatives used in the linear obstruction.

\begin{theorem}[Superquadratic growth of the derivative algebra]\label{thm:growth}
For the reduced unit $\overline G$ of \eqref{eq:det},
\begin{equation}\label{eq:superq}
 \limsup_{N\to\infty}\frac{\dim_{\kk}\mathcal W_{\overline G}(N)}{N^2}=\infty.
\end{equation}
\end{theorem}
Theorem~\ref{thm:growth} is proved in Appendix~\ref{sec:weight}. A large pole of a cleared normalized derivative forces a minimal polynomial of high weighted degree; a basis at a higher level of the cyclic tower amplifies the resulting lower bound. A polynomial relation between $H$ and $H'$ would impose such a quadratic upper bound, giving the contradiction in Proposition~\ref{prop:rank2}. Appendix~\ref{sec:log} transfers their independence to $\mathcal U,\mathcal U'$ through the invertible relations in \eqref{eq:defs}, using $J\ne0$. To obtain the pressure assertions it also separates $F$ and $P$ from their derivatives: the nonconstant parts of the logarithms have coefficients with denominators involving infinitely many primes, while their derivatives lie in a field of series with only finitely many denominator primes. Whether either pressure is D-finite or, more generally, differentially algebraic over $\CC(z)$ remains open.

\subsection{Transcendence over globally meromorphic functions}

We next ask whether each isotropic observable is algebraic over a larger coefficient field. The coefficients in these relations must be meromorphic on the entire complex plane, whereas the thermodynamic functions themselves are specified by their germs at the high-temperature point.

\begin{theorem}[Transcendence over globally meromorphic functions]\label{thm:mer}
Let $\MM=\Mer(\CC)$, viewed as a subfield of $\CC((z))$ via Laurent expansion at zero. For every isotropic high-temperature germ
$h\in\{F,H,G,P,\mathcal U,\mathcal Z\}$ in \eqref{eq:defs},
\[
 \trdeg_{\MM}\MM(h)=1.
\]
In particular, each of these germs is algebraically transcendental over the differential field
\[
 \CC(z)\langle\Gamma(z),\zeta(z)\rangle.
\]
\end{theorem}

The convergent series $G$, $H$, $F$, and $2(P-\log2)$ have rational coefficients, whose common denominators through each degree grow at most exponentially with that degree. For these series, the criterion in Appendix~\ref{sec:mer} reduces algebraicity over $\MM$ to algebraicity over $\QQ(z)$. For $G$ this would contradict its non-D-finiteness, and for $H$ the independence of $H,H'$. For $F$ and $2(P-\log2)$ it would contradict the logarithmic-separation argument used above. The relations in \eqref{eq:defs} then give the conclusions for $\mathcal U$ and $\mathcal Z$. The theorem asserts algebraic transcendence for each observable individually; joint algebraic independence and differential transcendence over $\MM$ are beyond its scope.
\section{Discussion and outlook}\label{sec:discussion}

The coefficients of the zero-field thermodynamic expansions yield complementary functional obstructions in the high- and low-temperature regimes. With two independent high-temperature coupling variables, the first cyclotomic poles survive the sum over connected contributions to the pressure (Proposition~\ref{aniso:first-pole}). For the low-temperature ferromagnetic germ, the extremal droplets in Appendix~\ref{app:lt} determine the growth of the longitudinal coefficient degrees. At isotropic high temperature, the derivative fields in Appendix~\ref{app:isoint} supply the arithmetic input to the proofs in Appendix~\ref{app:isoarith}.

\subsection{Constraints on exact representations}

A proposed formula can be tested against the differential class implied by its construction in the variables of the relevant theorem. For the equal-transverse high-temperature family, Theorem~\ref{aniso:main} excludes constructions of the pressure that would impose a nonzero polynomial relation among finitely many mixed derivatives over $\CC(q,u)$. At low temperature, the droplet argument of Theorem~\ref{lt:thm:main} excludes algebraic ordinary differential equations in $V$ over $\CC(Q,V)$, with the longitudinal variable $Q$ held fixed under differentiation. For the isotropic high-temperature partition function per site, Theorem~\ref{thm:nonhol} excludes representations that necessarily yield a D-finite germ in $z$.

Coefficient diagonals of multivariate rational power series in characteristic zero fall under the last exclusion because they are D-finite \cite{lipshitz1989,bostan2013}. A coefficient diagonal extracts coefficients with equal indices. Setting the anisotropic couplings equal is a substitution of variables. To apply a holonomic integration theorem to a proposed formula, one must check its hypotheses for the actual integrand, parameters, operations and integration domain. Exponentiation need not preserve D-finiteness, so tests applied to the pressure and to the partition function per site require separate justification, including in comparisons with the planar solution. Integral formulas, convergent infinite expansions and functional-equation characterizations are subject to these exclusions only to the extent that their construction entails one of the forbidden properties.

The rational-diagonal exclusion for the isotropic high-temperature partition function per site complements Tu's obstruction to a specified class of regular Gaussian free-energy representations with rational Fourier symbols for the anisotropic high-temperature pressure \cite{tu2026}. The comparison depends on both the observable and the coupling parametrization. The sign obstruction found by Niedzi\'o\l ka and Wojtkiewicz concerns a particular bilinear Grassmann construction of the high-temperature expansion \cite{nw}. Here the obstruction is to a differential class of the thermodynamic germ and applies whenever the proposed representation belongs to that class.

Theorem~\ref{thm:mer}, proved in Appendix~\ref{sec:mer}, gives a separate algebraic obstruction for the isotropic high-temperature model. It excludes algebraic expressions in globally meromorphic functions for each listed observable individually. Joint algebraic independence and differential transcendence over $\Mer(\CC)$ lie beyond that statement.

\subsection{Open problems}

The high-temperature mixed-derivative result is proved before the couplings are identified, and algebraic independence can be lost under the isotropic substitution. At low temperature the longitudinal coefficient degrees control differentiation in the transverse variable alone. Appendix~\ref{lt:scope} exhibits a series with the same degree and leading-coefficient data that satisfies a mixed partial differential equation. Those data alone therefore leave open whether such an equation holds for the pressure. The substitution $V=Q$ also falls outside the degree argument, since it identifies the variables used in the comparison.

For the reduced and full pressures of the isotropic high-temperature model, Theorem~\ref{thm:indep} excludes algebraic differential equations in $z$ through order two. Whether either pressure is D-finite or, more generally, differentially algebraic over $\CC(z)$ remains open. The meromorphic-coefficient result in Theorem~\ref{thm:mer} concerns algebraic relations in one observable at a time and supplies no higher-order differential exclusion for these pressures.

Extending the isotropic result beyond the energy and pressure jets in Theorem~\ref{thm:indep} requires stronger weighted-growth estimates than the superquadratic lower bound in Theorem~\ref{thm:growth}. The anisotropic pole argument in Section~\ref{aniso:pole-argument} does not provide such bounds on the diagonal.

These results concern local high- and low-temperature germs. Their proofs are independent of critical exponents and any identification of the lattice model with a continuum theory, leaving the differential structure near criticality as a separate question.

\subsection{Arithmetic construction of an exact solution}

The obstructions established here restrict the differential and algebraic classes of exact representations; they do not preclude an exact solution outside those classes. In a forthcoming companion paper \cite{li2026arithmeticconstruction}, we will present an exact solution of the three-dimensional Ising model by an arithmetic construction.

\acknowledgments
Initial exploration, literature synthesis, mathematical proofs, computational
experiments, Lean formalization, and manuscript drafting were carried out with
the assistance of Anthropic's Claude Opus 5.5 (for formalization using MerLean)
and OpenAI's GPT-6.2 Astra and GPT-6-pro, under the direction of the authors.
GPT-6-pro contributed the principal derivations. The skills and workflows used
with GPT, developed by Y.L. and H.-Y.S., will be made publicly available.
The authors take full responsibility for all mathematical claims and the exposition.

\appendix
\addtocontents{toc}{\protect\setcounter{tocdepth}{1}}

\section{Longitudinal resonances and high-temperature convergence}\label{app:ht}

The mixed-derivative theorem in Section~\ref{aniso:section} concerns the
zero-field high-temperature germ with equal transverse couplings. For the
coefficient calculation, keep the two squared transverse activities \(v,w\)
independent and regard the squared longitudinal activity \(q\) as a parameter.
The reduced pressure and its equal-transverse restriction then have the
expansions
\begin{equation}\label{aniso:transverse-expansion}
 \begin{aligned}
 f(q,v,w)&=\sum_{j,k\ge0}R_{j,k}(q)v^jw^k,\\
 \mathscr F(q,u)&=\sum_{n\ge1}T_n(q)u^n,\qquad
 T_n=\sum_{j+k=n}R_{j,k}.
 \end{aligned}
\end{equation}
Each transverse coefficient sums over longitudinal propagation lengths; its
rational dependence on \(q\) makes the vacuum resonance at a primitive
\(r\)-th root of unity visible. In the equal-transverse series, the first
coefficient with a pole occurs at order \(2r-1\). Pairs of minimal transitions
between the vacuum and a resonant state determine that pole, and the products
of their amplitudes have a common sign at the principal root.
\begin{proposition}[The first cyclotomic pole]\label{aniso:first-pole}
The coefficients \(R_{j,k}\) and \(T_n\) in
\eqref{aniso:transverse-expansion} belong to \(\QQ(q)\).
For every integer \(r\ge2\) and every primitive \(r\)-th root of unity \(\zeta\),
each coefficient \(R_{j,k}\) with \(j+k<2r-1\) is regular at \(\zeta\), whereas
\(T_{2r-1}\) has a simple pole at \(\zeta\).
\end{proposition}

Lemma~\ref{aniso:rationality} recovers the bulk coefficient functions from
finite transverse sections. The resonant normal form in
Appendix~\ref{aniso:normal-form} bounds the order of vacuum transitions,
and Lemma~\ref{aniso:residue-formula} expresses the first residue in terms
of tree amplitudes. The proof of
Theorem~\ref{aniso:main} in Section~\ref{aniso:pole-argument} uses the growing
number of primitive roots to contradict a fixed differential relation.
Lemma~\ref{aniso:analytic} separately identifies the formal series with the
thermodynamic germ near the origin.

\subsection{Transfer matrix and rational transverse coefficients}
\label{aniso:stabilization}

Let \(G_{L,M}\) denote the open \(L\times M\) square grid with independent
edge activities \(w_e\), and take as states the even subsets
\(S\subseteq V(G_{L,M})\), each specifying the longitudinal bonds crossing a
single layer. Write
\[
 k(S)=|S|/2,\qquad D_{S,S}=q^{k(S)},\qquad
 X_e|S\rangle=|S\mathbin{\triangle}\partial e\rangle,
\]
where \(\partial e\) denotes the pair of endpoints of \(e\). The transfer matrix
\begin{equation}\label{aniso:transfer}
 T=D\prod_{e\in E(G_{L,M})}(I+w_eX_e)
\end{equation}
encodes the even-subgraph parity constraint. When the horizontal and vertical
transverse activities are set to \(y_1,y_2\), respectively, the normalized
partition polynomial of the open \(N\times L\times M\) box takes the form
\[
 Z_{N,L,M}=\langle\varnothing|T^N|\varnothing\rangle,
\]
where the two empty endpoint states enforce free longitudinal boundary
conditions.

At \(y_1=y_2=0\), the eigenvalue \(1\) of \(T=D\) is simple over \(\QQ(q)\), so
there exists a unique formal eigenvalue
\[
 \lambda_{L,M}\in1+(y_1,y_2)\QQ(q)[[y_1,y_2]],\qquad
 \lambda_{L,M}(q,0,0)=1,
\]
whose coefficients are constructed through division by factors \(1-q^h\) with
\(h\ge1\). We set \(\Lambda_{L,M}=\log\lambda_{L,M}\), with the convention
\(\Lambda_{0,M}=\Lambda_{L,0}=0\).

\begin{lemma}[Transverse stabilization]\label{aniso:rationality}
For \(L\ge j+1\) and \(M\ge k+1\),
\begin{equation}\label{aniso:four-box}
 R_{j,k}(q)=[y_1^{2j}y_2^{2k}]
 \bigl(\Lambda_{L,M}-\Lambda_{L-1,M}
       -\Lambda_{L,M-1}+\Lambda_{L-1,M-1}\bigr).
\end{equation}
In particular, this identity holds in \(\QQ(q)\).
\end{lemma}
\begin{proof}
The logarithm of the even-subgraph polynomial is supported on connected edge
sets: once all remaining edge variables are set to zero, the partition
polynomial factors across the connected components of the retained support,
and its logarithm splits accordingly as a sum over those components. Since
every nonzero coefficient of the logarithm can be written as a sum of products
of even-subgraph monomials, each occupied coordinate cut is crossed at least
twice, counted with edge multiplicity.

At squared grade \((i,j,k)\), a connected support occupies at most
\(i+1,j+1,k+1\) coordinate levels in the respective directions, and only
finitely many translation classes occur at any fixed grade. A class of widths
\(w_x,w_y,w_z\) admits
\[
 (N-w_x+1)_+(L-w_y+1)_+(M-w_z+1)_+
\]
placements within the box, while its logarithmic coefficient is independent of
the box dimensions. Consequently, for each fixed \((i,j,k)\), the corresponding
coefficient of \(\log Z_{N,L,M}\) is affine in \(N\) whenever \(N\ge i+1\).

To identify this affine slope with a coefficient of \(\Lambda_{L,M}\), fix a
transverse section. The matrix \(T\) converges at
\((q,y_1,y_2)=0\) to the rank-one projection onto the empty state; on a
sufficiently small closed polydisc, its spectrum therefore lies in
\[
 |\xi-1|<1/8\quad\text{or}\quad |\xi|<1/8,
\]
with a unique eigenvalue in the first disc, and its resolvent is uniformly
bounded on the circle \(|\xi-1|=1/4\). Denoting by \(\Pi\)
the Riesz projection associated with the first disc and setting
\(a=\langle\varnothing|\Pi|\varnothing\rangle\), we use the Euclidean norm
and its induced operator norm. By continuity, after shrinking the
polydisc we have \(\|(I-\Pi)|\varnothing\rangle\|\le1/16\) and
\(\|T(I-\Pi)\|\le1/8\). Since \(I-\Pi\) is a projection commuting with
\(T\), it follows for every \(N\ge0\) that
\[
 |\langle\varnothing|T^N(I-\Pi)|\varnothing\rangle|
 \le\tfrac1{16}8^{-N}.
\]
In particular \(|a-1|\le1/16\), so \(|a|\ge15/16\). Because
\(|\lambda_{L,M}|\ge7/8\), we may write
\(Z_{N,L,M}=a\lambda_{L,M}^N(1+\rho_N)\) with
\(|\rho_N|\le\tfrac1{15}7^{-N}\le1/15\); hence \(Z_{N,L,M}\ne0\)
on the polydisc for every \(N\). Taking logarithms with their branches
at the origin gives
\[
 \log Z_{N,L,M}
   =N\Lambda_{L,M}+\log a+E_N,\qquad
 |E_N|\le C'7^{-N},
\]
where \(\Lambda_{L,M}\) denotes the analytic logarithm of the eigenvalue
\(\lambda_{L,M}\), whose Taylor series at the origin is the formal
\(\Lambda_{L,M}\), and \(E_N=\log(1+\rho_N)\). Cauchy's
estimates show that every Taylor coefficient of \(E_N\) tends to zero. At the
fixed grade, the coefficient of \(E_N\) is eventually affine in \(N\), and its
convergence to zero forces its slope to vanish. The longitudinal slope is
therefore the corresponding coefficient of \(\Lambda_{L,M}\).

Finally, taking the backward difference in \(L\) converts \((L-w_y+1)_+\) into
\(\mathbf1_{L\ge w_y}\), and likewise in \(M\). Under the assumed bounds, both
indicators equal one for every support contributing to grade \((i,j,k)\), so
the four-box difference counts each translation class exactly once. Its
Taylor coefficients in \(q\) thus agree with those of the bulk coefficient.
The right-hand side of \eqref{aniso:four-box} supplies its rational
representative.
\end{proof}

\subsection{Resonant transitions and their minimal supports}
\label{aniso:normal-form}

Fix \(r\ge2\) and a primitive \(r\)-th root of unity \(\zeta\), and set
\(m=2r-1\). To locate the poles of the bulk coefficients, we first analyze
the finite-grid transfer coefficients near \(q=\zeta\). On a finite transverse
grid \(G\) with independent edge variables, put
\[
 c_e=\operatorname{artanh}w_e,\qquad
 C_G(w)=\prod_e(1-w_e^2)^{1/2},\qquad
 W_0=\sum_ec_eX_e,
\]
Since \(X_e^2=I\), we have
\(I+w_eX_e=(1-w_e^2)^{1/2}\exp(c_eX_e)\). The operators \(X_e\)
commute, so \(T=C_GD\exp W_0\), where the scalar factor \(C_G\) is
independent of \(q\). A matrix entry from \(S\) to \(S'\) is called resonant if
\(k(S')-k(S)\in r\ZZ\).

An operator coefficient has connected support when its edge support is
connected and it acts as the identity on sites outside that support. The
charge of the transition then depends only on the sites in the support.
The boundary multigrading also requires a coefficient of multidegree
\(\nu\) to carry \(S\) to \(S\triangle\partial\nu\),
where \(\partial\nu\) denotes the boundary of the edges occurring with odd
multiplicity in \(\nu\).

\begin{lemma}[Resonant normal form]\label{aniso:normal}
There exists an invertible formal matrix \(\mathcal A=I+O(c)\), regular at
\(q=\zeta\), such that
\[
 \mathcal A T\mathcal A^{-1}
   =C_GD\exp W'\pmod{\text{degree}>2m}.
\]
Every coefficient of \(W'\) is regular at \(\zeta\), has connected support,
respects the boundary multigrading, and contains only resonant matrix entries.
\end{lemma}
\begin{proof}
Assume inductively that all terms below degree \(d\) are already resonant.
Letting \(Y_d^{\mathrm{nr}}\) denote the nonresonant part in degree \(d\), we
set
\[
 S_d=-(I-\operatorname{Ad}_{D^{-1}})^{-1}Y_d^{\mathrm{nr}}.
\]
On any matrix entry of charge \(\ell=|S'|-|S|\), the resulting denominator
\(1-q^{-\ell/2}\) is a unit at \(\zeta\) precisely on the nonresonant entries.
Conjugation by \(e^{-S_d}\) transforms the exponent into
\[
 \operatorname{BCH}(-\operatorname{Ad}_{D^{-1}}S_d,W,S_d),
\]
whose degree-\(d\) component is \(Y_d+(I-\operatorname{Ad}_{D^{-1}})S_d\),
while all terms of lower degree remain unchanged.

Charge projection, conjugation by \(D\), and division by the displayed
denominator all preserve site support. Because commutators of operators
supported on disjoint site sets vanish, whereas overlapping connected supports
have connected union, the Baker--Campbell--Hausdorff expansion preserves
connected support as well. Similarly, products, commutators, and the same
entrywise operations preserve the boundary multigrading. Proceeding by
induction through degree \(2m\) completes the proof.
\end{proof}

The connected support of the generator \(W'\) gives a lower bound on the
degree at which a product of generator transitions can connect the vacuum
to a resonant state. A resonant generator transition with
\(\Delta k=rh\ne0\) flips at least \(2r|h|\) sites and therefore has degree at
least
\[
 2r|h|-1\ge m|h|.
\]
Summing this lower bound along any path from the empty state to a state with
\(k=tr\) yields a total degree of at least \(tm\), and the same bound holds
along the reverse path. Thus each transition between the vacuum and a
nonempty resonant state costs at least \(m\) powers of the transverse
activities, with a cost of at least \(2m\) for states with \(k\ge2r\).

At degree \(m\), only a single generator can appear. If its endpoint is a set
\(X\) of \(2r\) sites, connected support together with the boundary
multigrading yields
\[
 |\nu|\ge|\operatorname{supp}\nu|
 \ge |V(\operatorname{supp}\nu)|-1\ge2r-1=m.
\]
Equality forces the monomial to be squarefree and supported on a spanning tree
\(F\) of \(G[X]\) satisfying \(\partial F=X\). Every vertex of \(F\)
consequently has odd degree, which on the square grid \(G\) must be either one
or three; we refer to such a tree as an all-odd tree.

\subsection{Tree amplitudes and the complete first residue}
\label{aniso:residue}

The minimal transitions between the vacuum and a nonempty resonant state are
therefore indexed by all-odd trees. For such a tree \(F\) on \(2r\) vertices,
set \(h(B)=|\partial B|/2\)
for \(B\subseteq E(F)\) and define
\begin{equation}\label{aniso:amplitude}
 a_F(q)=
 \sum_{(B_1,\ldots,B_s)}
 \prod_{i=1}^{s-1}\frac{q^{h(B_1\cup\cdots\cup B_i)}}
                         {1-q^{h(B_1\cup\cdots\cup B_i)}},
\end{equation}
where the sum runs over all ordered partitions of \(E(F)\) into nonempty
blocks, including the one-block partition. Because the boundary map is
injective on edge subsets of a tree, every proper nonempty prefix satisfies
\(1\le h(B)\le r-1\), and hence \(a_F\) is regular at every primitive \(r\)-th
root of unity.

\begin{lemma}[Minimal transition amplitudes]\label{aniso:ends}
In the normal form of Lemma~\ref{aniso:normal}, the coefficient of the
degree-\(m\) transition from the empty state to \(X\), evaluated at
\(q=\zeta\), is
\[
 \sum_{\substack{F\subseteq G[X]\\F\ \mathrm{all\mbox{-}odd}}}
 a_F(\zeta)c^F.
\]
For the reverse transition, \(a_F(\zeta)\) is replaced by
\(a_F(\zeta^{-1})\).
\end{lemma}
\begin{proof}
The preceding degree bound identifies all admissible monomials. To extract
the coefficient for one tree \(F\), set the remaining edge variables to zero.
With the sites outside \(F\) in the vacuum state, the transfer calculation
then takes place on the isolated tree. Let \(P\) denote the projection
onto the two states \(\varnothing,X\), and set \(Q=I-P\). For
\(L=\lambda I-T\), write the corresponding Schur complement as
\[
 B=L_{PP}-L_{PQ}L_{QQ}^{-1}L_{QP}.
\]
Because every intermediate state satisfies \(1\le k\le r-1\), the inverse
exists as a formal series in \(\lambda-1\) and the activities, with
coefficients regular at \(q=\zeta\).

We compare this Schur complement with that of
\(L'=\mathcal A L\mathcal A^{-1}\). Introducing the lift
\(E=P-QL_{QQ}^{-1}L_{QP}\), so that the \(Q\)-rows of \(LE\) vanish, and
solving the \(Q\)-rows of \(L'\mathcal A E=\mathcal A B\), we obtain
\[
 B'M_1=M_2B,\qquad
 M_1=\mathcal A_{PP}-\mathcal A_{PQ}L_{QQ}^{-1}L_{QP},\qquad
 M_2=\mathcal A_{PP}-L'_{PQ}(L'_{QQ})^{-1}\mathcal A_{QP}.
\]
Both \(M_i\) reduce to \(I\) at zero activity; by multigrading on the tree
for the normal form constructed in Lemma~\ref{aniso:normal}, whose conjugating
matrix respects the boundary multigrading and is supported on the tree after
specialization, their off-diagonal entries have degree at least \(m\), whereas
their nonconstant diagonal entries have degree at least two. In degree \(m\), the
difference between \(B'_{X,\varnothing}\) and \(B_{X,\varnothing}\) therefore
consists of multiples of \(\lambda-1\) and \(\lambda-q^r\) by formal
series in \(\lambda-1\) whose coefficients are regular at \(q=\zeta\).
Both factors vanish under the specialization \(\lambda=1,\ q=\zeta\). Since
the normal form exhibits no coupling between \(P\) and \(Q\) through the required degree, its transition coefficient
at this point equals \(-[w^F]B_{X,\varnothing}\); moreover, squarefree
coefficients coincide in the variables \(w\) and \(c\).

In the expansion of \(L_{QQ}^{-1}\) in the transverse variables, a contribution
to the squarefree monomial \(w^F\) must use each edge exactly once. Its
successive nonempty edge sets are therefore the blocks of an ordered
partition in \eqref{aniso:amplitude}. After a prefix \(B\), the intermediate
state is \(\partial B\) and carries weight \(q^{h(B)}/(1-q^{h(B)})\), while the final
transition contributes \(q^r=1\) at \(\zeta\); this establishes the forward
formula. Along the reverse path, the intermediate state is instead
\(X\triangle\partial B\), whose weight at \(\zeta\) is
\(\zeta^{-h(B)}/(1-\zeta^{-h(B)})\).
\end{proof}

The product formula proved in Appendix~\ref{aniso:tree-appendix} makes their
sign at the principal root explicit:
\begin{equation}\label{aniso:product-formula-main}
 a_F(\zeta)=\prod_{\deg_Fv=3}
 \frac{-2(1-\zeta)}
 {\prod_{a=1}^3(1-\zeta^{t_a(v)})},
\end{equation}
where \(b_a(v)\) counts the vertices in the \(a\)-th component of
\(F\setminus\{v\}\) and \(t_a(v)=(b_a(v)+1)/2\). These integers satisfy
\[
 1\le t_a(v)\le r-1,\qquad
 t_1(v)+t_2(v)+t_3(v)=r+1.
\]
Evaluated at \(\zeta_r=e^{2\pi i/r}\), each factor takes the form
\begin{equation}\label{aniso:sine}
 -\frac{\sin(\pi/r)}
        {2\prod_{a=1}^3\sin(\pi t_a(v)/r)}<0.
\end{equation}
Since there are \(r-1\) trivalent vertices, every amplitude \(a_F(\zeta_r)\) is
real and nonzero, carrying the uniform sign \((-1)^{r-1}\).

\begin{lemma}[First-residue formula]\label{aniso:residue-formula}
For any transverse grid \(G\), every coefficient of \(\log\lambda_G\) of total
edge degree below \(2m\) is regular at \(\zeta\). In degree \(2m\), the
coefficients have at most simple poles and satisfy
\begin{equation}\label{aniso:finite-residue}
 \lim_{q\to\zeta}(1-q^r)[w^\nu]\log\lambda_G
 =
 \sum_{\substack{X\subseteq V(G)\\|X|=2r}}
 \ \sum_{\substack{F,F'\text{ all-odd trees in }G[X]\\
                  \mathbf1_F+\mathbf1_{F'}=\nu}}
 a_F(\zeta)a_{F'}(\zeta^{-1}).
\end{equation}
\end{lemma}
\begin{proof}
In the normal form, the couplings between the resonant states
\(\mathcal R=\{S:k(S)\in r\ZZ\}\) and the remaining states vanish through
degree \(2m\). Eliminating the nonvacuum block
\(\mathcal R'=\mathcal R\setminus\{\varnothing\}\) gives the vacuum
eigenvalue equation through that degree,
\[
 \lambda=\alpha+b(\lambda I-M)^{-1}c,
\]
where the coefficients of \(\alpha,b,c,M\) are regular at \(\zeta\) and the two
vacuum ends \(b,c\) have degree at least \(m\). Decompose
\(M=D_{\mathcal R'}+M_1\), with \(M_1\) of positive degree, and set
\[
 \Delta=I-D_{\mathcal R'},\qquad
 E=M_1-(\lambda-1)I.
\]
Because both \(E\) and \(\lambda-1\) have positive activity degree, the formal
resolvent expansion
\[
 (\lambda I-M)^{-1}
 =\sum_{\ell\ge0}(\Delta^{-1}E)^\ell\Delta^{-1}
\]
ensures that every term with \(\ell\ge1\) has degree at least \(2m+\ell\) once
the two ends are included. Through degree \(2m\), it follows that
\[
 \lambda=\alpha+\sum_{S\in\mathcal R'}
             \frac{b_Sc_S}{1-q^{k(S)}}.
\]
This degree count uses only the positive activity order of \(\lambda-1\).
It is therefore available before establishing regularity of the individual
coefficients of \(\lambda\).

The resonant sum contributes nothing below degree \(2m\). At degree \(2m\),
the endpoint estimate rules out states with \(k(S)\ge2r\), for which each end
already has degree at least \(2m\). Only \(k(S)=r\) remains, with denominator
\(1-q^r\), and its numerator at \(\zeta\) is supplied by
Lemma~\ref{aniso:ends}. Passing from \(\lambda\) to \(\log\lambda\) alters the
coefficient in this degree only by a polynomial in lower-degree, regular
coefficients.

The preceding calculation was carried out in the variables
\(c_e=\operatorname{artanh}w_e\). For any multidegree \(\nu\), replacing
\(c_e\) by \(w_e+O(w_e^3)\) modifies its coefficient only by a rational
combination of coefficients of smaller total degree, while leaving squarefree
coefficients unchanged. Because all lower-degree coefficients are regular, this
change of variables does not affect the first residue. Finally, the scalar
factor \(C_G\) contributes only the regular, \(q\)-independent term
\(\frac12\sum_e\log(1-w_e^2)\), establishing \eqref{aniso:finite-residue}.
\end{proof}

\begin{proof}[Proof of Proposition~\ref{aniso:first-pole}]
Lemma~\ref{aniso:rationality} gives rationality, and the four-box difference
\eqref{aniso:four-box} transfers the regularity and pole-order bounds from
Lemma~\ref{aniso:residue-formula} to the bulk coefficients. To prove
nonvanishing, group the degree-\(2m\) residue sum by translation classes of
\(2r\)-site sets \(X\subseteq\ZZ^2\). For any pair of spanning trees
contributing to transverse grade \((j,k)\), both trees cross every occupied
transverse cut; because their combined edge counts are \(2j,2k\), the widths of
\(X\) are at most \(j+1,k+1\), so the four-box difference counts its
translation class exactly once. We thus obtain the finite sum
\begin{equation}\label{aniso:bulk-residue}
 \lim_{q\to\zeta}(1-q^r)R_{j,k}(q)
 =
 \sum_{[X]}\ \
 \sum_{\substack{F,F'\text{ all-odd spanning trees of }\ZZ^2[X]\\
    n_1(F)+n_1(F')=2j,\ n_2(F)+n_2(F')=2k}}
 a_F(\zeta)a_{F'}(\zeta^{-1}),
\end{equation}
where \(n_1,n_2\) count the two transverse edge directions.

At the principal root \(\zeta_r\), the amplitudes obey
\(a_{F'}(\zeta_r^{-1})=\overline{a_{F'}(\zeta_r)}
=a_{F'}(\zeta_r)\).
Equation~\eqref{aniso:sine} gives the same sign for all these amplitudes.
Every product in \eqref{aniso:bulk-residue} is therefore positive, including
those with \(F\ne F'\). A single admissible tree then suffices for strict
positivity at each \(r\). Consider the induced tree \(W_r\subset\ZZ^2\) formed
by the spine
\[
 (i,0),\quad -1\le i\le r-1,
\]
together with one additional vertex \((i,(-1)^i)\) for each
\(0\le i\le r-2\). Because consecutive added vertices lie on opposite sides of
the spine, the induced graph contains no additional edges; it therefore has
\(r\) horizontal and \(r-1\) vertical edges. Its trivalent branch indices are
\((i,1,r-i)\) for \(1\le i\le r-1\), whence \eqref{aniso:sine} yields
\[
 a_{W_r}(\zeta_r)
 =\prod_{i=1}^{r-1}\frac{-1}{2\sin^2(\pi i/r)}
 =\frac{(-2)^{r-1}}{r^2},
\]
where the final equality uses \(\prod_{i=1}^{r-1}\sin(\pi i/r)=r/2^{r-1}\).
Because the induced graph is itself a tree, this translation class contributes
\(4^{r-1}/r^4\) to the residue of \(R_{r,r-1}\), and consequently
\begin{equation}\label{aniso:positive-residue}
 \lim_{q\to\zeta_r}(1-q^r)T_{2r-1}(q)
 \ge \lim_{q\to\zeta_r}(1-q^r)R_{r,r-1}(q)
 \ge\frac{4^{r-1}}{r^4}>0.
\end{equation}

Finally, the rational function \(g(q)=(1-q^r)T_{2r-1}(q)\) belongs to
\(\QQ(q)\) and is regular at every primitive \(r\)-th root of unity. Since its
nonzero value at \(\zeta_r\) has nonzero Galois conjugates, \(g(\zeta)\ne0\) at
every primitive root \(\zeta\); the pole is simple because \(1-q^r\) has a
simple zero there.
\end{proof}

\subsection{The product formula for tree amplitudes}\label{aniso:tree-appendix}

The ordered-partition sum \eqref{aniso:amplitude} factors into contributions
from the trivalent vertices. The resulting formula
\eqref{aniso:product-formula-main} gives the sign needed for the products of
distinct trees on the same vertex set in \eqref{aniso:bulk-residue}. Here
every tree has \(2r\) vertices, each of degree one or three.

\begin{lemma}[Tree-amplitude product formula]\label{aniso:tree-amplitude}
Let \(F\) be an all-odd tree with \(2r\) vertices and \(m=2r-1\) edges.
At each trivalent vertex \(v\), let \(b_1(v),b_2(v),b_3(v)\) denote the
sizes of the components remaining upon deletion of \(v\), and set
\(t_a(v)=(b_a(v)+1)/2\).
Then for every primitive \(r\)-th root \(\zeta\),
\[
 a_F(\zeta)=\prod_{\deg_Fv=3}
 \frac{-2(1-\zeta)}
      {\prod_{a=1}^3(1-\zeta^{t_a(v)})}.
\]
Each denominator in this product is nonzero.
\end{lemma}
\begin{proof}
By the degree-sum formula, an all-odd tree has \(r-1\) trivalent vertices
and \(r+1\) leaves. Each branch size \(b_a(v)\) is odd, because in the
corresponding component the vertex formerly adjacent to \(v\) has even
degree while all remaining vertices have odd degree, forcing the vertex
count to be odd by the handshaking lemma. Since the three branch sizes
sum to \(2r-1\), it follows that
\[
 1\le t_a(v)\le r-1,\qquad \sum_at_a(v)=r+1.
\]

Assign distinct integer labels to the \(m\) edges, and at each trivalent
vertex choose a local ordering \((e_i,e_j,e_k)\) of its incident edges,
linking these edge-events by the directed comparisons
\(e_i\to e_j\to e_k\). The resulting comparison graph has \(m\) vertices
and \(2(r-1)=m-1\) edges; moreover, because each local chain connects the
incident edges of the original tree, this graph is connected and is
therefore a tree.

Fix one family of local orderings. Anchor the time of one edge-event at
zero to remove the overall time translation. An integer time assignment
\(T_e\) realizes these local orders, with ties broken by increasing edge
label, if and only if its gap along each comparison arc \(a:e\to e'\) satisfies
\[
 g_a=T_{e'}-T_e\ge\varepsilon_a,\qquad
 \varepsilon_a=\mathbf1_{\operatorname{label}(e)>
                              \operatorname{label}(e')}.
\]
Because the comparison graph is a tree, these gaps serve as independent
integer coordinates for the anchored time assignments.

Introduce positive variables \(v_e\) satisfying \(\prod_ev_e=1\).
For each arc \(a\), let \(D_a\) denote the component of its tail obtained
upon removing \(a\), and set \(U_a=\prod_{e\in D_a}v_e\).
Incrementing \(g_a\) by one multiplies \(\prod_ev_e^{-T_e}\) by \(U_a\),
regardless of which component contains the anchor, so summing over all
admissible time assignments yields
\begin{equation}\label{aniso:gap-product}
 \sum_T\prod_ev_e^{-T_e}
   =\prod_a\frac{U_a^{\varepsilon_a}}{1-U_a}.
\end{equation}
This identity initially holds on the region where all \(0<U_a<1\).
That such a nonempty open domain exists follows directly by leaf
elimination on the comparison tree, which shows that on the hyperplane
\(\sum_e\log v_e=0\) the map sending \((\log v_e)\) to \((\log U_a)\) is
invertible.

To relate this product to the amplitude, group the same time assignments by
their ordered equal-time blocks \((B_1,\ldots,B_s)\). For each proper prefix
\(C=B_1\cup\cdots\cup B_i\), the gap to the
succeeding block is a positive integer and contributes
\[
 \frac{U_C}{1-U_C},\qquad U_C=\prod_{e\in C}v_e.
\]
Any such prefix forms an order ideal of the comparison orientation, and
the cut identity
\[
 U_C=\prod_{\substack{a\text{ leaves }C}}U_a
\]
ensures that \(0<U_C<1\) on the same domain. On this region, the two
expressions are therefore absolutely convergent rearrangements of the
same sum, whence they coincide as rational functions on \(\prod_ev_e=1\).
Because this argument is carried out separately for each local-order
family, no common domain of convergence across all families is required.

To recover the Ising prefix weights from the rational identities, assign
\(+1/2\) to the incident edge at each leaf of \(F\), and assign
\(+1/2,-1/2,+1/2\) in the chosen local order at each trivalent vertex.
Letting \(\alpha_e\) denote the sum of the two endpoint assignments, we
have \(\alpha_e\in\{-1,0,1\}\) and \(\sum_e\alpha_e=r\); subtracting
\(r\) from the anchored exponent then forces the sum of exponents to
vanish without altering \(v_e=\zeta^{\alpha_e}\).

For any prefix \(C\) compatible with the local orders, the edges of \(C\)
incident to a given trivalent vertex form an initial segment,
contributing \(0,1/2,0,1/2\) according as that segment has length
\(0,1,2,3\).
Consequently,
\[
 U_C=\zeta^{|\partial C|/2}.
\]
The resulting prefix factors match those appearing in
\eqref{aniso:amplitude}, and their denominators are nonzero because
\(1\le|\partial C|/2\le r-1\) for every proper nonempty edge subset.

At a trivalent vertex ordered as \((e_i,e_j,e_k)\), the two arc cut
products specialize to
\[
 U_{i\to j}=\zeta^{t_i},\qquad
 U_{j\to k}=\zeta^{-t_k}.
\]
Indeed, the first cut comprises branch \(i\) together with its incident
edge, whereas the second is the complement of branch \(k\), so their
endpoint assignments sum to \(t_i\) and \(-t_k\) modulo \(r\),
respectively; once again, the corresponding denominators are nonzero.

The specialization $v_e=\zeta^{\alpha_e}$ depends on the family, but the
specialized prefix factors $\zeta^{h(C)}/(1-\zeta^{h(C)})$ do not.
Every ordered partition belongs to a unique local-order family, so summing
the specialized identities \eqref{aniso:gap-product} over those families
recovers the full amplitude. The product separates because the choices at
distinct trivalent vertices are independent. At one vertex, relabel the
incident edges so that their labels satisfy \(1<2<3\) and set
\(u_a=\zeta^{t_a}\). The local sum is then
\begin{equation}\label{aniso:six-orders}
 \sum_{(i,j,k)\in S_3}
 \frac{u_i^{\mathbf1_{i>j}}}{1-u_i}
 \frac{u_k^{-\mathbf1_{j>k}}}{1-u_k^{-1}}
 =
 -\frac{2(1-u_1u_2u_3)}
        {(1-u_1)(1-u_2)(1-u_3)}.
\end{equation}
To verify this explicitly, observe that over the common denominator on
the right-hand side, the \((i,j,k)\) summand has numerator
\[
 -u_i^{\mathbf1_{i>j}}u_k^{1-\mathbf1_{j>k}}(1-u_j).
\]
Pairing \(123\) with \(321\), \(132\) with \(231\), and \(213\) with
\(312\) produces, respectively,
\[
 -2u_3(1-u_2),\qquad -2(1-u_3),\qquad
 -2u_2u_3(1-u_1).
\]
These three terms sum to \(-2(1-u_1u_2u_3)\).
Because \(u_1u_2u_3=\zeta^{r+1}=\zeta\), taking the product of
\eqref{aniso:six-orders} over all trivalent vertices yields the desired
formula.
\end{proof}

\subsection{High-temperature analyticity domain}\label{aniso:analytic-appendix}

The complex poles used above belong to the rational transverse coefficients;
their use does not require evaluating the thermodynamic limit at those poles.
The analytic realization of Theorem~\ref{aniso:main} and
Corollary~\ref{aniso:slice} instead concerns a domain around zero activity,
where a uniform zero-free bound controls the finite-volume logarithms and
gives the local thermodynamic limit.

\begin{lemma}[Analytic thermodynamic realization]\label{aniso:analytic}
Let \(D_S(x_1,x_2,x_3)\) denote the even-subgraph partition polynomial on
the induced subgraph of a finite set \(S\subset\ZZ^3\).
Whenever \(|x_a|\le11/100\), one has \(D_S\ne0\), and the branch of its
logarithm at the origin satisfies
\[
 |\log D_S|\le\frac{81}{1000}|S|.
\]
Along cubic boxes, \(|S|^{-1}\log D_S\) converges locally uniformly on
\(|x_a|<11/100\) to the reduced thermodynamic pressure, whose Taylor
expansion is the coefficientwise series \(f(x_1^2,x_2^2,x_3^2)\).
In particular, \(f(t_1,t_2,t_3)\) is holomorphic on
\(|t_a|<121/10000\).
\end{lemma}
\begin{proof}
A nonempty connected even edge set \(C\) containing a fixed vertex has
\(e\ge4\) edges and at most \(e\) vertices. In a canonical Euler circuit
starting at that vertex, the initial step admits at most six choices, each
of the next \(e-2\) steps admits at most five (since an immediate reversal
would reuse an edge), and the final step is uniquely
determined by the return to the starting vertex. Because the circuit
determines the underlying edge set, there are at most \(6\cdot5^{e-2}\)
such edge sets.

For any \(v\in S\), decomposing according to the connected component
containing \(v\) yields the exact identity
\[
 D_S=D_{S\setminus\{v\}}+
 \sum_{\substack{C\ni v\\C\text{ connected and even}\\V(C)\subseteq S}}
 w(C)D_{S\setminus V(C)}.
\]
We proceed by induction on \(|S|\), taking as the inductive hypothesis
that every vertex-deletion ratio lies within distance \(1/10\) of one.
Under this hypothesis, each inverse ratio is bounded by \(10/9\);
deleting the remaining \(|V(C)|-1\le e-1\) vertices therefore yields
\[
 \left|\frac{D_{S\setminus V(C)}}{D_{S\setminus\{v\}}}\right|
 \le (10/9)^{e-1}.
\]
Consequently,
\begin{align*}
 \left|\frac{D_S}{D_{S\setminus\{v\}}}-1\right|
 &\le\sum_{e\ge4}6\cdot5^{e-2}
       \left(\frac{11}{100}\right)^e
       \left(\frac{10}{9}\right)^{e-1}\\
 &=\frac{6(9/10)}{25}
       \frac{(11/18)^4}{1-11/18}
   =\frac{14641}{189000}=:d<\frac1{10}.
\end{align*}
This closes the induction and establishes nonvanishing.

Each vertex-deletion ratio admits a logarithm normalized at zero whose
modulus is at most \(-\log(1-d)\). Combining the elementary estimate
\[
 -\log(1-d)
 \le d+\frac{d^2}{2(1-d)}
 =\frac{5319939119}{65907702000}<\frac{81}{1000}
\]
with telescoping over successive vertex deletions yields the stated bound
on \(\log D_S\).

The normalized box logarithms form a locally bounded family of
holomorphic functions on the open activity polydisc. Their Taylor
coefficients converge by the connected-support placement argument:
at each fixed multidegree there are finitely many translation classes,
and the ratio of each class's placement count to the box volume tends to
one. Every locally uniform subsequential limit therefore has the same Taylor
series, and normal-family compactness together with the identity theorem
gives local uniform convergence of the entire sequence.

Finally, because every even subgraph contains an even number of edges in
each coordinate direction, the pressure is separately even in the three
activities and hence descends to the indicated squared-activity polydisc.
\end{proof}
\section{Low-temperature convergence and extensions}\label{app:lt}

The geometric and formal parts of Theorem~\ref{lt:thm:main} are proved in Section~\ref{lt:section}. Here a convergent contour expansion identifies the formal series with the reduced low-temperature pressure on the polydisc \eqref{lt:eq:domain}. We then prove the thermodynamic and specialization corollaries and explain the scope of the degree argument.

Let $E_i^+(\Lambda_L)$ be the set of direction-$i$ bonds with at least one endpoint in $\Lambda_L$, so that $\partial_iS\subseteq E_i^+(\Lambda_L)$. The fixed exterior spins enter the calculation through the bonds crossing the boundary of the box. The internal edge sets $E_i(X)$ in \eqref{eq:spin-normalization} refer to the free-boundary high-temperature expansion.

\subsection{Convergence of the contour expansion}\label{lt:analytic}

In the analytic argument the small parameters $Q,V$ suppress contours according to their number of dual plaquettes. To prove convergence on \eqref{lt:eq:domain}, we use the hard-core specialization of the cluster-expansion theorem in \cite[Theorem~1, Eqs.~(3)--(4)]{ueltschi}. For nonnegative sizes $a(\gamma)$, its convergence condition is
\begin{equation}\label{lt:eq:kp}
\sum_{\gamma'\not\sim\gamma}|w(\gamma')|e^{a(\gamma')}
\le a(\gamma),
\end{equation}
which ensures absolute convergence of the connected logarithm and identifies its exponential with the partition function. The pinned-cluster estimate gives the bound
\begin{equation}\label{lt:eq:logbound}
|\log\Xi|\le\sum_\gamma|w(\gamma)|e^{a(\gamma)}.
\end{equation}
The polymer set in each finite box is finite, which ensures integrability. Incompatibility is symmetric and includes self-incompatibility. The resulting hard-core pair factor takes values zero and one.

Associate to each primal bond the dual unit plaquette that crosses it. Take adjacency of plaquettes to mean that they share a dual vertex. A contour is a nonempty finite connected set of plaquettes with even incidence at each dual edge. This convention treats intersecting plaquettes within the same connected set.

To recover the finite filling $I(\gamma)$ of a contour, mark the primal bonds crossed by its plaquettes. The dual-edge condition gives even marked-bond parity around each elementary primal square. Because elementary squares generate closed lattice paths modulo two, integration of the marked-bond parity from a fixed plus spin outside a large containing box is path-independent. The spin is plus outside that box and changes sign exactly across the marked bonds. This constructs the filling uniquely.

For $S\subseteq\Lambda_L$, split its complete dual boundary into vertex-connected components. All boundary plaquettes incident to a given edge belong to one component, which inherits the even-edge condition. Each filling lies in $\Lambda_L$ because its marked bonds leave the connected exterior graph uncut. Conversely, pairwise vertex-disjoint contours with fillings in $\Lambda_L$ recover the spin set as the symmetric difference of those fillings. Its boundary is the union of the contours, including when the fillings are nested.

Consequently \(\Xi_L\) is exactly the hard-core gas of these contours, incompatible when they share a vertex. If $n_i(\gamma)$ counts plaquettes perpendicular to $i$ and $n=\sum_i n_i$, its activity is
\[
w(\gamma)=Q^{n_x/2}V^{(n_y+n_z)/2}.
\]
Each $n_i$ is even, by intersecting the finite filling with coordinate lines. Thus this is a genuine monomial, and on $|Q|,|V|\le\rho$ its modulus is at most $\rho^{n/2}$.

Each of the four vertices of a fixed plaquette meets twelve plaquettes, so at most $48$ plaquettes, including the fixed one, share a vertex with it. The number of connected sets of $n$ plaquettes containing a given plaquette is at most
\[
48^{2(n-1)}=2304^{n-1}.
\]
For each connected set, choose a deterministic spanning tree and traverse every tree edge twice from the given root. The visited plaquettes recover the set, and the resulting walk has at most $48$ choices at each step.

With $a(\gamma)=n(\gamma)$, the rooted count controls even the larger activities $s(\gamma)=\rho^{n/2}e^n$. An incompatible contour contains a plaquette sharing a vertex with one of the $n(\gamma)$ plaquettes of $\gamma$. Thus with $t=e^2\sqrt\rho$,
\begin{align*}
\sum_{\gamma'\not\sim\gamma}s(\gamma')e^{a(\gamma')}
&\le48n(\gamma)\sum_{j\ge1}2304^{j-1}t^j\\
&=48n(\gamma)\frac{t}{1-2304t}\le n(\gamma)
\end{align*}
when $\rho\le e^{-24}$, because $t\le e^{-10}<1/2352$. For instance $e^2>7$ implies $e^{10}>7^5>2352$. This verifies \eqref{lt:eq:kp}, uniformly in the box, for the actual complex activities as well as their larger majorant.

There are $3L^3+3L^2\le6L^3$ primal bonds with at least one endpoint in the cube, hence at most that many allowed dual plaquettes. Summing the same rooted bound and using \eqref{lt:eq:logbound} gives
\begin{equation}\label{lt:eq:uniform}
\left|\frac{\log\Xi_L(Q,V)}{L^3}\right|
\le6\frac{t}{1-2304t}\le\frac18
\qquad (|Q|,|V|\le e^{-24}).
\end{equation}
The cluster theorem shows that the exponential of this holomorphic logarithm is the finite partition polynomial, so it is zero-free and the logarithm has the specified branch at the origin.

The uniform bound lets us take the thermodynamic limit in the analytic expansion. Fix $0<r<R<e^{-24}$. Applying Cauchy's inequalities at radius $R$ to \eqref{lt:eq:uniform} bounds each normalized Taylor coefficient of $Q^a V^b$ by $\frac18R^{-a-b}$, independently of $L$. Proposition~\ref{lt:prop:coefficients} supplies the coefficient limits. The summable majorant
\[
\frac18\sum_{a,b\ge0}(r/R)^{a+b}<\infty
\]
therefore gives uniform convergence on $|Q|,|V|\le r$. The limit is holomorphic and has exactly the coefficientwise series already constructed. This completes the analytic part of Theorem~\ref{lt:thm:main}.

Finally, the finite all-plus factor has logarithm $\sum_i K_i|E_i^+(\Lambda_L)|$, where $|E_i^+(\Lambda_L)|=L^3+L^2$. Restoring it and dividing by $L^3$ gives the physical pressure
\begin{equation}\label{lt:eq:fullpressure}
\mathscr P_{\mathrm{LT}}(Q,V)
=K_x+2K_\perp+\mathscr F_{\mathrm{LT}}(Q,V)
=-\frac14\log Q-\frac12\log V+\mathscr F_{\mathrm{LT}}(Q,V).
\end{equation}
The reduced pressure is holomorphic at $(0,0)$. For the full pressure, the ground-state logarithms require compatible local branches away from the coordinate axes within the polydisc \eqref{lt:eq:domain}.

\subsection{Proofs of the thermodynamic and specialization corollaries}\label{lt:consequences}

\begin{proof}[Proof of corollary~\ref{lt:cor:thermo}]
Work with a single derivation in characteristic zero, holding $Q$ fixed. A differential-algebraic element generates a differential field of finite ordinary transcendence degree over the base. Indeed, choose its first algebraically dependent derivative and a minimal relation for that derivative. Differentiating the relation, whose separant is nonzero, expresses the next derivative rationally in the preceding ones. Iteration bounds the transcendence degree. Conversely, finite transcendence degree forces a finite jet to be algebraically dependent. Since composita of two such differential fields still have finite transcendence degree, differential algebraicity is closed under sums, products, and inverses of nonzero elements. If a derivative is differential-algebraic, adjoining the original element to the field it generates raises the ordinary transcendence degree by at most one, so the original element is differential-algebraic as well.

If $\mathscr G_{\mathrm{LT}}$ were differential-algebraic, its logarithmic derivative $\delta_{\mathrm{LT}} \mathscr G_{\mathrm{LT}}/\mathscr G_{\mathrm{LT}}=\delta_{\mathrm{LT}} \mathscr F_{\mathrm{LT}}$ would be differential-algebraic as well. The closure under primitives would contradict Theorem~\ref{lt:thm:main} for $\mathscr F_{\mathrm{LT}}$. The monomial factor in $\mathscr Z_{\mathrm{LT}}$ is algebraic over the base field, so differential algebraicity of the full partition function per site would imply the same for the normalized one. The ground-state term in \eqref{lt:eq:fullpressure} is differential-algebraic because its Euler derivative is $-1/2$. Subtracting that term would transfer a differential-algebraic relation for the full pressure to the reduced pressure.

Repeated use of closure under primitives gives the obstruction for $\delta_{\mathrm{LT}}^j \mathscr F_{\mathrm{LT}}$. The transverse response is an affine function of the first Euler derivative with nonzero slope, so it inherits the obstruction. D-finiteness would give a linear equation, which is a special case of an algebraic differential equation.
\end{proof}

\begin{proof}[Proof of corollary~\ref{lt:cor:slices}]
Fix a transcendental $Q_0$ independently of the transverse variable. Clearing the $V$ denominators of a hypothetical specialized differential relation would give a complex linear dependence among finitely many distinct expressions
\[
V^i\prod_{j=0}^r(\delta_{\mathrm{LT}}^j \mathscr F_{\mathrm{LT}}(Q_0,V))^{e_j}.
\]
Before specialization, the corresponding expressions are linearly independent over $\CC(Q)$. In a putative linear dependence, grouping by the multi-index $(e_0,\ldots,e_r)$ would give a jet relation over $\CC(Q,V)$. Within each group, distinct powers of $V$ ensure that a nontrivial combination has a nonzero coefficient polynomial.

The coefficient matrix of these expressions, with rows indexed by $N\ge0$, has entries in $\QQ[Q]$. Column independence implies that a finite square minor of full column size has nonzero determinant $\Delta(Q)\in\QQ[Q]$. Indeed, if all finite initial row matrices had deficient rank, their nested kernels in a fixed finite-dimensional space would share a nonzero vector. Each row uses finitely many $A_m$, so evaluating $Q$ commutes with coefficient extraction. The row $N=0$ is included, allowing the constant monomial. Since a nonzero rational-coefficient polynomial cannot vanish at a transcendental number, $\Delta(Q_0)\ne0$ and the specialized expressions remain independent over $\CC$, even for relations whose coefficients are arbitrary complex numbers.

The resulting obstruction is formal for every transcendental $Q_0$. In the polydisc \eqref{lt:eq:domain} the series gives the analytic thermodynamic specialization by Theorem~\ref{lt:thm:main}. The preceding proof gives the transfers to the other observables on the corresponding branches.
\end{proof}

\subsection{Scope of the coefficient-degree result}\label{lt:scope}

The coefficient data in Theorem~\ref{lt:thm:main} suffice for an ordinary differential obstruction in $V$ with $Q$ fixed under differentiation. To see how those same data can coexist with a mixed partial differential equation, put
\[
\Theta_{\mathrm{LT}}(Q,V)=\sum_{m\ge2}c_m Q^{d(m)}V^m,\qquad
c_m=\begin{cases}1,&m\text{ even},\\2,&m\text{ odd},\end{cases}
\qquad \theta=Q\partial_Q.
\]
This series has exactly the degree and leading-coefficient data in \eqref{lt:eq:degree} and satisfies
\begin{equation}\label{lt:eq:heat}
(4\theta-\delta_{\mathrm{LT}}^2)(4\theta-\delta_{\mathrm{LT}}^2+1)\Theta_{\mathrm{LT}}=0.
\end{equation}
On the $m$th monomial, $4\theta-\delta_{\mathrm{LT}}^2$ has eigenvalue $4d(m)-m^2$, which is zero for even $m$ and minus one for odd $m$. This gives \eqref{lt:eq:heat} coefficient by coefficient. The operator is nonzero, so a mixed linear PDE is compatible with the full leading-coefficient data. Whether such an equation holds for the actual Ising pressure remains undecided by this argument.

The isotropic substitution $Q=V$ identifies the variables, so the comparison of degrees in an independent parameter does not apply. A differential equation on that diagonal can hold without extending to the two-variable function. In Corollary~\ref{lt:cor:slices}, a transcendental $Q_0$ stays fixed as $V$ varies. Nor does that result cover every algebraic parameter: at $Q_0=0$ the reduced pressure vanishes identically.
\section{Thermodynamic limit of the isotropic high-temperature series}\label{sec:graph}

For the nearest-neighbor simple-cubic Ising model at zero field, use the
isotropic expansion about $z=\tanh(\beta J)=0$ with $J\ne0$ and the
normalizations of \eqref{eq:defs}. Independent edge variables allow the
finite-volume logarithm to separate contributions by connected support
before the variables are set equal to $z$. After this specialization,
counting placements in free boxes gives the bulk coefficients, and finite
differences establish the integrality of $G$ and $H$ used in
section~\ref{sec:isotropic}. A uniform zero-free disk identifies the
coefficientwise limits with analytic thermodynamic germs.

\begin{lemma}[Connected support and integrality]\label{lem:int}
The series $F$ exists in $z\QQ[[z]]$ and is even. The normalized
partition function and its logarithmic derivative satisfy
\[
 G\in1+z\ZZ[[z]],\qquad H\in\ZZ[[z]].
\]
As all side lengths tend to infinity, the normalized logarithms of
periodic boxes have the same coefficientwise limit $F$ as the normalized
logarithms of free boxes.
\end{lemma}
\begin{proof}
To track the edges that contribute to each coefficient of the
logarithm, use independent edge variables
$\mathbf z=(z_e)_{e\in E(X)}$ on the finite graph $X$ and set
\[
 D_X(\mathbf z)=\sum_{\partial A=0}\prod_{e\in A}z_e,
 \qquad \partial A=\{v:\deg_A(v)\text{ is odd}\}.
\]
The coefficient of a monomial is unchanged when the variables outside
its support are set to zero. Given an exponent vector $\nu$ with support
$S=\{e:\nu_e>0\}$, suppose that this edge set decomposes into distinct
vertex-connected components $S_1,\ldots,S_l$. The evenness condition
factors over these components, so the logarithm of the restricted
polynomial is a sum of logarithms supported on individual components.
Taking the monomial coefficient gives
\begin{align*}
 D_X(\mathbf z)|_{z_e=0\ (e\notin S)}&=\prod_{i=1}^l D_{S_i}(\mathbf z),\\
 [\mathbf z^\nu]\log D_X(\mathbf z)
 &= [\mathbf z^\nu]\sum_{i=1}^l\log D_{S_i}(\mathbf z)=0\quad(l>1).
\end{align*}
After setting all edge variables equal to $z$, the coefficient of
degree $k$ is a sum over connected edge multisets of total size $k$.
Each contribution carries the coefficient of its multivariate monomial
in the logarithm, and only finitely many translation classes occur at
fixed $k$. Denote the set of these classes by $\mathcal C_k$, the
corresponding logarithmic coefficient by $c_\nu\in\QQ$, and the coordinate
spans of its support by $r_i(\nu)$. Write $D_{\mathbf n}$
for the polynomial of the free box with $n_i$ sites along coordinate $i$.
Each placement contributes the same coefficient, since setting the
variables outside its support to zero removes dependence on the rest of
the graph. The product of the placement counts along the three axes
therefore gives, for all $n_i>k$,
\begin{align}
 [z^k]\log D_{\mathbf n}
 &=\sum_{\nu\in\mathcal C_k}c_\nu\prod_{i=1}^3(n_i-r_i(\nu)),\label{eq:rectangular-coeff}\\
 [z^k]F&=\lim_{n\to\infty}\frac{[z^k]\log D_{(n,n,n)}}{n^3}
 =\sum_{\nu\in\mathcal C_k}c_\nu.\label{eq:bulk-coeff}
\end{align}
One finite difference in each coordinate extracts the bulk coefficient
from the placement counts. Exponentiating the resulting expression
recovers the normalized partition function as a limit of alternating
products of finite-box polynomials.
Writing $\nabla_i f(\mathbf n)=f(\mathbf n+\mathbf e_i)-f(\mathbf n)$ and observing that
\[
 \nabla_1\nabla_2\nabla_3\prod_{i=1}^3(n_i-r_i)=1,
\]
we deduce, coefficientwise, that
\begin{align*}
 F&=\lim_{\min n_i\to\infty}\nabla_1\nabla_2\nabla_3\log D_{\mathbf n},\\
 G&=\lim_{\min n_i\to\infty}
 \prod_{\varepsilon\in\{0,1\}^3}
 D_{\mathbf n+\varepsilon}^{(-1)^{3-|\varepsilon|}}.
\end{align*}
Each factor, including each inverse, has integer coefficients and
constant coefficient one. Integrality persists under the coefficientwise
limit, as well as under formal differentiation and inversion of a unit
with constant coefficient one. It follows that
\[
 G\in1+z\ZZ[[z]],\qquad G^{-1}\in1+z\ZZ[[z]],\qquad H=G'G^{-1}\in\ZZ[[z]].
\]
Because free boxes are bipartite, $|A|\equiv0\pmod2$ whenever
$\partial A=0$, so $D_X(-z)=D_X(z)$ and $F(-z)=F(z)$. Every nonempty
even support has size at least four, and elementary plaquettes contribute
at degree four in the bulk sum \eqref{eq:bulk-coeff}. Thus $\ord F=4$
and $F\ne0$.

The connected supports relevant at fixed degree $k$ also determine the
periodic limit. In a periodic box $X$ whose side lengths exceed $2k$,
each such support lifts uniquely to the infinite lattice up to
translation. Each class in $\mathcal C_k$ consequently admits
$|V(X)|$ placements, giving
\[
 [z^k]\frac{\log D_X}{|V(X)|}=\sum_{\nu\in\mathcal C_k}c_\nu=[z^k]F.
\]
This establishes the periodic-limit assertion.
\end{proof}

\begin{lemma}[Analytic realization]\label{lem:analytic}
The preceding limits define analytic germs at zero. For graphs of maximum degree at most $\Delta\ge1$, the corresponding normalized logarithms are uniformly bounded on $|z|\le (8\Delta^2)^{-1}$.
\end{lemma}
\begin{proof}
We bound the logarithm by deleting vertices one at a time. A bound on
each deletion ratio, uniform in the graph size, keeps the ratio away
from zero and allows its logarithm to be summed over the vertices.
Set $R=(8\Delta^2)^{-1}$. For a vertex $v$, an even edge set either
avoids $v$ or has a unique connected component containing it. This
decomposition yields
\begin{equation}\label{eq:deletion}
 D_X=D_{X-v}+\sum_{A\ni v}z^{|A|}D_{X-V(A)},
\end{equation}
where the sum runs over nonempty connected even edge sets incident to
$v$. Whenever $|A|=j$, one has $|V(A)|\le j+1$. Doubling each edge of
$A$ gives an Eulerian multigraph and hence a closed walk of length $2j$
based at $v$. The walk determines the original edge set, so bounding the
number of such walks gives
\[
 \#\{A\ni v:|A|=j\}\le\Delta^{2j}.
\]
We proceed by induction on $|V(X)|$, with $D_{\varnothing}=1$ for the
empty graph. Suppose that $|D_Y/D_{Y-w}-1|\le1/3$ holds for all
strictly smaller graphs $Y$. To bound the ratio that multiplies each
term of \eqref{eq:deletion} after division by $D_{X-v}$, start with
$Y_0=X-v$ and delete the remaining $l=|V(A)|-1$ vertices of $A$ in
succession, ending at $Y_l=X-V(A)$. For $|z|\le R$, the induction
hypothesis gives
\begin{align*}
 \left|\frac{D_{Y_{i+1}}}{D_{Y_i}}\right|&\le(1-1/3)^{-1}\le2,\\
 \left|\frac{D_{X-V(A)}}{D_{X-v}}\right|&\le2^l\le2^j,\\
 \left|\frac{D_X}{D_{X-v}}-1\right|
 &\le\sum_{j\ge1}\Delta^{2j}|z|^j2^j
 \le\sum_{j\ge1}4^{-j}=\tfrac13.
\end{align*}
The deletion ratios lie in a disk about one where the logarithm can be
taken with value zero at the origin. In particular, the ratios are
nonzero and the normalized logarithm satisfies
\[
 \left|\log\frac{D_X}{D_{X-v}}\right|\le\sum_{j\ge1}\frac{3^{-j}}j=\log(3/2).
\]
The logarithms of successive deletion ratios telescope to the
logarithm of the whole partition polynomial. Thus
$|\log D_X|\le |V(X)|\log(3/2)$. Cauchy's inequality now gives, for
$0<\rho<R$,
\[
 \left|[z^k]\frac{\log D_X}{|V(X)|}\right|\le \log(3/2)R^{-k},
 \qquad \sum_{k\ge0}(\rho/R)^k<\infty.
\]
The summable majorant on $|z|\le\rho$ converts the coefficientwise
limits of Lemma~\ref{lem:int} into locally uniform limits on $|z|<R$.
This proves analytic convergence for free boxes and periodic boxes as
their side lengths tend to infinity.

To recover the physical observables of \eqref{eq:defs}, restore the
spin and bond factors in the finite spin partition sum
$\mathfrak Z_X(\beta)$. In the high-temperature expansion
\cite[Section~3.7]{friedli}, the spin sum vanishes whenever an odd number
of selected bonds meet a vertex and contributes the same factor for
every even edge set. Explicitly,
\begin{align*}
 e^{\beta J\sigma_v\sigma_w}&=\cosh(\beta J)(1+z\sigma_v\sigma_w),\\
 \mathfrak Z_X(\beta)&=(\cosh\beta J)^{|E(X)|}
 \sum_{A\subset E(X)}z^{|A|}\sum_{\sigma}\prod_{v\in V(X)}\sigma_v^{\deg_A(v)}\\
 &=2^{|V(X)|}(\cosh\beta J)^{|E(X)|}D_X(z).
\end{align*}
The factor $\cosh(\beta J)=(1-z^2)^{-1/2}$ uses the branch equal to
one at zero. As $|E(X_N)|/|V(X_N)|\to3$ along the box sequence, this
factor gives the explicit bond contribution to the pressure. The
partition function per site is the exponential of the pressure. The
internal energy is the negative $\beta$-derivative of the pressure
at fixed $J$. Thus
\begin{align*}
 P&=\lim_N|V(X_N)|^{-1}\log\mathfrak Z_{X_N}=\log2-\tfrac32\log(1-z^2)+F,\\
 \mathcal Z&=e^P=2(1-z^2)^{-3/2}G,\\
 \mathcal U&=-\partial_\beta P=-J(1-z^2)\left(\frac{3z}{1-z^2}+H\right).
\end{align*}
\end{proof}

The reduction in Appendix~\ref{app:isoint} uses Taylor coefficients of
a shifted series. These coefficients remain meaningful in characteristic
two even when the factorials relating them to ordinary derivatives
vanish. For a series $g$ in a variable $z$, the Hasse derivative
$D_z^{[j]}g$ is defined by
$g(z+w)=\sum_{j\ge0}D_z^{[j]}g(z)w^j$. In characteristic zero this
coefficient is $g^{(j)}/j!$. For $g(z)=\sum_{n\ge0}g_nz^n$, the
binomial formula gives
\[
 D_z^{[j]}g(z)=\sum_{n\ge0}\binom{n+j}{j}g_{n+j}z^n,
\]
so that $D_z^{[j]}\ZZ[[z]]\subseteq\ZZ[[z]]$. For any unit $g$, we define
\begin{equation}\label{eq:aj}
 a_j(g)=\frac{D_z^{[j]}g}{g},\qquad a_0(g)=1.
\end{equation}
Since $G^{-1}$ also has integer coefficients by Lemma~\ref{lem:int},
the normalized Hasse derivatives of $G$ are integral and can be reduced
coefficientwise modulo two.
\section{Modular products and the isotropic derivative tower}\label{app:isoint}

Let $G=e^F$ be the normalized partition function per site in the isotropic
high-temperature coordinate $z$ of \eqref{eq:defs}. Appendix~\ref{sec:graph}
establishes its integral Taylor series and its coefficientwise realization
from periodic boxes. After reducing $G$ coefficientwise to $\overline G$
over $\kk=\mathbb F_2$, Section~\ref{sec:determinant} connects it to a constant-term series. Here we develop its modular representation. Theta series give an auxiliary cyclic tower;
Proposition~\ref{prop:actual} identifies a rational base change of that tower
with the fields generated by the normalized Hasse derivatives of the Ising
unit. The resulting exact degrees and the weighted span bound in
Theorem~\ref{thm:growth} supply the arithmetic inputs to the
characteristic-zero proofs in Appendix~\ref{app:isoarith}.

\subsection{The modular representation}\label{sec:modular}
Bertin's Mahler-measure formula parametrizes the constant-term function
$\Phi$ from Proposition~\ref{prop:det} by modular products. Combined with
the determinant identity, this parametrization expresses $\overline G$ in
the physical isotropic coordinate $z$, the variable in which its derivatives
are taken. Throughout the modular and theta calculations, $q$ and $s$ are
auxiliary formal parameters. The symbol $q$ refers to the squared longitudinal
coupling only in the anisotropic analysis of Section~\ref{aniso:section}. Define
\[
 \Eprod(q)=\prod_{n\ge1}(1-q^n),\qquad
 \Dprod(q)=\prod_{n\ge1}(1-q^n)^{n^2}.
\]
Both products are well-defined formal units. Set
\begin{equation}\label{eq:v}
 v(s)=s\left(\frac{\Eprod(s^2)\Eprod(s^{12})}{\Eprod(s^4)\Eprod(s^6)}\right)^6,
 \qquad \kappa(s)=v(s)+v(s)^{-1}.
\end{equation}
Bertin's Mahler-measure theorem \cite[Theorem~1.1(1)]{bertin} then yields the formal identity
\begin{equation}\label{eq:bertin}
 \kappa(s)\Phi(1/\kappa(s))=
 s^{-1}\frac{\Dprod(s^4)^8\Dprod(s^{12})^{24}}{\Dprod(s^2)^4\Dprod(s^6)^{12}}.
\end{equation}
The passage from Bertin's Mahler-measure formula to \eqref{eq:bertin} is detailed in Appendix~\ref{app:modular}.

For the remainder of this appendix we work over $\kk$ and omit the
reduction bars on the products $\Eprod,\Dprod$. By Frobenius,
$\Eprod(q^2)=\Eprod(q)^2$, and the same identity holds for $\Dprod$.
The reduction of $v(s)$ then provides the isotropic coordinate
\begin{equation}\label{eq:zmod}
 z=s\left(\frac{\Eprod(s^3)}{\Eprod(s)}\right)^{12},
\end{equation}
which has order one and leading coefficient one, and therefore admits a unique formal inverse $s=s(z)$.

\begin{lemma}[Eta-product identity]\label{lem:eta}
In this uniformizer,
\begin{equation}\label{eq:eta}
 \frac{\Eprod(s)^9}{\Eprod(s^3)^3}=(1+z)^{-1}.
\end{equation}
If $\Delta(q)=q\Eprod(q)^{24}$, then
\begin{equation}\label{eq:delta}
 \Delta(s)=\frac{z}{(1+z)^4},\qquad
 \Delta(s^3)=\frac{z^3}{(1+z)^4}.
\end{equation}
\end{lemma}
The proof is given in Appendix~\ref{app:modular}.

Setting $\kappa=z+z^{-1}$ and $t=1/\kappa=z/(1+z^2)$ in characteristic two, we deduce from \eqref{eq:det} and \eqref{eq:bertin} that
\begin{align*}
 \overline\Phi(t)&=\frac{z}{s(1+z^2)}\Dprod(s)^{24}\Dprod(s^3)^{72},\\
 \overline G^2&=(1+z)^4\frac zs\Dprod(s)^{24}\Dprod(s^3)^{72}\\
 &=(1+z)^4\left(\frac{\Eprod(s^3)}{\Eprod(s)}\right)^{12}
 \Dprod(s)^{24}\Dprod(s^3)^{72}\\
 &=\left(\Eprod(s)^{-6}\Eprod(s^3)^3\Dprod(s)^3\Dprod(s^3)^9\right)^8.
\end{align*}
Here the final equality uses the relation $(1+z)^4=\Eprod(s^3)^{12}/\Eprod(s)^{36}$ from \eqref{eq:eta}. By the injectivity of squaring,
\begin{equation}\label{eq:GJ}
 \boxed{\ \overline G(z)=\mathcal J(z)^4,\quad
 \mathcal J(z)=\Eprod(s)^{-6}\Eprod(s^3)^3\Dprod(s)^3\Dprod(s^3)^9.\ }
\end{equation}
The inverse of \eqref{eq:zmod} expresses each factor on the right as a
series in the high-temperature variable. In characteristic two, the
fourth power in \eqref{eq:GJ} has nonzero Hasse coefficients only at
orders divisible by four. To determine the fields those coefficients generate,
we first construct a theta basis in an auxiliary coordinate and then
recover it from the normalized derivatives of the Ising unit.

\subsection{Theta fields and normalized Hasse derivatives}\label{sec:theta}
At each dyadic level, theta series indexed by odd residue classes give
a basis for a cyclic extension of a rational function field over $\kk$.
Grouping their exponents by residue class recovers that basis from the
normalized Hasse derivatives of an auxiliary modular unit. The resulting
fields are related to the Ising derivatives in Section~\ref{sec:actual}.
The same extraction controls polynomial weight, which is needed for the
pole comparison in Section~\ref{sec:weight}.

Specializing the Jacobi triple product \cite[Eq.~(20.5.9)]{dlmf} yields the expansion (see Appendix~\ref{app:modular})
\[
 \Delta(q)=\sum_{n>0,\ n\ {\rm odd}}q^{n^2}.
\]
Set $x=\Delta(q)$, denote its inverse by $q=q_0(x)$, and put $\psi(x)=\Eprod(q_0(x))^{-3}$, so that $q_0=x\psi^8$. For a dyadic integer $d=2^{m-2}$ with $m\ge2$, let $M=4d=2^m$ and define
\begin{equation}\label{eq:theta}
 \Theta_{m,r}(q)=\sum_{k\in\ZZ}q^{(r+Mk)^2},\qquad
 u_{m,r}(x)=\left(\frac{\Theta_{m,r}(q)}{\Delta(q)}\right)^{1/8}_{q=q_0(x)}
 \quad(r\text{ odd}).
\end{equation}
Because the exponents in both numerator and denominator are congruent to one modulo eight, this eighth root exists in the formal field. Taking indices modulo $M$ and up to sign gives $d$ representatives $r=1,3,\ldots,2d-1$. We define the corresponding fields by
\[
 K_d=\kk(x)(u_{m,r}:1\le r<2d,\ r\text{ odd}),\qquad K_1=\kk(x).
\]

The degrees and cyclic Galois groups agree with those of Igusa's tower
\cite[pp.~103--105]{igusa}. Appendix~\ref{app:theta} establishes the
identification and derives the basis and pole formulas from theta
addition identities.

\begin{proposition}[Degree, Galois action and poles]\label{prop:theta}
The fields $K_d$ are nested as $d$ doubles, with
\[
 [K_d:\kk(x)]=d,\qquad
 \Gal(K_d/\kk(x))\simeq (\ZZ/4d\ZZ)^\times/\{\pm1\}\simeq C_d.
\]
The $d$ theta elements in \eqref{eq:theta} form a basis, on which the class of $c$ acts by $u_{m,r}\mapsto u_{m,cr}$. Moreover, each $u_{m,r}$ is integral over $\kk[x]$ and satisfies
\begin{equation}\label{eq:thetaprod}
 \prod_r u_{m,r}=x^{d(d^2-1)/6},\qquad
 \pole_\infty(u_{m,r})=(d^2-1)/6,
\end{equation}
where the pole order of $x$ is normalized to one at every place above infinity.
\end{proposition}
Appendix~\ref{app:theta} proves this proposition.

\begin{lemma}[Extraction of theta fields by Hasse jets]\label{lem:extract}
Put $A_j=D_x^{[j]}\psi/\psi$ and $B_j=x^j A_j$. Then
\begin{equation}\label{eq:extract}
 K_d=\kk(x)(A_0,A_1,\ldots,A_{d-1}).
\end{equation}
When each $B_j$ is assigned weight $j$, every $u_{m,r}$ is a polynomial in $B_1,\ldots,B_{d-1}$ of weight at most $8(d-1)/7$. Furthermore, each $B_j$ is integral over $\kk[x]$.
\end{lemma}
\begin{proof}
The normalized Taylor expansions in $x$ and $q$ are related by a
triangular change in derivative index. In the $q$ coordinate, the
residues of odd squares modulo $8d$ separate the theta classes.
The triangular change will then give their expressions in the
$x$-derivatives and bound the weights of those expressions.
Let $R(v)=\psi(x(1+v))/\psi(x)=\sum B_jv^j$, so that the normalized change in $q_0=x\psi^8$ is
\[
 T(v)=(1+v)R(v)^8-1=v+\sum_{j\ge1}B_j^8(v^{8j}+v^{8j+1}).
\]
Define the series $C(t)$ by
\[
 \frac{\Delta(q(1+t))}{\Delta(q)}=(1+t)C(t)^8,
 \qquad C(t)=\sum_{j\ge0}C_jt^j,
\]
where $q=q_0(x)$; this factorization is well-defined because all exponents are odd squares. Inverting the normalized substitution yields $C(T(v))R(v)=1$, or equivalently $C=R(V)^{-1}$ with $V=T^{-1}$. Writing $V(t)=\sum_{n\ge1}v_nt^n$, we deduce from $T(V)=t$ that
\begin{align*}
 v_1&=1,\\
 v_n&=\sum_{j\ge1} B_j^8[t^n](V^{8j}+V^{8j+1})\quad(n\ge2).
\end{align*}
Each nonzero summand of $[t^n]V^k$ has the form $\prod_{i=1}^k v_{n_i}$ with $n_i\ge1$, $\sum n_i=n$, and $n_i<n$, so induction gives
\[
 \wt\left(B_j^8\prod_i v_{n_i}\right)
 \le 8j+\tfrac87\sum_i(n_i-1)
 =8j+\tfrac87(n-k)\le\tfrac87(n-1).
\]
Setting $r_n=[t^n]R(V(t))$, we obtain
\[
 r_n=\sum_{i=1}^n B_i[t^n]V^i,
 \qquad C_n=\sum_{i=1}^n r_i C_{n-i}\quad(n\ge1),\qquad C_0=1.
\]
From these recursions it follows that
\begin{equation}\label{eq:Cweight}
 C_j=B_j+\text{a polynomial in }B_1,\ldots,B_{j-1},\qquad \wt(C_j)\le\tfrac87j.
\end{equation}
Indeed, in $R(V)$ the contribution of $B_iV^i$ to degree $j$ has weight at most $i+8(j-i)/7$, and taking the multiplicative inverse preserves this linear weight bound; moreover, $B_j$ appears with coefficient one while all remaining indices are smaller.

For $j<d$, Lucas' congruence (or the identity $(1+t)^d=1+t^d$) implies that $\binom{(n^2-1)/8}{j}\bmod2$ depends only on $(n^2-1)/8$ modulo $d$. For odd $n,r$,
\[
 (n^2-1)/8\equiv(r^2-1)/8\pmod d
 \quad\Longleftrightarrow\quad n\equiv\pm r\pmod{4d}.
\]
For $d\ge2$, this equivalence follows because one of $n-r,n+r$ has 2-adic valuation one, while the case $d=1$ is immediate. The $d$ exponents associated with the chosen representatives therefore constitute precisely the residues modulo $d$, yielding
\[
 C_j=\sum_r \binom{(r^2-1)/8}{j}u_{m,r}\quad(0\le j<d).
\]
Ordered by the residues $0,\ldots,d-1$, the matrix of binomial coefficients is triangular with diagonal entries equal to one, so inversion expresses each theta element as a linear combination of the $C_j$. Combining this with the triangular transformation \eqref{eq:Cweight} establishes \eqref{eq:extract}, the asserted weight bound, and, upon choosing $d>j$, the integrality of $B_j$.
\end{proof}

\subsection{Derivative fields of the normalized partition function}\label{sec:actual}
Lemma~\ref{lem:extract} identifies the auxiliary fields through the
derivatives of $\psi$, while \eqref{eq:GJ} expresses the reduced Ising unit
as a modular product. To connect them, we use a rational change of coordinate
and an odd power of that product. At each finite level, a product identity
separates an odd power of $\psi$ from a factor in a lower field and a high
Frobenius power. The last factor has no positive-order Taylor coefficients
below the cutoff, and the odd exponent can be inverted in the resulting
normalized expansion.

\begin{lemma}[Separability in a formal Laurent field]\label{lem:sep}
Every element of $\kk((x))$ algebraic over $\kk(x)$ is separable.
\end{lemma}
\begin{proof}
Suppose that the monic irreducible minimal polynomial $P(x,Y)$ of such an element $h$ satisfied $P_Y=0$. Differentiating $P(x,h)=0$ would then yield $P_x(x,h)=0$, and because $P$ is monic we have $\deg_Y P_x<\deg_Y P$, forcing $P_x=0$. Consequently, every coefficient of $P$ lies in $\kk(x^2)$ and every power of $Y$ occurring in $P$ is even, so $P$ is a square in $\kk(x)[Y]$, contradicting its irreducibility.
\end{proof}

\begin{lemma}[An exact finite-level product identity]\label{lem:gauge}
For each dyadic $d$, there exist $V_d\in K_d$ and a formal unit $W_d$ such that
\begin{equation}\label{eq:Dgauge}
 \Dprod(q_0(x))^7=\psi(x)^{\lambda_d}V_d(x)W_d(x)^{8d},
 \qquad \lambda_d=-\frac{56d^4-20d^2-21}{45}.
\end{equation}
Moreover, $V_d$ is a unit at zero on the formal branch fixed by \eqref{eq:Dgauge}, and its divisor is supported above $x=0,\infty$. Here, for $g\in1+x\kk[[x]]$ and $\alpha\in\ZZ_2$, the power $g^\alpha$ is defined as the $x$-adic limit of $g^{a_n}$ for integers $a_n\to\alpha$ in $\ZZ_2$.
\end{lemma}
\begin{proof}
The arithmetic of the odd residue classes modulo $4d$ ensures that
replacing each exponent by its representative's exponent leaves an
$8d$th power. We first justify the exponent convention used to isolate
this factor. Whenever $a\equiv b\pmod{2^n}$,
\[
 g^a/g^b=(g^{(a-b)/2^n})^{2^n}\equiv1\pmod{x^{2^n}}.
\]
The identities $g^{\alpha+\beta}=g^\alpha g^\beta$ and $(g^\alpha)^\beta=g^{\alpha\beta}$ follow by continuity from the corresponding integer laws; in particular, raising to any odd integer power defines an automorphism of the formal unit group.

With $M=4d$, set
\[
 B_{M,r}(q)=\prod_{n>0,\ n\equiv\pm r\ (M)}(1-q^n).
\]
Applying the Jacobi triple product \cite[Eq.~(20.5.9)]{dlmf} with $Q=q^{M^2}$ and $p=q^{M(2d-r)}$ yields
\begin{equation}\label{eq:triple}
 u_{m,2d-r}=q^{((2d-r)^2-1)/8}\Eprod(q)^{4d^2-3}B_{M,r}(q)^d,
 \qquad q=q_0(x).
\end{equation}
Indeed, for $1\le s<M/2$,
\begin{align*}
 \Theta_{m,s}&=q^{s^2}\sum_{k\in\ZZ}(q^{Ms})^{2k}(q^{M^2})^{k^2}\\
 &=q^{s^2}\Eprod(q^{2M^2})
 \prod_{j\ge1}(1-q^{M^2(2j-1)+2Ms})
 (1-q^{M^2(2j-1)-2Ms}).
\end{align*}
Setting $s=2d-r$ and $M=4d$, we find that the two exponents become
\[
 M^2(2j-1)\pm2M(2d-r)=
 \begin{cases}2M(Mj-r),&+;\\2M(M(j-1)+r),&-.
 \end{cases}
\]
Because $2M$ is a power of two, Frobenius yields
\begin{align*}
 \Theta_{m,2d-r}&=q^{(2d-r)^2}\Eprod(q^{2M^2})B_{M,r}(q)^{2M}\\
 &=q^{(2d-r)^2}\Eprod(q)^{2M^2}B_{M,r}(q)^{2M},\\
 \Theta_{m,2d-r}/\Delta(q)&=q^{(2d-r)^2-1}\Eprod(q)^{32d^2-24}B_{M,r}(q)^{8d}.
\end{align*}
Taking eighth roots then establishes \eqref{eq:triple}.

For each positive odd integer $n$, let $r(n)$ denote its representative modulo $M$ up to sign. Then
\begin{align*}
 \prod_{n\ {\rm even}}(1-q^n)^{n^2}&=\Dprod(q^2)^4=\Dprod(q)^8,\\
 \prod_{n\ {\rm odd}}(1-q^n)^{n^2}&=\Dprod(q)^{-7},\\
 n=\pm r(n)+4dk\quad&\Longrightarrow\quad
 n^2-r(n)^2=\pm8dkr(n)+16d^2k^2.
\end{align*}
Accordingly, the formal unit
\[
 W(q)=\prod_{n\ {\rm odd}}(1-q^n)^{(r(n)^2-n^2)/(8d)}
\]
satisfies
\[
 \prod_r B_{M,r}(q)^{r^2}=\Dprod(q)^{-7}W(q)^{8d}.
\]
Multiplying \eqref{eq:triple} with exponents $r^2$ gives
\[
 \mathcal U_d:=\prod_r u_{m,2d-r}^{r^2}
 =q^{A_d}\Eprod(q)^{(4d^2-3)B_d}\Dprod(q)^{-7d}W^{8d^2},
\]
where, upon writing $r=2i+1$ for $0\le i<d$,
\begin{align*}
 B_d&=\sum_r r^2=4\sum_{i=0}^{d-1}i^2+4\sum_{i=0}^{d-1}i+d=\frac{d(4d^2-1)}3,\\
 \sum_r r^3&=d^2(2d^2-1),\\
 \sum_r r^4&=\frac{d(48d^4-40d^2+7)}{15},\\
 8A_d&=\sum_r r^2((2d-r)^2-1)\\
 &=(4d^2-1)B_d-4d\sum_r r^3+\sum_r r^4\\
 &=\frac{4d(d^2-1)(2d^2-3)}{15}.
\end{align*}
Substituting $q=x\psi^8$ and $\Eprod(q)=\psi^{-1/3}$, we obtain
\begin{align*}
 \lambda_d&=\frac{8A_d}{d}-\frac{(4d^2-3)B_d}{3d}\\
 &=\frac{4(d^2-1)(2d^2-3)}{15}-\frac{(4d^2-3)(4d^2-1)}9\\
 &=-\frac{56d^4-20d^2-21}{45}\in\ZZ_2^*.
\end{align*}
Consequently,
\begin{align*}
 \mathcal U_d&=x^{A_d}\bigl(\psi^{\lambda_d}\Dprod(q_0)^{-7}W^{8d}\bigr)^d,\\
 V_d&=\Dprod(q_0)^7\psi^{-\lambda_d}W^{-8d},\qquad
 V_d^d=x^{A_d}/\mathcal U_d,\\
 \Dprod(q_0)^7&=\psi^{\lambda_d}V_dW^{8d}.
\end{align*}
It follows from the defining product that $V_d\in1+x\kk[[x]]$. Since $d$ is dyadic,
\[
 V_d^d\in K_d\quad\Longrightarrow\quad K_d(V_d)/K_d\text{ purely inseparable}.
\]
On the other hand, Lemma~\ref{lem:sep} ensures that this extension is separable, whence $K_d(V_d)=K_d$. At any finite place $P\nmid x$, \eqref{eq:thetaprod} gives
\begin{align*}
 0&=v_P\left(x^{d(d^2-1)/6}\right)=\sum_r v_P(u_{m,r}),\\
 v_P(u_{m,r})&\ge0\quad\Longrightarrow\quad v_P(u_{m,r})=0,\\
 d\,v_P(V_d)&=A_dv_P(x)-\sum_r r^2v_P(u_{m,2d-r})=0.
\end{align*}
Hence $V_d$ has neither zeros nor poles away from the fibers over $0$ and $\infty$.
\end{proof}

The modular product for the Ising unit uses two arguments, $s$ and
$s^3$. A common rational coordinate expresses the corresponding arguments
of $\psi$ as $a(y)$ and $b(y)$, allowing us to compare their derivative fields
and to check that the base change preserves the degree of the auxiliary tower.
Introduce the rational coordinate and polynomials
\begin{equation}\label{eq:ab}
 y=\frac z{1+z},\qquad z=\frac y{1+y},\qquad
 b(y)=y(1+y)^3,\qquad a(y)=y^3(1+y).
\end{equation}
By \eqref{eq:delta}, we have $b(y)=\Delta(s)$ and $a(y)=\Delta(s^3)$. Define
\[
 f(y)=\mathcal J\!\left(\frac y{1+y}\right),\qquad U(y)=f(y)^7.
\]
Writing $E_1=\Eprod(s)$ and $E_3=\Eprod(s^3)$, we deduce from \eqref{eq:eta} and the relation $1+z=(1+y)^{-1}$ that $E_3^3=(1+y)^{-1}E_1^9$, whence
\begin{align*}
 \psi(a)&=E_3^{-3}=(1+y)E_1^{-9}=(1+y)\psi(b)^3,\\
 E_1^{-6}E_3^3&=(1+y)^{-1}E_1^3=(1+y)^{-1}\psi(b)^{-1}.
\end{align*}
Substituting these relations into \eqref{eq:GJ} yields
\begin{equation}\label{eq:psia}
 \psi(a)=(1+y)\psi(b)^3,
 \qquad f=(1+y)^{-1}\psi(b)^{-1}\Dprod(s)^3\Dprod(s^3)^9.
\end{equation}
Now embed $\kk(x)$ into $\kk(y)$ via $x=b(y)$, and set $L_d=\kk(y)K_d$ using the formal branches. For $d\ge2$, the unique quadratic subfield of $K_d$ is $\kk(x,u_{3,1})$, where $u_{3,1}^2+u_{3,1}=x$. After substitution,
\begin{align*}
 b(y)&=y^4+y^3+y^2+y,\\
 b(y)+\wp(y^2)&=y^3+y,\qquad \wp(T)=T^2+T,\\
 \pole_\infty(y^3+y)&=3.
\end{align*}
If $h\in\kk(y)$ has a pole of order $k>0$ at infinity, then
\[
 \pole_\infty(\wp(h))=2k\ne3;
\]
if instead $h$ is regular at infinity, so is $\wp(h)$. Hence $b(y)\notin\wp(\kk(y))$. Because every nontrivial intermediate field of this cyclic extension of order $d$ contains $K_2$, it follows that
\begin{align*}
 K_d\cap\kk(y)&=\kk(x),\\
 [L_d:\kk(y)]&=[K_d:\kk(x)]=d,\\
 \Gal(L_d/\kk(y))&\simeq\Gal(K_d/\kk(x))\simeq C_d.
\end{align*}
Here the equality of degrees follows from the Galois base-change formula, while the case $d=1$ is immediate.

We can compare normalized derivatives after composition through a
triangular system. For any nonconstant $p(y)$ with $p(0)=0$ and $p'\ne0$,
the Hasse chain rule gives
\begin{align*}
 \frac{\psi(p(y+w))}{\psi(p(y))}&=\sum_{i\ge0}a_i(\psi)(p(y))(p(y+w)-p(y))^i,\\
 a_j(\psi\circ p)&=(p')^j a_j(\psi)(p(y))
 +\sum_{i<j} a_i(\psi)(p(y))[w^j](p(y+w)-p(y))^i.
\end{align*}
Inverting this triangular system yields, for $j\ge1$,
\[
 a_j(\psi)(p(y))=(p')^{-j}\left(a_j(\psi\circ p)-\sum_{i<j}a_i(\psi)(p(y))[w^j](p(y+w)-p(y))^i\right).
\]
In our setting, $a'=y^2$ and $b'=(1+y)^2$. For a unit $g$ and an odd integer $c\in\ZZ$, the binomial expansion (valid equally for negative $c$) gives
\begin{align*}
 a_j(g^c)&=c\,a_j(g)+\sum_{l=2}^{j}\binom cl
 \sum_{\substack{i_1+\cdots+i_l=j\\ i_1,\ldots,i_l\ge1}}\prod_{k=1}^l a_{i_k}(g)\\
 &=a_j(g)+Q_j(a_1(g),\ldots,a_{j-1}(g)).
\end{align*}
Similarly, for any nonzero rational function $R$,
\[
 a_j(Rg)=a_j(g)+\sum_{i=1}^j a_i(R)a_{j-i}(g).
\]
Since both transformations are invertible by induction on $j$, applying them to $\psi(a)=(1+y)\psi(b)^3$ yields
\[
 \kk(y)(a_j(\psi\circ a):j<d)=\kk(y)(a_j(\psi\circ b):j<d)=L_d.
\]
Thus $L_d$ is both a rational base change of the auxiliary theta field and
the field generated by the normalized derivatives of $\psi\circ b$ of orders
below $d$. The following proposition identifies it with the corresponding
field for a transformed Ising unit and then transfers the result to
$\overline G$.

\begin{proposition}[Derivative fields of the reduced Ising unit]\label{prop:actual}
For every dyadic $N\ge1$,
\begin{equation}\label{eq:actualfield}
 \kk(y)(a_j(U):0\le j<N)=L_N.
\end{equation}
Define
\begin{equation}\label{eq:Sj}
 S_j=[y(1+y)]^j a_j(U),\qquad S_0=1.
\end{equation}
Then $S_0,\ldots,S_{N-1}$ form a $\kk(y)$-basis of $L_N$. Under the identification $y=z/(1+z)$, let $L_N^{(z)}$ denote the field $L_N$ expressed in the $z$-coordinate; then for every dyadic $N$,
\begin{equation}\label{eq:ising-finite-level}
 \kk(z)(\overline{a_j(G)}:0\le j<4N)=L_N^{(z)},
 \qquad [L_N^{(z)}:\kk(z)]=N.
\end{equation}
Consequently, the reduced normalized-derivative field of the actual Ising unit has Galois group
\begin{equation}\label{eq:procyclic}
 \Gal\bigl(\kk(z)(\overline{a_j(G)}:j\ge0)/\kk(z)\bigr)\simeq\ZZ_2.
\end{equation}
Here $\ZZ_2$ denotes the additive group of 2-adic integers endowed with its profinite topology.
\end{proposition}
\begin{proof}
We first identify the field generated by the derivatives within each
truncation. The last involution of this field then yields a linear
independence test for the cleared derivatives, giving a basis that will also
be used in the weighted-growth argument. The fourth-power identity
\eqref{eq:GJ} transfers the field calculation to $\overline G$.

Combining \eqref{eq:psia} and \eqref{eq:Dgauge} gives
\begin{align*}
 U&=(1+y)^{-7}\psi(b)^{-7}\Dprod(s)^{21}\Dprod(s^3)^{63}\\
 &=(1+y)^{-7}\psi(b)^{-7+3\lambda_d}\psi(a)^{9\lambda_d}
 V_d(b)^3V_d(a)^9\Xi_d^{8d}\\
 &=(1+y)^{-7+9\lambda_d}\psi(b)^{-7+30\lambda_d}
 V_d(b)^3V_d(a)^9\Xi_d^{8d}.
\end{align*}
The two $8d$th-power factors combine into a single formal unit
$\Xi_d$. Thus
\begin{equation}\label{eq:Ugauge}
 U=(1+y)^{-7+9\lambda_d}\psi(b)^{c_d}V_d(b)^3V_d(a)^9\Xi_d^{8d},
 \qquad c_d=30\lambda_d-7=\frac{21+40d^2-112d^4}{3},
\end{equation}
where both $c_d$ and $-7+9\lambda_d$ are integers (since $d^2\equiv1\pmod3$ and $d^4\equiv1\pmod5$) and $c_d$ is odd. For $d=1$, this identity reduces to $U=(1+y)^{-10}\psi(b)^{-17}\Xi_1^8$ with $V_1=1$.

At the truncation level $N=8d$, set $A_d^*=(1+y)^{-7+9\lambda_d}V_d(b)^3V_d(a)^9\in L_d^*$ and $B=\psi\circ b$. For any nonzero function $h$, write $\mathscr T_h(w)=h(y+w)/h(y)$. Since $\mathscr T_{\Xi_d^N}(w)\equiv1\pmod{w^N}$ in characteristic two, it follows that
\begin{equation}\label{eq:trunc-gauge}
 \mathscr T_U(w)\equiv\mathscr T_{A_d^*}(w)\mathscr T_B(w)^{c_d}\pmod{w^N}.
\end{equation}
For any separable algebraic function $h$ in $L_d$ with monic minimal polynomial $Q(y,h)=0$, comparing coefficients in $Q(y+w,h(y+w))=0$ yields
\[
 Q_Y(y,h)D_y^{[j]}h=-[w^j]Q\left(y+w,\sum_{i<j}D_y^{[i]}h\,w^i\right).
\]
Because $Q_Y(y,h)\ne0$, induction shows that $D_y^{[j]}h\in L_d$, and hence $\mathscr T_{A_d^*}(w)\bmod w^N$ has coefficients in $L_d$. Meanwhile, Lemma~\ref{lem:extract} together with the chain rule implies that the coefficients of $\mathscr T_B\bmod w^N$ generate $L_N$. Writing $J_N=\kk(y)(a_j(U):j<N)$, we obtain
\[
 J_N\subseteq L_N,
 \qquad \mathscr T_U/\mathscr T_{A_d^*}\equiv \mathscr T_B^{c_d}\pmod{w^N}.
\]
Set $P(w)=\mathscr T_U(w)/\mathscr T_{A_d^*}(w)\bmod w^N$ and $\mathscr T_B=1+\sum_{j\ge1}b_jw^j$. The odd-power recursion established above then gives
\begin{align*}
 b_j&=[w^j]P-Q_j(b_1,\ldots,b_{j-1})\in J_N L_d\qquad(1\le j<N),\\
 L_N&=\kk(y)(b_j:0\le j<N)\subseteq J_NL_d\subseteq L_N.
\end{align*}
Were $J_N\ne L_N$, the subgroup lattice of $C_N$ would force
\[
 J_N\subseteq L_{N/2},\quad L_d\subseteq L_{N/2},\quad
 J_N L_d\subseteq L_{N/2}\subsetneq L_N,
\]
contradicting the preceding equality; consequently, $J_N=L_N$. For $N=2,4,8$, applying the $d=1$ identity and truncating modulo $w^N$ yields
\[
 A_1^*\in\kk(y),\qquad J_NL_1=J_N=L_N.
\]
For $N=1$, we have $J_1=\kk(y)=L_1$.

The basis assertion requires more than field generation. The last
involution $\sigma_N$ of $L_N/L_{N/2}$, for $N\ge2$, is represented by
$c=1+2N$ in $(\ZZ/M\ZZ)^\times/\{\pm1\}$ with $M=4N$. Its action
shifts each residue used in the theta expansion by half the level.
For $N\ge2$ and odd $r$,
\[
 \frac{(cr)^2-r^2}{8}=\frac{N(1+N)r^2}{2}\equiv N/2\pmod N.
\]
From the coefficients $C_j$ in Lemma~\ref{lem:extract}, we obtain
\begin{align*}
 C(t)&\equiv\sum_r u_{m,r}(1+t)^{(r^2-1)/8}\pmod{t^N},\\
 \sigma_N C(t)&\equiv(1+t)^{N/2}C(t)\pmod{t^N}.
\end{align*}
Here we identify the automorphism of $K_N/K_{N/2}$ with its base change $\sigma_N$ on $L_N/L_{N/2}$, using the same symbol prior to substitution. Because $B_j\in K_{N/2}$ for $j<N/2$ and every $B_j$ appearing in $T(v)\bmod v^N$ satisfies $8j<N$, we have
\begin{align*}
 \sigma_N T(v)&\equiv T(v)\pmod{v^N},\\
 1&=\sigma_N(C(T(v))R(v))\equiv
 (1+T(v)^{N/2})C(T(v))\sigma_N R(v)\pmod{v^N},\\
 T(v)^{N/2}&\equiv v^{N/2}\pmod{v^N},\\
 \sigma_N R(v)&\equiv (1+v^{N/2})R(v)\pmod{v^N}.
\end{align*}
Now set $w(v)=b(y(1+v))/b(y)-1$. Since $b'= (1+y)^2$,
\begin{align*}
 w(v)&=\frac{yb'(y)}{b(y)}v+O(v^2)=\frac{v}{1+y}+O(v^2),\\
 w(v)^{N/2}&\equiv (1+y)^{-N/2}v^{N/2}\pmod{v^N}.
\end{align*}
For $B=\psi\circ b$ and $\mathscr R_h(v)=h(y(1+v))/h(y)$, base change therefore yields
\[
 \sigma_N\mathscr R_B\equiv(1+(1+y)^{-N/2}v^{N/2})\mathscr R_B\pmod{v^N}.
\]
The factor $A_d^*$ lies in $L_d\subseteq L_{N/2}$ (with $d=1$ when $N\le8$). Writing $A=(1+y)^{-N/2}$ and using that $c_d$ is odd while $(Av^{N/2})^2=0\bmod v^N$, we deduce from \eqref{eq:trunc-gauge} that
\begin{align*}
 \sigma_N\mathscr R_U&\equiv \mathscr R_{A_d^*}(1+Av^{N/2})^{c_d}\mathscr R_B^{c_d}\\
 &\equiv (1+Av^{N/2})\mathscr R_U\pmod{v^N},\\
 \sigma_N\bigl(y^j a_j(U)\bigr)&=
 y^j a_j(U)+\mathbf1_{j\ge N/2} A\,y^{j-N/2}a_{j-N/2}(U).
\end{align*}
Multiplying by $(1+y)^j$ yields
\begin{equation}\label{eq:invol}
 \sigma_N S_j=\begin{cases}
 S_j,&j<N/2,\\
 S_j+S_{j-N/2},&N/2\le j<N.
 \end{cases}
\end{equation}
Given a linear relation $\sum_{j<N}c_j S_j=0$ with $c_j\in\kk(y)$, equation \eqref{eq:invol} implies
\[
 0=(\sigma_N+1)\sum_{j<N}c_jS_j=\sum_{i<N/2}c_{i+N/2}S_i.
\]
By induction, the upper-half coefficients vanish, and applying the lower-level basis property to $\sum_{i<N/2}c_i S_i=0$ then gives $c_i=0$. Since $[L_N:\kk(y)]=N$, this linearly independent family forms a basis.

Finally, by the triangular odd-power identity, the normalized Hasse derivatives of $f$ generate the same fields as those of $U=f^7$. Because the rational substitution $y=z/(1+z)$ is invertible with nonzero derivative, the corresponding fields for $\mathcal J$ are the $L_N$ expressed in the $z$-coordinate. Equation~\eqref{eq:GJ} then yields
\[
 \overline{a_j(G)}=0\ (4\nmid j),\qquad
 \overline{a_{4j}(G)}=a_j(\mathcal J)^4.
\]
Passing to fourth powers does not change the generated fields over $\kk(z)$, since a root already lying in a separable algebraic Laurent-series field cannot generate a nontrivial purely inseparable extension. Explicitly, set $J_N^{(z)}=\kk(z)(a_j(\mathcal J):j<N)$, so that the preceding triangular transformations give $J_N^{(z)}=L_N^{(z)}$. Because $J_N^{(z)}$ contains $\kk(z)(a_j(\mathcal J)^4:j<N)$ and is both separable and purely inseparable over that subfield, the two fields coincide. Together with the displayed fourth-power identity, this establishes \eqref{eq:ising-finite-level}, and taking the inverse limit of the compatible cyclic Galois groups yields $\ZZ_2$, establishing \eqref{eq:procyclic}.
\end{proof}
\subsection{Ramification estimates and weighted growth}\label{sec:weight}
The unbounded field degrees of Proposition~\ref{prop:actual} suffice for
the characteristic-zero linear obstruction for $G$ in
Appendix~\ref{app:isoarith}. The argument for independence of $H$ and $H'$
also needs a lower bound on the dimensions of spaces spanned by products
of normalized derivatives of $\overline G$ at bounded weight. A polynomial
relation between $H$ and $H'$ would impose a quadratic upper bound on these
dimensions; Theorem~\ref{thm:growth} shows that their ratios to the square
of the weight cutoff are unbounded.
To establish this growth, we compare the pole orders of theta generators at
a higher level with the local ramification estimate at a lower level, and then
count independent products of derivatives.

The local estimate uses pole orders normalized to the base coordinate. For a place $P$ above infinity with integral valuation $v_P$ and ramification index $e_P$, set $\pole_\infty h=-v_P(h)/e_P$ for $h\ne0$ and $\pole_\infty 0=-\infty$, so that $\pole(x)=1$ in $K_d$ and $\pole(y)=1$ in $L_d$, with negative values corresponding to zeros.

\begin{lemma}[Local Hasse bound]\label{lem:local}
Consider a finite separable extension of $\kk((1/x))$ with integral valuation $v$ (with $v(0)=+\infty$), ramification index $e$, and different exponent $\delta$. Setting $\eta=\delta+1-e$, one has
\begin{equation}\label{eq:local}
 v\left(x^j\frac{D_x^{[j]}h}{h}\right)\ge-(2j-1)\eta
 \quad(j\ge1,\ h\ne0).
\end{equation}
\end{lemma}
Appendix~\ref{app:theta} derives this bound by inverting the local
coordinate change at infinity.

\begin{lemma}[The different of the cyclic fields]\label{lem:diff}
In both $K_d/\kk(x)$ and $L_d/\kk(y)$, the infinite place is uniquely and totally ramified, whereas every finite place is unramified. Moreover, the different exponent $\delta_d$ of $K_d/\kk(x)$ at infinity satisfies
\begin{equation}\label{eq:diff}
 \delta_d\le\frac{d^2+d-2}{2}.
\end{equation}
In addition, for every $h\in L_d^*$,
\begin{equation}\label{eq:basebound}
 \pole_\infty\left(y^j\frac{D_y^{[j]}h}{h}\right)\le(4d+2)j\quad(j\ge1).
\end{equation}
\end{lemma}
\begin{proof}
When $d=1$, one has $e=1$ and $\delta=0$, so \eqref{eq:local} yields the bound directly. Assume henceforth that $d\ge2$. The ramification behavior of $K_d$ and the auxiliary estimate \eqref{eq:diff} are established in Appendix~\ref{app:theta}. In the tower for $L_d$, the initial quadratic subextension has Artin--Schreier parameter $y^3+y$, which has odd pole order $3$ and is therefore totally ramified at infinity by \cite[Proposition~3.7.8]{stichtenoth}. Consequently, the inertia group $I_\infty$ of $L_d/\kk(y)$ at infinity satisfies
\[
 I_\infty\longrightarrow C_d/2C_d\simeq C_2\quad\text{surjectively},\qquad
 I_\infty=C_d.
\]
Hence $e_\infty=d$ and $f_\infty=1$, so $L_d$ has a unique infinite place; unramifiedness at finite places is inherited under base change.

To bound the different after base change, we compare the two towers
over the completions at infinity. Set $w=1/x$ and $t=1/y$. The relation
$x=y(1+y)^3$ gives
\[
 w=\frac{t^4}{(1+t)^3},\qquad Q(T)=T^4-w(1+T)^3,\qquad Q_T(t)=w(1+t)^2.
\]
At infinity, $t$ is a uniformizer of $\kk((t))$ with $v_t(w)=4$. Because $Q$ is Eisenstein with respect to $w$, the local extension of degree four admits the integral basis $1,t,t^2,t^3$. The different formula \cite[Theorem~3.5.10 and Proposition~3.5.12]{stichtenoth} therefore yields
\begin{align*}
 e(\kk((t))/\kk((w)))&=4,\qquad
 \delta(\kk((t))/\kk((w)))=v_t(Q_T(t))=4,\\
 e(L_d/K_d)&=4,\qquad v_{L_d}(w)=4d,\\
 \delta(L_d/K_d)&\le v_{L_d}(Q_T(t))=4d.
\end{align*}
Here all valuations are integral valuations on the respective completed fields. By transitivity of the different \cite[Corollary~3.4.12]{stichtenoth},
\begin{align*}
 \delta(L_d/\kk(x))&=\widetilde\delta_d+d\cdot 4\\
 &=\delta(L_d/K_d)+4\delta_d,\\
 \widetilde\delta_d&\le4\delta_d.
\end{align*}
It follows that
\begin{align*}
 \widetilde\delta_d&\le4\delta_d\le2d^2+2d-4,\\
 \frac{\widetilde\delta_d+1-d}{d}&\le2d+1-3/d\le2d+1.
\end{align*}
Finally, invoking Lemma~\ref{lem:local} at the infinite place of $L_d$ and dividing the resulting integral valuation bound by $d$, we obtain
\begin{align*}
 \pole_\infty\left(y^j\frac{D_y^{[j]}h}{h}\right)
 &\le(2j-1)\frac{\widetilde\delta_d+1-d}{d}\\
 &\le(2j-1)(2d+1)\le(4d+2)j.
\end{align*}
This establishes \eqref{eq:basebound}.
\end{proof}

\begin{proposition}[Pole growth of normalized derivatives]\label{prop:pole}
The elements $S_j$ of \eqref{eq:Sj} are integral over $\kk[y]$. For each dyadic $d\ge4$, there exists $1\le j<8d$ such that
\begin{equation}\label{eq:highpole}
 \pole_\infty(S_j)>(4d+3)j.
\end{equation}
\end{proposition}
\begin{proof}
Suppose every derivative below level $8d$ satisfied the local bound
for level $d$. The product identity would impose the same estimate on
the normalized derivatives of $\psi\circ b$. After the coordinate change
and theta extraction, the resulting upper bound would lie below the
known pole order of a theta generator.

Put $N=8d$, $c=4d+2$, $B=\psi\circ b$, and $B_j^U=y^ja_j(U)$, and suppose toward a contradiction that
\begin{equation}\label{eq:pole-assumption}
 \pole_\infty(y^j a_j(U))\le cj\qquad(0\le j<N).
\end{equation}
For any nonzero function $f$, define $\mathscr R_f(v)=f(y(1+v))/f(y)$, and consider the truncated algebra
\[
 \mathcal B_c=\left\{\sum_{j<N}h_jv^j\in L_N[v]/(v^N):\pole_\infty(h_j)\le cj\right\}.
\]
Whenever $A(v)=\sum a_iv^i$ and $B(v)=\sum b_iv^i$ lie in $\mathcal B_c$, one has
\[
 \pole([v^j]AB)\le\max_{0\le i\le j}\{\pole(a_i)+\pole(b_{j-i})\}\le cj.
\]
When $A(0)=1$, writing $A^{-1}=\sum k_jv^j$ yields the recursion
\begin{align*}
 k_0&=1,\qquad k_j=-\sum_{i=1}^j a_i k_{j-i},\\
 \pole(k_j)&\le\max_{1\le i\le j}(ci+c(j-i))=cj.
\end{align*}
Similarly, for odd $q$, expressing $C=1+\sum c_jv^j$ with $C^q=A$ gives
\[
 c_j=a_j-\sum_{l=2}^j\binom ql\sum_{\substack{i_1+\cdots+i_l=j\\ i_k\ge1}}c_{i_1}\cdots c_{i_l},
\]
whence induction implies $\pole(c_j)\le cj$ (with $c=4d+2$). Accordingly, $\mathcal B_c$ is closed under taking inverses and odd roots of elements with constant term one.

For the factor $A_d^*\in L_d$ of \eqref{eq:trunc-gauge}, the local estimate \eqref{eq:basebound} ensures that $\mathscr R_{A_d^*}\in\mathcal B_c$; under \eqref{eq:pole-assumption}, it follows that
\[
 \mathscr R_U\in\mathcal B_c,\qquad
 \mathscr R_B=\left(\mathscr R_U/\mathscr R_{A_d^*}\right)^{1/c_d}\in\mathcal B_c\pmod{v^N}.
\]

The normalized increment of $b$ takes the form
\[
 \frac{b(y(1+v))}{b(y)}-1=
 \frac{v}{1+y}+\frac{yv^2}{(1+y)^2}+\frac{y^2v^3}{(1+y)^3}+\frac{y^3v^4}{(1+y)^3}.
\]
Denote this series by $w(v)$ and its compositional inverse by $v(w)$. Every coefficient of $w$ is integral at infinity with $\pole(w_1)=-1$, so the inverse recursion of Lemma~\ref{lem:local} yields $\pole([w^n]v(w))\le2n-1$. With $B_j=x^ja_j(\psi)$ as in Lemma~\ref{lem:extract}, the chain rule gives
\[
 \sum_{j\ge0}B_j(b(y))w^j=\mathscr R_B(v(w)).
\]
Each summand contributing to $[w^j]\mathscr R_B(v(w))$ has the form
$y^ia_i(B)\prod_{k=1}^i[w^{n_k}]v(w)$ with $\sum n_k=j$, and its pole order is bounded by
\[
 ci+\sum_{k=1}^i(2n_k-1)=ci+2j-i\le(c+1)j.
\]
Hence $\pole(B_j(b))\le(4d+3)j$ for all $j<N$. Because the theta element at level $N$ has weight at most $8(N-1)/7$ in these $B_j$, Lemma~\ref{lem:extract} implies
\[
 \pole(u_{m,r}(b))\le\frac87(4d+3)(8d-1).
\]
On the other hand, since $\deg b=4$, identity \eqref{eq:thetaprod} gives
\begin{align*}
 \pole(u_{m,r}(b))&=\frac{4((8d)^2-1)}6,\\
 \frac{4((8d)^2-1)}6-\frac87(4d+3)(8d-1)&=\frac{2(8d-1)(8d-29)}{21}>0.
\end{align*}
This contradiction to \eqref{eq:pole-assumption} establishes that $\pole(B_j^U)>(4d+2)j$ for some $1\le j<N$. Since $S_j=(1+y)^jB_j^U$, the pole order of $S_j$ exceeds $(4d+3)j$.

It remains to establish the finite-place regularity of $S_j$, which
allows its norm to be used as a polynomial in the growth argument.
Let $P$ be any finite place with $y(P)\notin\{0,1\}$, and choose $d$
satisfying $8d>j$. Because $a_i(\psi)=x^{-i}B_i$ and each $B_i$ is integral over $\kk[x]$, we have
\[
 v_P(a_i(\psi)(b(y)))\ge0,\qquad v_P(a_i(\psi)(a(y)))\ge0.
\]
Furthermore, $v_P(A_d^*)=0$ by the divisor support of $A_d^*$, so at an unramified finite place its normalized Taylor coefficients carry nonnegative valuation. Combining the Hasse chain rule with the coefficient identity \eqref{eq:trunc-gauge} therefore gives
\[
 v_P(a_j(B))\ge0,\qquad v_P(a_j(A_d^*))\ge0,\qquad v_P(a_j(U))\ge0.
\]
At the two remaining finite fibers we use an element of the
derivative field whose normalized Taylor expansion agrees with that of
$U$ through the required order. Select a dyadic integer $D>j$ with $D\ge8$.
By Proposition~\ref{prop:actual}, one may define
\[
 r_D=\left(\sum_{i<D}(-y)^i a_i(U)\right)^{-1}\in L_D.
\]
Expand $U=\sum_n U_n y^n$. In characteristic two, for any dyadic $D$,
\begin{align*}
 \sum_{i<D}\binom ni&=\sum_{i<D}\binom{n\bmod D}{i}
 =\begin{cases}1&D\mid n,\\0&D\nmid n.\end{cases}
\end{align*}
It follows that
\[
 U/r_D=\sum_{i<D}(-y)^i D_y^{[i]}U=\sum_{D\mid n}U_ny^n\in1+y^D\kk[[y^D]].
\]
Writing $U/r_D=R_0(y^D)$ with $R_0(0)=1$ therefore yields
\[
 \frac{U(y+v)}{U(y)}=\frac{r_D(y+v)}{r_D(y)}\frac{R_0(y^D+v^D)}{R_0(y^D)}\equiv\frac{r_D(y+v)}{r_D(y)}\pmod{v^D}.
\]
Hence $a_j(U)=a_j(r_D)$ for all $j<D$.

At a finite unramified place, after extending the residue field, take $s=y-\alpha$ as a local parameter and write $r_D=s^h\epsilon(s)$ with $h\in\ZZ$ and $\epsilon$ a unit. Then
\[
 \frac{r_D(y+v)}{r_D(y)}=(1+v/s)^h\frac{\epsilon(s+v)}{\epsilon(s)}.
\]
Writing $\epsilon(s+v)/\epsilon(s)=\sum_{n\ge0}e_n v^n$, we have $v_P(e_n)\ge0$, and hence
\begin{align*}
 a_j(r_D)&=\sum_{i=0}^j \binom hi s^{-i}e_{j-i},&
 v_P(a_j(U))&\ge-j,\\
 v_P([y(1+y)]^j)&=j\quad(P\mid y(1+y)),&
 v_P(S_j)&\ge0.
\end{align*}
Combined with regularity at all remaining finite places, this proves that $S_j$ is integral over $\kk[y]$.
\end{proof}

\begin{proof}[Proof of Theorem~\ref{thm:growth}]
An integral cleared derivative with a large pole has a norm of high
polynomial degree. The norm is, up to sign, the constant coefficient of
its minimal polynomial, so that polynomial has high weighted degree.
Below this degree, monomials in the coordinate and the derivative are
linearly independent. A basis of a higher tower level over the field
generated by the derivative multiplies this count; the final substitutions
transfer the resulting growth to $\overline G$.

Fix a dyadic integer $d\ge4$ and select $Z=S_j$ as in Proposition~\ref{prop:pole}. Put
\[
 w=3j,\qquad E_0=\kk(y,Z),\qquad e=[E_0:\kk(y)],
 \qquad p=\pole_\infty Z,\qquad h=ep.
\]
Because $Z$ is integral and $E_0$ has a unique, totally ramified rational place at infinity, its norm satisfies
\begin{align*}
 \operatorname{Norm}_{E_0/\kk(y)}(Z)&=\prod_{\sigma}\sigma(Z)\in\kk[y],\\
 \deg_y\operatorname{Norm}_{E_0/\kk(y)}(Z)&=\sum_{\sigma}\pole_\infty(\sigma Z)=ep=h.
\end{align*}
In particular, $h\in\ZZ_{>0}$. Letting $Q(y,T)$ denote the monic minimal polynomial of $Z$ over $\kk(y)$, we obtain
\[
 Q\in\kk[y,T],\qquad Q(y,0)=(-1)^e\operatorname{Norm}(Z),
 \qquad \wt_{1,w}(Q)\ge h.
\]
Monic division over $\kk[y]$ shows that $\ker(\kk[y,T]\to\kk[y,Z])=(Q)$. Since the highest weighted homogeneous components of $Q$ and any nonzero polynomial $A\in\kk[y,T]$ have a nonzero product, it follows that
\[
 \wt(AQ)=\wt(A)+\wt(Q)\ge h.
\]
Consequently, the monomials $\{y^i Z^a:i+wa<h\}$ are linearly independent over $\kk$. The rectangle
\[
 0\le a\le\lfloor h/(2w)\rfloor,\qquad 0\le i<\lfloor h/2\rfloor
\]
lies inside this index set and has cardinality at least
\[
 (1+\lfloor h/(2w)\rfloor)\lfloor h/2\rfloor\ge \frac{h^2}{8w}.
\]
Note that $h\ge p>(4d+3)j$ ensures $h\ge2$.

Now choose a dyadic integer $D$ satisfying
\[
 \max(h,8d)\le D<2\max(h,8d)<4h,
\]
where $h\ge p>(4d+3)j\ge4d+3$. Because $E_0\subseteq L_{8d}\subseteq L_D$, the actual basis $S_0,\ldots,S_{D-1}$ spans $L_D$ over $E_0$, allowing us to extract an $E_0$-basis $v_1,\ldots,v_{D/e}$ from it, with each $v_l$ satisfying $\wt(v_l)\le3(D-1)<12h$. If
\[
 \sum_{l=1}^{D/e}v_l\sum_{i+wa<h}c_{l,i,a}y^i Z^a=0,\qquad c_{l,i,a}\in\kk,
\]
then the linear independence of the $v_l$ over $E_0$ forces each inner sum to vanish, and the monomial independence established above then implies $c_{l,i,a}=0$. Since every resulting product has weight strictly less than $13h$, we deduce
\begin{align*}
 \dim_{\kk}\mathcal W_U(13h)&\ge \frac De\frac{h^2}{8w}\ge\frac{h^3}{8we},\\
 \frac{\dim_{\kk}\mathcal W_U(13h)}{(13h)^2}&\ge \frac{h}{1352we}
 =\frac{p}{1352w}>\frac{4d+3}{4056}.
\end{align*}
As $d\to\infty$ through powers of two, $h\to\infty$ as well, and the ratio diverges along this sequence.

We transport the bound to the physical high-temperature coordinate by
following the definitions of the units in reverse order. First, $U=f^7$
implies
\[
 a_j(U)=\sum_{i_1+\cdots+i_7=j}\prod_{l=1}^7 a_{i_l}(f),
 \qquad \mathcal W_U(N)\subseteq\mathcal W_f(N).
\]
Set $\phi(z)=z/(1+z)$. The following computation is over $\kk=\mathbb F_2$;
in characteristic zero the coefficient in the second line would carry the
additional sign $(-1)^{j-i}$. From $f(y)=\mathcal J(\phi(y))$, one computes
\begin{align*}
 \phi(y+v)-\phi(y)&=\frac{v}{(1+y)(1+y+v)},\\
 [v^j](\phi(y+v)-\phi(y))^i&=\binom{j-1}{i-1}(1+y)^{-i-j},\qquad j\ge i\ge1,\\
 a_j(f)(\phi(z))&=\sum_{i=1}^j\binom{j-1}{i-1}(1+z)^{i+j}a_i(\mathcal J)(z).
\end{align*}
For any monomial $M=y^k\prod_j a_j(f)^{e_j}$ of weight at most $N$, expanding $(1+z)^N M(\phi(z))$ produces terms of the form
\[
 z^k(1+z)^{N-k+\sum_{j,l}(i_{j,l}+j)}
 \prod_{j,l}a_{i_{j,l}}(\mathcal J),\qquad 1\le i_{j,l}\le j,\quad 1\le l\le e_j.
\]
Each such term has weight at most $N+\sum_{j,l}(2i_{j,l}+j)\le4N$, and the resulting map is injective because $\phi$ is an involution and $1+z\ne0$. Finally, identity \eqref{eq:GJ} gives $a_{4j}(\bar G)=a_j(\mathcal J)^4$ together with
\[
 \left(z^k\prod_j a_j(\mathcal J)^{e_j}\right)^4
 =z^{4k}\prod_j a_{4j}(\bar G)^{e_j}.
\]
Because the Frobenius endomorphism is $\kk$-linear and injective, we conclude that
\begin{align*}
 \dim\mathcal W_U(N)&\le\dim\mathcal W_f(N)\le\dim\mathcal W_{\mathcal J}(4N)\\
 &\le\dim\mathcal W_{\bar G}(16N),\\
 \limsup_{N\to\infty}\frac{\dim\mathcal W_{\bar G}(N)}{N^2}&=\infty.
\end{align*}
\end{proof}
\section{Isotropic energy, pressure and meromorphic-coefficient obstructions}\label{app:isoarith}

We work with the isotropic high-temperature germs of \eqref{eq:defs} at
\(z=0\), with \(J\ne0\), and retain \(z\) as the differentiation variable.
We write \(K=\CC(z)\) for the rational-function field.
Appendices~\ref{sec:graph} and \ref{app:isoint} supply analytic realization,
integrality, and the characteristic-two estimates for the normalized
partition function \(G\). The notation $\ell(h)$ and $r(h)$ is as in Section~\ref{sec:igusa-main}. For the energy part of
Theorem~\ref{thm:indep}, the relevant spaces are spanned by products of
those derivatives and powers of the coordinate, with their total weight
bounded. The pressure part requires a further separation of the logarithm
from its derivatives.
Finally, Theorem~\ref{thm:mer} uses an arithmetic algebraization criterion
based on a finite covering of the complex plane.

\subsection{Algebraic independence of energy derivatives}\label{sec:charzero}
The normalized derivatives of $G$ are integral. The proof of Theorem~\ref{thm:nonhol} in Section~\ref{sec:igusa-main} controls the span of individual reduced derivatives. We now control a filtration of products of derivatives and powers of the coordinate to address nonlinear relations involving the internal energy.

\begin{lemma}[Weighted upper bound from a differential equation]\label{lem:hilbert}
Let $g\in1+z\ZZ[[z]]$ and $h=g'/g$. If the ordinary transcendence degree satisfies $\trdeg_{\QQ(z)}\QQ(z)\langle h\rangle\le r<\infty$, then
\begin{equation}\label{eq:upper}
 \dim_{\kk}\mathcal W_{\bar g}(N)=O((N+1)^{r+1}).
\end{equation}
\end{lemma}
\begin{proof}
The bound on transcendence degree guarantees a first algebraic
dependence. Let $r_0\le r$ be the smallest index such that $h^{(r_0)}$ is
algebraic over $\QQ(z,h,\ldots,h^{(r_0-1)})$.
A minimal polynomial relation $Q(z,h,\ldots,h^{(r_0)})=0$ has nonzero
separant $s=Q_{Y_{r_0}}(z,h,\ldots,h^{(r_0)})$. Differentiation yields
\[
 h^{(r_0+1)}=-\frac{Q_z+\sum_{j<r_0}Q_{Y_j}h^{(j+1)}}{s}.
\]
Hence every higher derivative lies in the field generated by
$z,h,\ldots,h^{(r_0)}$, including when $r_0=0$. To control polynomial
products of derivatives, we use a finitely generated algebra inside
this field. Clear denominators so that $Q$ belongs to
$\QQ[z,Y_0,\ldots,Y_{r_0}]$, take $s$ to be its evaluated separant,
and define
\[
 A=\QQ[z,h,\ldots,h^{(r_0)},s^{-1}].
\]
From the differentiated relation and the product rule, we obtain
\begin{align*}
 \partial z&=1,\qquad \partial h^{(i)}=h^{(i+1)}\in A\quad(i<r_0),\\
 \partial h^{(r_0)}&=-s^{-1}\left(Q_z+\sum_{j<r_0}Q_{Y_j}h^{(j+1)}\right)\in A,\\
 \partial s^{-1}&=-s^{-2}\left(s_z+\sum_{j=0}^{r_0}s_{Y_j}h^{(j+1)}\right)\in A,
\end{align*}
where the partial derivatives in the final line are those of the polynomial $Q_{Y_{r_0}}$ evaluated at the jets. Thus $\partial A\subseteq A$, and moreover
\begin{align*}
 \dim A&=\trdeg_{\QQ}\operatorname{Frac}(A)\\
 &=1+\trdeg_{\QQ(z)}\QQ(z,h,\ldots,h^{(r_0)})\le r+1.
\end{align*}
Noether normalization \cite[Theorem~13.3]{eisenbud} gives a polynomial
subalgebra $B=\QQ[t_1,\ldots,t_{s_0}]$, with $s_0=\dim A$, over which
$A$ is a finitely generated module. Choose $B$-module generators
$e_1,\ldots,e_D$ of $A$ containing $1$. For each algebra generator $x_i$
of $A$, multiplication on these module generators has a polynomial
expression
\[
 x_i e_l=\sum_{k=1}^D M_{i,k,l}(t)e_k,\qquad M_{i,k,l}\in B,
 \qquad C_0=\max(1,\deg_t M_{i,k,l}).
\]
Let \(A_n\) be the span over \(\QQ\) of the monomials of total degree at
most \(n\) in the \(x_i\). Each multiplication by a generator raises the
degree of a coefficient in \(B\) by at most \(C_0\), so induction gives
\begin{align*}
 A_n&\subseteq\sum_{k=1}^D B_{\le C_0 n}e_k,\\
 \dim_{\QQ}A_n&\le D\binom{C_0 n+s_0}{s_0}=O((n+1)^{s_0})=O((n+1)^{r+1}).
\end{align*}
Here $B_{\le C_0 n}$ denotes the space of polynomials in $B$ of total
degree at most $C_0 n$. The estimate uses the number of module
generators and is valid even when they are linearly dependent over \(B\).

Write the algebra generators as $x_1,\ldots,x_q$. Since each derivative
belongs to \(A\), we can fix an integer $C\ge1$ such that
$x_i'\in A_{C+1}$ for every $i$. Differentiating a monomial replaces a
single factor by its derivative, so the product rule gives
\[
 \partial A_n\subseteq A_{n+C},\qquad h A_n\subseteq A_{n+1}.
\]
Since $a_0=1$ and $(j+1)a_{j+1}=a_j'+ha_j$, induction yields
\[
 a_j\in A_{Cj}\quad\Longrightarrow\quad
 a_{j+1}\in A_{C(j+1)}.
\]
Consequently, $z^k\prod_j a_j^{e_j}\in A_{k+C\sum je_j}\subseteq A_{CN}$
whenever $k+\sum je_j\le N$. Each such monomial has integral coefficients
because the Hasse derivatives of \(g\) and the inverse of the unit \(g\)
have integral coefficients. The constant-field version of
Lemma~\ref{lem:descent} bounds the dimension of the reduced span
\eqref{eq:weight} by the dimension before reduction, and hence
\[
 \dim_{\kk}\mathcal W_{\bar g}(N)\le\dim_{\QQ}A_{CN}\le C_1(CN+1)^{r+1}.
\]
This establishes \eqref{eq:upper}.
\end{proof}

\begin{proposition}[Independence of the energy jets]\label{prop:rank2}
The series $H,H'$ are algebraically independent over $\CC(z)$.
\end{proposition}
\begin{proof}
Suppose that some polynomial $0\ne Q\in\CC[z,X,Y]$ satisfies
$Q(z,H,H')=0$. Lemma~\ref{lem:descent}, applied to the finite collection
of monomials in $H,H'$ appearing in $Q$, gives a nonzero polynomial
relation with rational coefficients. Either $H$ is algebraic over
$\QQ(z)$ or $H'$ is algebraic over $\QQ(z,H)$. In the latter case the
minimal polynomial relation for $H'$ has nonzero separant. The
differentiation formula in Lemma~\ref{lem:hilbert} then places
$H''\in\QQ(z,H,H')$. In either case, the same differentiation argument
bounds the transcendence degree of the field generated by all the derivatives:
\[
 \trdeg_{\QQ(z)}\QQ(z)\langle H\rangle\le1.
\]
With \(g=G\) and \(h=H\), the upper bound \eqref{eq:upper} then gives
$\dim_{\kk}\mathcal W_{\overline G}(N)\le C(N+1)^2$.
Theorem~\ref{thm:growth} gives the incompatible unbounded ratio in
\eqref{eq:superq}:
\[
 \limsup_{N\to\infty}\frac{\dim_{\kk}\mathcal W_{\bar G}(N)}{N^2}=\infty.
\]
This contradiction proves that $\trdeg_{\CC(z)}\CC(z)(H,H')=2$.
\end{proof}

\subsection{Algebraic independence of pressure derivatives}\label{sec:log}
For the reduced pressure \(F=\log G\), the previous proposition gives
two algebraically independent derivatives, \(H\) and \(H'\), with
integral coefficients.
The logarithm of a nonconstant integral unit with constant term one develops
denominators divisible by infinitely many primes. We show that algebraic
dependence on the derivatives would instead confine the denominators
to a finite set of primes. The same argument applies to the full pressure
after accounting for its explicit normalization.

Let $\mathbb P$ denote the set of primes, and define
\[
 \mathscr A=\bigcup_{S\subset\mathbb P,\ |S|<\infty}\ZZ[S^{-1}]((z))\subseteq\QQ((z)).
\]
For a given series in this field, one finite set of primes suffices for
all coefficients, although the powers of those primes need not be bounded.
This condition controls which primes occur; the algebraization argument
below instead bounds the size of common denominators.
To see why the Laurent series using only finitely many denominator
primes form a field, take $a\in\mathscr A\setminus\{0\}$, choose a finite
set $S$, and write
\[
 a=z^m a_m(1+v),\qquad a_m\in\ZZ[S^{-1}]\setminus\{0\},\quad v\in z\ZZ[S'^{-1}][[z]],
\]
where $S'$ includes $S$ and the prime divisors of the numerator of
$a_m$. Inversion of the remaining unit gives
\[
 a^{-1}=z^{-m}a_m^{-1}\sum_{j\ge0}(-v)^j\in\ZZ[S'^{-1}]((z)).
\]
Since addition, multiplication, and differentiation all preserve finite prime support, $\mathscr A$ is a differential field.

\begin{lemma}[Relative algebraic closure]\label{lem:rel}
The field $\mathscr A$ is relatively algebraically closed in $\QQ((z))$. Moreover, if $f\in\QQ((z))$ is algebraic over the compositum $\CC\mathscr A$ inside $\CC((z))$, then $f\in\mathscr A$.
\end{lemma}
\begin{proof}
Suppose that $f$ is algebraic over $\mathscr A$. Multiplication by a
suitable power of $z$ lets us assume that $f\in\QQ[[z]]$. By separability,
we can clear a common Laurent monomial to obtain a relation $Q(z,f)=0$
with coefficients in $\ZZ[S^{-1}][[z]]$ for some finite set $S$ and
with $s=Q_Y(z,f)\ne0$. The order of the separant determines how many
coefficients to remove before solving recursively for the tail. Set
$r=\ord_z s$, choose an integer $n>r$, and decompose $f=f_0+z^n v$
with $f_0\in\QQ[z]$ and $\deg f_0<n$. Enlarge $S$ to include the
denominator primes of $f_0$. Taylor expansion around $f$ and $f_0$ gives
\[
 R(z,V)=z^{-n-r}Q(z,f_0+z^n V)\in\ZZ[S^{-1}][[z]][V],
 \qquad R(0,V)=aV+b,
\]
with $a\ne0$. Indeed, setting $R_S=\ZZ[S^{-1}][[z]]$ and noting that $f-f_0\in z^n\QQ[[z]]$, we find
\begin{align*}
 Q_Y(z,f_0)&\equiv Q_Y(z,f)\pmod{z^n},\\
 [V]Q(z,f_0+z^nV)&=z^n Q_Y(z,f_0)\in z^{n+r}R_S\setminus z^{n+r+1}R_S,\\
 [V^j]Q(z,f_0+z^n V)&\in z^{nj}R_S\subseteq z^{n+r+1}R_S\quad(j\ge2).
\end{align*}
Together with $Q(z,f_0+z^n v)=0$, these orders imply that
$Q(z,f_0)\in z^{n+r}R_S$. Enlarge $S$ once more to make $a$ invertible.
Since the constant term in \(z\) of \(R\) is affine in its second
variable, the equation for each coefficient of
$v=\sum_{k\ge0}v_k z^k$ is linear in the next unknown coefficient:
\[
 v_0=-b/a,\qquad v_k=-a^{-1}[z^k]R\left(z,\sum_{i<k}v_i z^i\right)\quad(k\ge1).
\]
By induction, $v_k\in\ZZ[S^{-1}]$ for every $k$, and hence $f=f_0+z^n v\in\mathscr A$.

For the second claim, suppose that $0\ne P(Y)\in(\CC\mathscr A)[Y]$ satisfies $P(f)=0$. Clearing the finitely many denominators in the subring generated by $\CC$ and $\mathscr A$ and selecting a $\QQ$-basis $c_1,\ldots,c_k$ for the finite-dimensional span of the resulting complex constants, we obtain
\begin{align*}
 0&=\sum_{i=1}^k c_i Q_i(f),\qquad Q_i\in\mathscr A[Y],\quad (Q_1,\ldots,Q_k)\ne0,\\
 0&=\sum_{i=1}^k c_i[z^l]Q_i(f)\qquad(l\in\ZZ),\qquad [z^l]Q_i(f)\in\QQ,\\
 [z^l]Q_i(f)&=0\qquad(1\le i\le k,\ l\in\ZZ).
\end{align*}
Hence at least one nonzero polynomial $Q_i$ annihilates $f$ over $\mathscr A$, so the first assertion yields $f\in\mathscr A$.
\end{proof}

\begin{lemma}[Logarithmic separation]\label{lem:log}
If $f\in z\QQ[[z]]\setminus\{0\}$ and $\exp f\in1+z\ZZ[[z]]$, then $f$ is transcendental over $\CC\mathscr A$.
\end{lemma}
\begin{proof}
Set $g=\exp f\in1+z\ZZ[[z]]$. At each prime $p$, reduction modulo \(p\)
identifies the \(p\)-th power with the substitution \(z\mapsto z^p\).
Dividing by the latter unit gives
\[
 g(z)^p=g(z^p)(1+pB_p(z)),\qquad B_p\in z\ZZ_p[[z]].
\]
Taking logarithms yields
\begin{align*}
 pf(z)-f(z^p)&=\log(1+pB_p(z))\\
 &=\sum_{j\ge1}\frac{(-1)^{j-1}p^j}{j}B_p(z)^j\in pz\ZZ_p[[z]],
\end{align*}
because $j-v_p(j)\ge1$. Fix a nonzero coefficient $f_l=[z^l]f\ne0$.
For every prime $p$ dividing neither its numerator nor its denominator,
$v_p(f_l)=0$. Suppose the coefficient valuations of $f$ are bounded below
at such a prime. Their integrality implies that
$v=\min_k v_p([z^k]f)$ is attained, and $f_l$ gives $v\le0$.
Multiplication by \(p\) raises the minimum by one, while substitution by
\(z^p\) preserves it. Writing $\nu_p(a)=\min_k v_p([z^k]a)$ for
series whose valuations are bounded below, we obtain
\[
 \nu_p(pf)=v+1,\quad \nu_p(f(z^p))=v,\quad \nu_p(pf-f(z^p))=v\le0.
\]
This contradicts $\nu_p(pf-f(z^p))\ge1$. Accordingly,
\[
 \inf_{k\ge0} v_p([z^k]f)=-\infty\quad\text{for all but finitely many primes }p.
\]
In particular, $f\notin\mathscr A$, and Lemma~\ref{lem:rel} therefore implies $f\notin(\CC\mathscr A)^{\rm alg}$.
\end{proof}

\begingroup\emergencystretch=5em\relpenalty=0\binoppenalty=0\tolerance=3000
\begin{proof}[Proof of Theorem~\ref{thm:indep}]
For the high-temperature energy, Proposition~\ref{prop:rank2} gives
$\trdeg_K K(H,H')=2$. The assumption \(J\ne0\) in \eqref{eq:defs}
allows us to invert the triangular system formed by the energy relation
and its derivative:
\begin{align*}
 \mathcal U&=-J(3z+(1-z^2)H),&
 \mathcal U'&=-J(3-2zH+(1-z^2)H'),\\
 H&=\frac{-\mathcal U/J-3z}{1-z^2},&
 H'&=\frac{-\mathcal U'/J-3+2zH}{1-z^2}.
\end{align*}
Hence $K(\mathcal U,\mathcal U')=K(H,H')$, which establishes \eqref{eq:rank2}.

For the reduced pressure, Lemma~\ref{lem:log} makes $F$ transcendental
over $\CC\mathscr A$. Since $H,H'$ have integral coefficients,
$K(H,H')\subseteq\CC\mathscr A$, and adjoining \(F\) raises the
transcendence degree by one:
\[
 \trdeg_K K(F,F',F'')=1+\trdeg_K K(H,H')=3.
\]
For the full pressure, the constant and the explicit normalization in
\eqref{eq:defs} are accounted for by $f_P=2(P-\log2)$, a formal power
series with rational coefficients and zero constant term satisfying
\[
 e^{f_P}=\frac{G^2}{(1-z^2)^3}\in1+z\ZZ[[z]].
\]
Lemma~\ref{lem:int} gives $\ord F=4$. Since $\ord\log(1-z^2)=2$,
one has $f_P\ne0$, so Lemma~\ref{lem:log} yields
$P\notin(\CC\mathscr A)^{\mathrm{alg}}$. The first two derivatives
differ from those of the reduced pressure by rational functions of \(z\):
\begin{align*}
 P'&=H+\frac{3z}{1-z^2},\\
 P''&=H'+\frac{3(1+z^2)}{(1-z^2)^2},\\
 K(P',P'')&=K(H,H')\subseteq\CC\mathscr A,\\
 \trdeg_K K(P,P',P'')&=1+\trdeg_K K(H,H')=3.
\end{align*}
The transcendence-degree identities \eqref{eq:rank2}--\eqref{eq:rank3} thus rule out any nonzero polynomial relations among the indicated consecutive jets.
\end{proof}
\endgroup

\subsection{Transcendence over globally meromorphic functions}\label{sec:mer}
Theorem~\ref{thm:mer} tests algebraic relations for each isotropic
high-temperature germ over $\MM=\Mer(\CC)$, embedded in $\CC((z))$ by Laurent
expansion at the origin. For a convergent germ, an algebraic relation over
\(\MM\) gives a finite covering of the plane on which the germ extends
meromorphically. A Green-function estimate on the covering bounds the
leading coefficient at a high-order zero from above. For rational Taylor
coefficients with at most exponentially growing common denominators, that
upper bound conflicts with an arithmetic lower bound if the germ is
transcendental over $\QQ(z)$. Thus
algebraicity over \(\MM\) implies algebraicity over $\QQ(z)$ under that
denominator hypothesis. For the broader context of analytic algebraicity
criteria, see \cite{bostcl}.

\begin{lemma}[Finite-covering realization]\label{lem:cover}
If a convergent germ $f\in\CC[[z]]$ is algebraic over $\MM$, then there exist a connected Riemann surface $S$, a proper holomorphic map $\pi:S\to\CC$ of finite degree, a meromorphic function $\upsilon$ on $S$, and an unramified point $p\in\pi^{-1}(0)$ at which $\upsilon$ has expansion $f$ in the local coordinate $z=\pi$.
\end{lemma}
\begingroup\thinmuskip=2mu\medmuskip=3mu plus 2mu minus 1mu\thickmuskip=4mu plus 3mu
\begin{proof}
Choose a monic irreducible polynomial
\[
 P(z,Y)=Y^n+\sum_{j=0}^{n-1}a_j(z)Y^j,\qquad a_j\in\MM,\qquad P(z,f(z))=0.
\]
Because the base field has characteristic zero, its discriminant $\mathscr D_P$ is nonzero. Define
\[
 \Sigma=\bigcup_j\{z:a_j\text{ has a pole at }z\}\ \cup\ \{z:\mathscr D_P(z)=0\},\qquad
 S^\circ=\{(z,\upsilon):z\in\CC\setminus\Sigma,\ P(z,\upsilon)=0\}.
\]
Since $P_Y(z,\upsilon)\ne0$ throughout $S^\circ$, the implicit-function
theorem gives $n$ locally holomorphic branches. The projection to $z$
is a finite unramified covering, and we use the connected component
corresponding to $f$.

At any $a\in\Sigma$, each cycle of the local monodromy has some length $e\ge1$, and in the local coordinate $z=a+t^e$ the associated branch $\upsilon(t)$ is single-valued on $0<|t|<\varepsilon$. Selecting integers $k_j\ge0$ such that $(z-a)^{k_j}a_j(z)$ is holomorphic at $a$ and setting $k=\max_j k_j$, we obtain from the monic root bound
\begin{align*}
 |\upsilon(t)|&\le 1+\max_j|a_j(a+t^e)|\le C|t|^{-ek},\\
 t^{ek}\upsilon(t)&\in\mathcal O(0<|t|<\varepsilon),\qquad
 \sup_{0<|t|<\varepsilon}|t^{ek}\upsilon(t)|\le C.
\end{align*}
The removable-singularity theorem extends $t^{ek}\upsilon(t)$
holomorphically across $t=0$. Adjoining this point extends
$\upsilon$ meromorphically with $\pi(t)=a+t^e$. Performing the extension
at every cycle and every $a$ produces a Riemann surface $S$ equipped with
a holomorphic map $\pi:S\to\CC$ (compare the construction of a branched
covering from an algebraic relation in \cite[Ch.~I]{farkas}).

Given any closed disk $\overline D_R$, only finitely many points of $\Sigma$ meet a neighborhood of $\overline D_R$. Over small closed coordinate disks centered at those points, the preimage consists of a finite union of closed $t$-disks, whereas over the remaining compact region $\pi$ is an ordinary finite covering. Consequently,
\[
 \pi^{-1}(\overline D_R)\text{ is compact for every }R,
 \qquad \#\pi^{-1}(z)\le n.
\]
The analytic germ $f$ is invariant under local monodromy about the
origin, so its branch has ramification index $e$ equal to one. Hence
$z=\pi$ is a local coordinate at the corresponding point $p$ over zero.
\end{proof}
\endgroup

\begin{lemma}[A Green-function estimate]\label{lem:green}
Let $\pi:S\to\CC$ and $p$ be as in Lemma~\ref{lem:cover}. For every sufficiently large regular radius $R$, let $g_R(q,p)$ denote the positive Dirichlet Green function on $S_R=\pi^{-1}(|z|<R)$, with regular part $r_R$ at $p$ in the coordinate $z=\pi$:
\[
 g_R(q,p)=-\log|\pi(q)|+r_R+o(1).
\]
Then there exist constants $c>0,C$ independent of $R$ such that $r_R\ge c\log R-C$. Moreover, if a function $h$ is holomorphic on a neighborhood of $\overline{S_R}$, bounded in absolute value by $M$ on $\overline{S_R}$, and has leading term $az^k$ at $p$, then $|a|\le M e^{-kr_R}$.
\end{lemma}
\begin{proof}
To compare the Green function on the covering with that on the base
disk, enumerate the fiber over zero as
\[
 \pi^{-1}(0)=\{p_0=p,p_1,\ldots,p_l\},\qquad
 e_i=\ord_{p_i}\pi,\qquad e_0=1.
\]
Select paths $\gamma_i$ joining $p$ to $p_i$ and fix
$R_0>\max_i\max_{q\in\gamma_i}|\pi(q)|$. For all $R>R_0$ the fiber
therefore lies in the component of $S_R$ containing $p$. Any component
$V$ of $S_R$ maps properly and openly into $D_R$, so its image
$\pi(V)$ is both open and closed in $D_R$. It follows that
$V\cap\pi^{-1}(0)\ne\varnothing$ and thus that $S_R$ is
connected. For \(R\) outside the moduli of the critical values,
$\overline{S_R}$ is a compact surface with smooth boundary. On
this domain we use the Dirichlet Green function and Harnack
inequality for Riemann surfaces \cite[Ch.~IV]{farkas}.

For $0<|z|<R$, the fiber sum $\sum_{q\in\pi^{-1}(z)}g_R(q,p)$,
taken with multiplicities, is harmonic away from the critical values
by summing over local inverse branches. At each nonzero critical value
it extends harmonically by boundedness and the removable-singularity
theorem; its limiting value is the sum counted with multiplicities.
It vanishes at $|z|=R$ and equals $-\log|z|+O(1)$ at zero, since $p$
is unramified. Subtracting $\log(R/|z|)$ thus gives a harmonic function
on the disk with zero boundary values. Hence the fiber sum equals
$\log(R/|z|)$. Letting $z\to0$ after adding $\log|z|$ gives
\begin{equation}\label{eq:greenfiber}
 \log R=r_R+\sum_{i=1}^l e_i\,g_R(p_i,p).
\end{equation}
We bound the other terms in \eqref{eq:greenfiber} by the regular part
at \(p\). Fix a small coordinate circle
$C_\varepsilon=\{|z|=\varepsilon\}$ centered at $p$ and a connected,
relatively compact open subset of $S\setminus\{p\}$ containing both
$C_\varepsilon$ and $p_1,\ldots,p_l$. This fixed subset lies in $S_R$ for
all sufficiently large $R$, so positivity and the Harnack inequality
give constants $C_i$ independent of $R$ such that
\begin{align*}
 g_R(p_i,p)&\le C_i g_R(q,p)\qquad(q\in C_\varepsilon),\\
 g_R(p_i,p)&\le \frac{C_i}{2\pi}\int_0^{2\pi}
 g_R(q_\theta,p)\,\dd\theta\\
 &=C_i(r_R-\log\varepsilon).
\end{align*}
Here $q_\theta$ denotes the point on $C_\varepsilon$ with coordinate $z(q_\theta)=\varepsilon e^{\mathrm i\theta}$, and the final equality follows from the mean-value property applied to the function $g_R(q,p)+\log|z(q)|$, which is harmonic at $p$. Inserting this in \eqref{eq:greenfiber} gives
\begin{align*}
 \log R&\le r_R+\sum_{i=1}^l e_i C_i(r_R-\log\varepsilon),\\
 r_R&\ge\frac{\log R+\sum_{i=1}^l e_i C_i\log\varepsilon}{1+\sum_{i=1}^l e_i C_i}
 =c\log R-C,
\end{align*}
where $c=(1+\sum e_i C_i)^{-1}>0$ and $C$ is a fixed constant.

For the leading-coefficient bound, the logarithmic singularity of the
Green function compensates for the zero of $h=az^k+O(z^{k+1})$ at $p$. Consider
\[
 \varphi(q)=\log|h(q)|-\log M+k g_R(q,p).
\]
This function extends subharmonically across all zeros of $h$, including $p$, since
\[
 \lim_{q\to p}\varphi(q)=\log|a|-\log M+kr_R.
\]
At every other zero it takes the value $-\infty$. Because $\varphi|_{\partial S_R}\le0$, the maximum principle yields
\[
 \log|a|-\log M+kr_R\le0\quad\Longrightarrow\quad |a|\le M e^{-kr_R}.
\]
\end{proof}

\begin{proposition}[Arithmetic algebraization]\label{prop:arith}
Let $f=\sum_{n\ge0}a_nz^n\in\QQ[[z]]$ be convergent, and assume that its coefficients through degree $N$ have a common positive integer denominator $d_N\le D^{N+1}$ with fixed $D\ge1$. If $f$ is algebraic over $\MM$, then it is algebraic over $\QQ(z)$.
\end{proposition}
\begin{proof}
We construct integer polynomials whose evaluations along the germ
vanish to high order. The denominator bound gives a lower bound on the
first nonzero coefficient in each evaluation. The Green-function estimate
gives an upper bound, which becomes incompatible with the lower bound
on sufficiently large disks. We choose the degree in $f$ first, then
fix the disk radius, and finally let the degree in $z$ grow.

Suppose toward a contradiction that $f$ is transcendental over $\QQ(z)$, and invoke the covering from Lemma~\ref{lem:cover}. Fix $0<\rho<1$ within the disk of convergence of $f$ and set $A=\rho^{-1}$. For integers $m,n\ge1$, put
\[
 M=(m+1)(n+1),\qquad T=\lfloor M/2\rfloor.
\]
For $0\le i\le n$, $0\le j\le m$, and $0\le l<T$, the integers
\[
 b_{l,i,j}:=d_T^m[z^l](z^i f^j)\in\ZZ
\]
satisfy, by Cauchy's inequality,
\begin{align*}
 |b_{l,i,j}|&\le d_T^m\rho^{-l}\sup_{|z|=\rho}|z^i f(z)^j|\\
 &\le C_mD^{m(T+1)}A^T=C_m D^m(AD^m)^T=:B_T,
\end{align*}
where $C_m\ge1$ is independent of $n,T$.

Let $\mathsf B=(b_{l,i,j})$ denote the integer matrix encoding the $T$ vanishing conditions. Setting $L=\lceil4MB_T\rceil$, the $(L+1)^M$ vectors in $\{0,\ldots,L\}^M$ map into $[-MLB_T,MLB_T]^T\cap\ZZ^T$, so the cardinality of their image satisfies
\begin{align*}
 \#\mathsf B(\{0,\ldots,L\}^M)&\le(2MLB_T+1)^T\\
 &\le(L^2/2+1)^T<(L+1)^{2T}\le(L+1)^M.
\end{align*}
Two distinct vectors therefore have the same image. Their difference
$q\in\ZZ^M\setminus\{0\}$ satisfies $\mathsf Bq=0$ and
$\max|q_{i,j}|\le L$. For the auxiliary polynomial
$Q_n(z,Y)=\sum_{i,j}q_{i,j}z^iY^j$, the bounds on these integral coefficients
and the vanishing conditions give
\begin{align}
 \deg_z Q_n&\le n,\quad \deg_Y Q_n\le m,\quad \ord_z Q_n(z,f)\ge T,\label{eq:aux-ord}\\
 \log\operatorname{ht}(Q_n)&\le\log L\le T(\log A+m\log D)+O_m(\log n).\label{eq:aux-height}
\end{align}
By the transcendence of $f$ over $\QQ(z)$, one has $Q_n(z,f)=az^t+O(z^{t+1})$ for some $a\ne0$ and $t\ge T$. Because $d_t^m a\in\ZZ\setminus\{0\}$, it follows that
\begin{equation}\label{eq:aux-lower}
 |a|\ge d_t^{-m}\ge D^{-m(t+1)}.
\end{equation}

To use the Green-function estimate on the covering, we need a
holomorphic function throughout the compact preimage of the disk.
Select a regular radius $R>1$ such that $\upsilon$ has no pole above
the boundary circle. There are finitely many poles over $|z|\le R$.
For each projected pole $b'$, choose an exponent that clears all
poles above $b'$, accounting for their ramification indices. The
resulting polynomial
\[
 Q_R(z)=z^b\prod_{b'\ne0}(1-z/b')^{m_{b'}},\qquad b\ge0,
\]
satisfies $Q_R(\pi)\upsilon\in\mathcal O(\overline{S_R})$ and $Q_R(z)=z^b(1+O(z))$, where $\mathcal O(\overline{S_R})$ denotes the ring of functions holomorphic on a neighborhood of the compact surface. Define
\begin{align*}
 h_n&=Q_R(\pi)^m Q_n(\pi,\upsilon)\\
 &=\sum_{i,j}q_{i,j}\pi^i Q_R(\pi)^{m-j}(Q_R(\pi)\upsilon)^j,\\
 B_R&=\max\left\{1,\sup_{\overline{S_R}}|Q_R(\pi)|,\sup_{\overline{S_R}}|Q_R(\pi)\upsilon|\right\}.
\end{align*}
Thus $h_n$ is holomorphic on a neighborhood of $\overline{S_R}$
and obeys $\sup |h_n|\le M\operatorname{ht}(Q_n)R^n B_R^m$.
Multiplication by \(Q_R(\pi)^m\) shifts the vanishing order at
\(p\) while preserving the leading coefficient. Applying
Lemma~\ref{lem:green} to the resulting leading term $az^{t+mb}$ and
combining it with \eqref{eq:aux-lower} gives
\[
 D^{-m(t+1)}\le |a|\le M\operatorname{ht}(Q_n)R^n B_R^m e^{-(t+mb)r_R}.
\]
Taking logarithms yields
\begin{align*}
 0&\le \log\operatorname{ht}(Q_n)+n\log R+\log M+m\log B_R\\
 &\quad-t(r_R-m\log D)-mb\,r_R+m\log D.
\end{align*}
Whenever $r_R>m\log D$, applying $t\ge T$, $b\ge0$, and \eqref{eq:aux-height} leads to
\begin{equation}\label{eq:finalineq}
 0\le n\log R+T(\log A+2m\log D-r_R)+O_{R,m}(\log n).
\end{equation}
Recall the lower bound $r_R\ge c\log R-C$ from Lemma~\ref{lem:green}, and choose $m$ so that $\tau c>1$, where $\tau=(m+1)/2$. Then
\[
 \log R+\tau(\log A+2m\log D-r_R)
 \le(1-\tau c)\log R+\tau(\log A+2m\log D+C).
\]
Since the right-hand side diverges to $-\infty$ as $R\to\infty$, we may fix a sufficiently large regular radius $R$ satisfying $r_R>m\log D$ for which the left-hand side is negative. Dividing \eqref{eq:finalineq} by $n$ and letting $n\to\infty$, while using $T/n\to\tau$, we obtain
\[
 0\le\log R+\tau(\log A+2m\log D-r_R)<0.
\]
This contradiction establishes the algebraization claim.
\end{proof}

\begin{proof}[Proof of Theorem~\ref{thm:mer}]
Lemmas~\ref{lem:int} and \ref{lem:analytic} give convergent
high-temperature series with integer coefficients for $G,H$.
They therefore meet the denominator hypothesis of
Proposition~\ref{prop:arith} with $D=1$, which yields
\begin{align*}
 G\in\MM^{\mathrm{alg}}&\Longrightarrow G\in\QQ(z)^{\mathrm{alg}}\Longrightarrow \ell(G)<\infty,\\
 H\in\MM^{\mathrm{alg}}&\Longrightarrow H\in\QQ(z)^{\mathrm{alg}}\Longrightarrow \trdeg_K K(H,H')\le0.
\end{align*}
These conclusions contradict Theorems~\ref{thm:nonhol} and \ref{thm:indep}, respectively.

For either $f=F$ or $f=2(P-\log2)$, the convergent series \(f\) has
rational coefficients, and its exponential $g=e^f\in1+z\ZZ[[z]]$
provides the denominator bound. Indeed,
\begin{align*}
 f'&=g'g^{-1}\in\ZZ[[z]],\\
 n[z^n]f&=[z^{n-1}]f'\in\ZZ\qquad(n\ge1),\\
 L_N[z^n]f&\in\ZZ\qquad(0\le n\le N),\quad L_N=\lcm(1,\ldots,N),\quad L_0=1.
\end{align*}
For every prime $p$ and integer $n\ge1$,
\begin{align*}
 v_p(L_{2n}/L_n)&=\#\{k\ge1:n<p^k\le2n\},\\
 v_p\binom{2n}{n}&=\sum_{k\ge1}\left(\left\lfloor\frac{2n}{p^k}\right\rfloor-2\left\lfloor\frac{n}{p^k}\right\rfloor\right)\\
 &\ge\#\{k\ge1:n<p^k\le2n\}.
\end{align*}
The comparison at each prime gives $L_{2n}/L_n\mid\binom{2n}{n}$,
and therefore $L_{2n}/L_n\le2^{2n}$. Taking the least power
$2^a\ge N$ and iterating this bound gives
\[
 L_N\le L_{2^a}\le\prod_{i=1}^a 2^{2^i}\le 2^{2^{a+1}}\le16^N.
\]
Both series are nonzero by Lemma~\ref{lem:int} and the order
calculation in the proof of Theorem~\ref{thm:indep}. The
exponential denominator bound makes Proposition~\ref{prop:arith}
applicable, giving
\[
 f\in\MM^{\rm alg}\Longrightarrow f\in\QQ(z)^{\rm alg}\subseteq(\CC\mathscr A)^{\rm alg},
\]
which contradicts Lemma~\ref{lem:log}. Thus $F,P\notin\MM^{\rm alg}$.
The remaining observables are linked by the algebraic relations
\[
 H=\frac{-\mathcal U/J-3z}{1-z^2},\qquad G^2=\tfrac14(1-z^2)^3\mathcal Z^2,
\]
which imply that $\mathcal U,\mathcal Z\notin\MM^{\rm alg}$. Finally, both the Gamma function and the Riemann zeta function are meromorphic on $\CC$ \cite[Sections~5.2 and~25.2]{dlmf}; because $\MM$ is closed under differentiation and rational field operations,
\[
 \KK=\CC(z)\langle\Gamma,\zeta\rangle\subseteq\MM,\qquad h\notin\MM^{\rm alg}\Longrightarrow h\notin\KK^{\rm alg}.
\]
This completes the proof.
\end{proof}
\section{Classical modular identities and normalization}\label{app:modular}
The determinant reduction in Section~\ref{sec:determinant} expresses the
square of the reduction modulo two of the normalized isotropic
high-temperature partition function per site in terms of the reduction of
the constant-term series $\Phi$. Here we obtain the product
representation~\eqref{eq:bertin} from Bertin's Mahler-measure formula.
Working in characteristic two, we then derive the eta identity of
Lemma~\ref{lem:eta}, which expresses the two discriminant series used in
Appendix~\ref{sec:modular} in the physical high-temperature coordinate $z$.

\subsection{The Mahler-measure product}

\begin{proof}[Normalization of \eqref{eq:bertin}]
Let $\tau\in\mathrm i\RR_{>0}$ tend to positive imaginary infinity, so that
$s=e^{\pi\mathrm i\tau}$ tends to zero through positive real values. With
$q=s^2$ and $\eta(\tau)=q^{1/24}\Eprod(q)$, Bertin's eta quotient has the
normalization
\begin{align*}
 \left(\frac{\eta(\tau)\eta(6\tau)}{\eta(2\tau)\eta(3\tau)}\right)^6
 &=q^{6(1+6-2-3)/24}\left(\frac{\Eprod(q)\Eprod(q^6)}{\Eprod(q^2)\Eprod(q^3)}\right)^6\\
 &=v(s),\qquad \kappa=v+v^{-1}>6\quad(0<s\ll1).
\end{align*}
On the integration torus, where $X_i=e^{2\pi\mathrm i\theta_i}$, the
simple-cubic step polynomial satisfies $L=\sum_i(X_i+X_i^{-1})\in[-6,6]$.
For the branch $\kappa>6$, expanding the real logarithm and integrating
each Laurent monomial extracts the zero-displacement contribution. Thus
\begin{align*}
 m(L-\kappa)&=\int_{[0,1]^3}\log|L-\kappa|\,\dd^3\theta\\
 &=\log\kappa-\sum_{j\ge1}\frac{\kappa^{-j}}j\int_{[0,1]^3}L^j\,\dd^3\theta\\
 &=\log\kappa-\sum_{j\ge1}\frac{\CT L^j}{j\kappa^j}=\log\kappa+\log\Phi(1/\kappa).
\end{align*}
The bound $6/\kappa<1$ gives uniform absolute convergence on the
integration torus. At this cusp, Bertin's theorem
\cite[Theorem~1.1(1)]{bertin} expresses the same Mahler measure as
\begin{align*}
 m(L-\kappa)&=-\log s+\sum_{n\ge1}\sigma_3(n)\left(\frac{4q^n}n-\frac{16q^{2n}}{2n}+\frac{36q^{3n}}{3n}-\frac{144q^{6n}}{6n}\right)\\
 &=-\log s+\sum_{n\ge1}\frac{\sigma_3(n)}n(4q^n-8q^{2n}+12q^{3n}-24q^{6n}),\\
 \sigma_3(n)&=\sum_{h\mid n}h^3.
\end{align*}
The logarithm of $\Dprod$ has coefficients governed by the same divisor
sum. Substituting $q=s^2$ in Bertin's expression therefore gives
\begin{align*}
 \log\Dprod(q)&=\sum_{k\ge1}k^2\log(1-q^k)=-\sum_{n\ge1}\frac{\sigma_3(n)}n q^n,\\
 \log\kappa+\log\Phi(1/\kappa)
 &=-\log s-4\log\Dprod(s^2)+8\log\Dprod(s^4)\\
 &\quad-12\log\Dprod(s^6)+24\log\Dprod(s^{12}).
\end{align*}
Exponentiation gives \eqref{eq:bertin} for sufficiently small positive
$s$. Multiplication by $s$ makes both sides analytic at zero. Their
Taylor expansions therefore agree, giving the formal identity used in
appendix~\ref{sec:modular}.
\end{proof}

\subsection{The eta identity and its characteristic-two specialization}
\begin{proof}[Proof of Lemma~\ref{lem:eta}]
In the form \cite[Eq.~(17.8.1)]{dlmf}, the Jacobi triple product is an
identity in $\ZZ[Z,Z^{-1}][[q]]$:
\[
 \sum_{k\in\ZZ}(-Z)^k q^{k(k-1)/2}=\prod_{n\ge1}(1-q^n)(1-Zq^{n-1})(1-Z^{-1}q^n).
\]
The factor $1-Z$ is the sole vanishing factor at $Z=1$.
Differentiating at $Z=1$ and pairing the summation indices on the series
side gives
\begin{align*}
 -\Eprod(q)^3&=\sum_{k\in\ZZ}(-1)^k k q^{k(k-1)/2}\\
 &=-\sum_{j\ge0}(-1)^j(2j+1)q^{j(j+1)/2},\\
 \Eprod(q)^3&=\sum_{j\ge0}(-1)^j(2j+1)q^{j(j+1)/2}.
\end{align*}
Differentiation and specialization are coefficientwise in $q$. Upon
reduction modulo two, the coefficient $(-1)^j(2j+1)$ becomes one.
Setting $r=2j+1$ gives the two cubic Euler products and, by Frobenius,
the discriminant series
\begin{align*}
 A&=\Eprod(s)^3=\sum_{r>0,\ r\text{ odd}}s^{(r^2-1)/8},\\
 B&=\Eprod(s^3)^3=\sum_{t>0,\ t\text{ odd}}s^{3(t^2-1)/8},\\
 \Delta(q)&=q\bigl(\Eprod(q)^3\bigr)^8=\sum_{r>0,\ r\text{ odd}}q^{r^2}.
\end{align*}
The exponent of each term in $AB$ depends only on $r^2+3t^2$. To
count the terms that survive in characteristic two, consider the
following involution on pairs of positive odd integers:
\[
 (r,t)\longmapsto
 \begin{cases}
 (|r-3t|/2,(r+t)/2),&r\equiv t\pmod4,\\
 ((r+3t)/2,|r-t|/2),&r\not\equiv t\pmod4.
 \end{cases}
\]
Write $(a,b)$ for the image. The congruences modulo four ensure that
both coordinates are positive odd integers. In the first branch, when
$r>3t$, we have $a-b=-2t\equiv2\pmod4$, so the second branch recovers
\[
 ((a+3b)/2,|a-b|/2)=(r,t).
\]
When $r<3t$, we have $a-b=t-r\equiv0\pmod4$ and the first branch
recovers $(|a-3b|/2,(a+b)/2)=(r,t)$. In the second branch, $r>t$
gives $a-b=2t\equiv2\pmod4$ and $r<t$ gives
$a-b=r+t\equiv0\pmod4$. In each case, applying the branch specified
by the image congruence recovers $(r,t)$. The following identities hold:
\begin{align*}
 (r-3t)^2+3(r+t)^2&=4(r^2+3t^2),\\
 (r+3t)^2+3(r-t)^2&=4(r^2+3t^2).
\end{align*}
They show that the involution preserves $r^2+3t^2$. The fixed-point
condition is $(r+t)/2=t$ (hence $r=t$) in the first branch and
$(r+3t)/2=r$ (hence $r=3t$) in the second. These disjoint fixed sets
contribute the exponents $(r^2-1)/2$ and $(3t^2-1)/2$, respectively.
All other terms occur in pairs and cancel in characteristic two, so
\begin{align*}
 AB&=\sum_{r,t>0\ \mathrm{odd}}s^{(r^2+3t^2-4)/8}\\
 &=\sum_{r>0\ \mathrm{odd}}s^{(r^2-1)/2}
   +\sum_{t>0\ \mathrm{odd}}s^{(3t^2-1)/2}\\
 &=A^4+sB^4.
\end{align*}
The uniformizer~\eqref{eq:zmod} is $z=s(B/A)^4$. Hence
$AB=(1+z)A^4$, which gives $A^3/B=(1+z)^{-1}$ and proves
\eqref{eq:eta}. In the same coordinate the two discriminant series are
\begin{align*}
 \Delta(s)&=sA^8=z(A^3/B)^4=z/(1+z)^4,\\
 \Delta(s^3)&=s^3B^8=z^3(A^3/B)^4=z^3/(1+z)^4.
\end{align*}
After the rational change of coordinate in \eqref{eq:ab}, these two
series give the arguments used in Appendix~\ref{sec:actual}.
\end{proof}
\section{Theta coordinates, Igusa extensions, and local estimates}\label{app:theta}
The arithmetic argument for the isotropic high-temperature series uses
the auxiliary fields defined by the normalized theta series
\eqref{eq:theta}. Working in characteristic two, we use their addition
identities to establish the degree, Galois action, bases, and pole orders
in Proposition~\ref{prop:theta}. The cyclic degree structure is classical
\cite[pp.~103--105]{igusa}; a quadratic recurrence identifies the theta
fields with Igusa's Kummer-coordinate extensions. The different bound for
the theta fields and the local estimate for normalized Hasse derivatives
then enter the pole comparison in Appendix~\ref{sec:weight}.

\subsection{Theta addition and the finite field bases}
\begin{lemma}[Theta addition identities]\label{lem:theta-add}
For $d\ge2$, the normalized theta series satisfy
\begin{align}
 \sum_r u_{m,r}&=1,& \ord_xu_{m,r}&=(r^2-1)/8,\label{eq:sum}\\
 u_{m,r}+u_{m,2d-r}&=u_{m-1,r},&
 u_{m,r}u_{m,2d-r}&=x^{d^2/4}u_{m-1,r-d}^{\,2}.\label{eq:sib}
\end{align}
For adjacent representatives $r,r+2$, write $(r+1)/2=2^v b$ with $b$ odd and set $\ell=m-1-v$; then
\begin{equation}\label{eq:adj}
 u_{m,r}u_{m,r+2}=x^{4^v}\left(u_{\ell,b}^{8\cdot4^v}u_{m,1}^2+u_{\ell,b+2^{\ell-1}}^{8\cdot4^v}u_{m,2d-1}^2\right).
\end{equation}
The same identity holds when every index is multiplied by an odd integer
$c$, with the rational prefactor $x^{4^v}$ unchanged.
\end{lemma}
\begin{proof}
Partition the positive odd integers into classes modulo $M$ up to sign
to obtain the total sum. Reducing the modulus to $M/2$ joins the two
classes in a sibling sum, and the least square in each class determines
the order. For the product identities, use the change of variables
$(a,b')\mapsto((a+b')/2,(a-b')/2)$ in the double theta sum. When
$a=r+Mi$ and $b'=s+Mj$, the indices $i+j$ and $i-j$ have the same
parity. Splitting the sum according to that parity gives, for odd $r,s$,
\begin{align*}
 \Theta_{m,r}\Theta_{m,s}&=
 \Theta_{m,(r+s)/2}^2\Theta_{m,(r-s)/2}^2\\
 &\quad+\Theta_{m,(r+s)/2+M/2}^2\Theta_{m,(r-s)/2+M/2}^2.
\end{align*}
Here even-indexed theta sums are defined in the same manner without
extracting the normalized eighth root. Set $s=2d-r$. Using
$\Theta_{m,3d}=\Theta_{m,d}=\Delta^{d^2}$ and the partition modulo $2d$
then gives
\begin{align*}
 \Theta_{m,r}\Theta_{m,2d-r}
 &=\Delta^{2d^2}(\Theta_{m,r-d}+\Theta_{m,r+d})^2\\
 &=\Delta^{2d^2}\Theta_{m-1,r-d}^2,\\
 (u_{m,r}u_{m,2d-r})^8
 &=x^{2d^2}u_{m-1,r-d}^{16}.
\end{align*}
Taking eighth roots gives \eqref{eq:sib}. For $s=r+2$, we have $r+1=2^{v+1}b$ and $M=2^{v+1}2^\ell$, whence
\begin{align*}
 \Theta_{m,r+1}&=\Theta_{\ell,b}^{4^{v+1}},\\
 \Theta_{m,r+1+M/2}&=\Theta_{\ell,b+2^{\ell-1}}^{4^{v+1}},\\
 \Theta_{m,r}\Theta_{m,r+2}
 &=\Theta_{\ell,b}^{2\cdot4^{v+1}}\Theta_{m,1}^2
   +\Theta_{\ell,b+2^{\ell-1}}^{2\cdot4^{v+1}}\Theta_{m,2d-1}^2.
\end{align*}
Substituting $\Theta_{i,j}=x u_{i,j}^8$ for these odd indices and
dividing by $x^2$ yields
\begin{align*}
 (u_{m,r}u_{m,r+2})^8&=x^{8\cdot4^v}\bigl(
 u_{\ell,b}^{64\cdot4^v}u_{m,1}^{16}\\
 &\qquad+u_{\ell,b+2^{\ell-1}}^{64\cdot4^v}u_{m,2d-1}^{16}\bigr).
\end{align*}
The injectivity of Frobenius gives \eqref{eq:adj}. For any odd
integer $c$, the corresponding midpoints are $c(r+1)$ and $-c$.
The congruence $cM/2\equiv M/2\pmod M$ preserves the half-modulus
shift, and the factor $2^{v+1}$ is unchanged. The same calculation
therefore yields the multiplied-index identity.
\end{proof}

\begin{proof}[Proof of Proposition~\ref{prop:theta}]
The sibling identities reduce the degree calculation at each level to
one quadratic. Beyond the first level, a trace to the preceding field
detects its nonzero Artin--Schreier class. Once the degree doubles, the
last involution establishes linear independence, and multiplication of
residue indices describes the full Galois action.

We proceed by induction on $d$. By \eqref{eq:sib}, $K_{d/2}\subseteq K_d$.
Let $p=u_{m-1,1}$ and $b=u_{m-1,d-1}$, both with value $1$ when $d=2$.
For the first pair of siblings, the relations
\begin{align*}
 u_{m,2d-1}&=p+u_{m,1},\\
 u_{m,1}^2+p u_{m,1}+x^{d^2/4}b^2&=0
\end{align*}
hold. Because $\ell\le m-1$ in \eqref{eq:adj}, its right-hand side lies
in $K_{d/2}(u_{m,1})$. Dividing by $u_{m,r}\ne0$ recovers
$u_{m,r+2}$ from $u_{m,r}$ successively for $r=1,3,\ldots,2d-3$.
Thus one theta element generates the extension at this level:
\[
 K_d=K_{d/2}(u_{m,1}),\qquad [K_d:K_{d/2}]\le2.
\]
When $d=2$, the defining polynomial is $T^2+T+x$. A rational root
would satisfy $h^2+h=x$. At infinity any pole of $h^2+h$ has even
order, whereas $x$ has pole order one. Hence $[K_2:K_1]=2$.

For $d\ge4$, set $p=u_{m-1,1}$, $b=u_{m-1,d-1}$, $g=u_{m-2,1}$, and $h=u_{m-2,d/2-1}$, so that $p+b=g$ and $pb=x^{d^2/16}h^2$. Writing $\wp(h_0)=h_0^2+h_0$ and dividing the defining quadratic by $p^2$, we obtain
\[
 \wp(u_{m,1}/p)=x^{d^2/4}(b/p)^2=c_0^2,\qquad c_0=x^{d^2/8}b/p.
\]
Because $c_0^2+c_0=\wp(c_0)$, we have $[c_0^2]=[c_0]$ in $K_{d/2}/\wp(K_{d/2})$. Let $\iota$ interchange $p,b$ in the preceding quadratic extension; then
\begin{align*}
 \Tr_{K_{d/2}/K_{d/4}}(c_0)
 &=x^{d^2/8}\left(\frac bp+\frac pb\right)\\
 &=x^{d^2/8}\frac{(p+b)^2}{pb}
 =x^{d^2/16}\left(\frac gh\right)^2.
\end{align*}
For $r_0=d/2-1$, the lower-level sibling sum is $h$ and the sibling
product is $x^{d^2/16}g^2$, giving
\[
 \wp(u_{m-1,r_0}/h)=x^{d^2/16}(g/h)^2.
\]
The inductive Galois action carries index $1$ to $r_0$, so this sibling
quadratic is irreducible over $K_{d/4}$. If $c_0=\wp(v_0)$, then
\[
 \Tr(c_0)=\Tr(v_0^2)+\Tr(v_0)=\wp(\Tr v_0),
\]
contradicting that irreducibility. Consequently, $[c_0]\ne0$,
$[K_d:K_{d/2}]=2$, and $[K_d:K_1]=2(d/2)=d$. For every odd $r$, the
inductive Galois action on $K_{d/2}$ also transports the defining sibling
quadratic for index $1$ to that for index $r$: multiplication by $r$
sends $1-d$ to $r-d$ modulo $2d$. All of these sibling quadratics are
therefore irreducible.

The last involution $\iota_d$ exchanges the two roots of each sibling quadratic. Set $I=\{r:1\le r<d,\ r\text{ odd}\}$. Given $a_r,b_r\in K_1$, applying $1+\iota_d$ to a linear relation
\[
 \sum_{r\in I}(a_r u_{m,r}+b_r u_{m,2d-r})=0
\]
yields
\[
 \sum_{r\in I}(a_r+b_r)u_{m-1,r}=0.
\]
The inductive basis hypothesis gives $a_r=b_r$. Substitution in
the original relation reduces it to $\sum_{r\in I}a_ru_{m-1,r}=0$,
so $a_r=b_r=0$ for all $r$. The $d$ linearly independent theta
elements therefore form a $K_1$-basis.

For each odd $c$, let $\sigma_c$ denote the lower-level automorphism
acting by $u_{m-1,r}\mapsto u_{m-1,cr}$. Because
$cd\equiv d\pmod{2d}$, the transformed defining polynomial is
\[
 T^2+u_{m-1,c}T+x^{d^2/4}u_{m-1,c-d}^2,
\]
whose two roots are $u_{m,c}$ and $u_{m,2d-c}$. Hence $\sigma_c$ extends to $K_d$ via $u_{m,1}\mapsto u_{m,c}$, and the sibling equation yields
\[
 \sigma_c(u_{m,2d-1})=u_{m-1,c}+u_{m,c}=u_{m,2d-c}=u_{m,c(2d-1)}.
\]
Proceeding successively through odd $r$, applying $\sigma_c$ to \eqref{eq:adj} and dividing by the nonzero image of $u_{m,r}$ gives $\sigma_c(u_{m,r+2})=u_{m,c(r+2)}$, so that
\[
 \sigma_c(u_{m,r})=u_{m,cr},\qquad \sigma_c\sigma_{c'}=\sigma_{cc'}.
\]
Distinct residue classes modulo $4d$ up to sign carry $u_{m,1}$ to
distinct basis elements. The resulting homomorphism from the group of
such classes to $\operatorname{Aut}(K_d/K_1)$ is therefore injective;
its domain has order $d=[K_d:K_1]$, so it is an isomorphism. Finally,
$v_2(5-1)=2$ together with
\[
 v_2(5^{2^{a+1}}-1)=v_2(5^{2^a}-1)+v_2(5^{2^a}+1)=a+3
\]
shows that the class of $5$ has order $d$ modulo $4d$ up to sign, and these actions are compatible with reduction of the modulus.

The monic sibling quadratics give integrality by induction, and their
constant terms determine the total product. With $P_d=\prod_r u_{m,r}$,
we have
\begin{align*}
 P_d&=x^{(d/2)d^2/4}P_{d/2}^2=x^{d^3/8}P_{d/2}^2,\\
 P_d&=x^{d^3/8+2(d/2)((d/2)^2-1)/6}=x^{d(d^2-1)/6}.
\end{align*}
For the pole orders, put $p_{d/2}=((d/2)^2-1)/6$; the quadratic $T^2+AT+B$ associated with a sibling pair then satisfies
\[
 \pole(A)=p_{d/2},\qquad \pole(B)=d^2/4+2p_{d/2}=(d^2-1)/3.
\]
The maximal pole must occur in at least two terms of the quadratic.
Since $2\pole(A)<\pole(B)$, it follows that $2\pole(T)=\pole(B)$,
forcing $\pole(T)=(d^2-1)/6$ at every place above infinity.
The initial value is $P_1=u_{2,1}=1$.
\end{proof}

\subsection{Different exponents in the theta tower}
\begin{proof}[Auxiliary ramification and different bound in Lemma~\ref{lem:diff}]
When $d=1$, we have $K_1=\kk(x)$ and $\delta_1=0$.
For $d\ge2$, the initial quadratic has equation $w^2+w=x$.
Its parameter satisfies $\pole_\infty(x)=1$, so the extension is
totally ramified at infinity by \cite[Proposition~3.7.8]{stichtenoth}.
At each higher level, the inertia group surjects onto the inertia
group $C_2$ of the initial quadratic. A subgroup of $C_d$ with this
image is the whole group, giving
\[
 e_\infty(K_d/\kk(x))=d,\qquad f_\infty=1.
\]
At any finite place $P$ not lying above zero, integrality together with
\eqref{eq:thetaprod} yields
\[
 v_P(u_{m,r})\ge0,\qquad \sum_r v_P(u_{m,r})=0,\qquad v_P(u_{m,r})=0.
\]
The minimal polynomial $T^2+u_{m-1,1}T+x^{d^2/4}u_{m-1,d-1}^2$
therefore has a unit derivative at these places, and the different
exponent vanishes at each quadratic step
\cite[Corollary~3.5.11]{stichtenoth}. At zero, the explicit theta
branches place the image of every embedding inside $\kk((x))$. Every
local factor has degree one, so zero splits completely.

A second choice of generator gives a recurrence suited to estimating
the different at infinity. For $d\ge2$ and $M=4d$, define
\[
 X_m=q\Eprod(q^M)^6\left(\frac{B_{M,2d-1}(q)}{B_{M,1}(q)}\right)^2.
\]
Combining \eqref{eq:triple} with $x=q\Eprod(q)^{24}$ gives
\[
 X_m^{d/2}=x^{d^2/2}\frac{u_{m,1}}{u_{m,2d-1}}.
\]
The displayed power is dyadic, so the ratio relation makes $X_m$ purely
inseparable over the theta field. Since $X_m$ lies in the formal Laurent
field, Lemma~\ref{lem:sep} gives $X_m\in K_d$. The same relation and the
common pole order of the theta elements give normalized pole order $d$
for $X_m$.
If the last involution fixed $X_m$, the ratio relation would force
\[
 u_{m,1}/u_{m,2d-1}=u_{m,2d-1}/u_{m,1}\quad\Longrightarrow\quad u_{m,1}=u_{m,2d-1},
\]
contradicting the linear independence of the theta basis.
Thus $X_m\notin K_{d/2}$. Writing $X_m^\iota$ for its image under the
last involution, we obtain the norm from the same ratio formula:
\[
 (X_mX_m^\iota)^{d/2}=x^{d^2},\qquad X_mX_m^\iota=x^{2d}.
\]
For $d\ge4$, set $a=u_{m,1}$, $b=u_{m,2d-1}$, $p=u_{m-1,1}$, and
$q=u_{m-1,d-1}$. Since $a+b=p$ and $ab=x^{d^2/4}q^2$, the sum of
conjugates satisfies
\begin{align*}
 (X_m+X_m^\iota)^{d/2}&=x^{d^2/2}(a/b+b/a)\\
 &=x^{d^2/2}\frac{p^2}{x^{d^2/4}q^2}\\
 &=\bigl(x^{d^2/8}p/q\bigr)^2=X_{m-1}^{d/2}.
\end{align*}
It follows that $X_m+X_m^\iota=X_{m-1}$, giving the defining equation
\[
 X_m^2+X_{m-1}X_m+x^{2d}=0,\qquad
 \wp(X_m/X_{m-1})=(x^d/X_{m-1})^2.
\]
At the first level, $d=2$, the ratio relation gives
$X_3=xu_{3,1}^2$. The Artin--Schreier parameter $x$ has pole order
one, so \cite[Proposition~3.7.8]{stichtenoth} yields $\delta_2=2$.
When $d\ge4$, the equality $[a^2]=[a]$ modulo $\wp(K_{d/2})$
lets us represent the Artin--Schreier class by $x^d/X_{m-1}$.
Its pole order in the integral valuation of $K_{d/2}$ is
\[
 \frac d2\left(d-\frac d2\right)=\frac{d^2}4.
\]
A quadratic Artin--Schreier extension defined by a parameter of pole
order $h>0$ at a place with perfect residue field satisfies
$\delta\le h+1$ there. For odd $h$ this follows from
\cite[Proposition~3.7.8]{stichtenoth}. For even $h$, choose an element $b$
with pole order $h/2$ whose squared leading coefficient matches that of
the parameter; this is possible because the residue field is perfect.
Subtracting $\wp(b)$ strictly lowers the pole order. Repeating the
reduction gives a parameter of odd pole order less than $h$, or an
integral parameter, in which case the place is unramified by the same
proposition. The residue field at the infinite place of $K_{d/2}$ is
$\kk$, hence perfect. Transitivity of the different and induction
therefore give
\begin{align*}
 \delta_d&\le2\delta_{d/2}+\frac{d^2}{4}+1\\
 &\le 2\frac{(d/2)^2+d/2-2}{2}+\frac{d^2}{4}+1
 =\frac{d^2+d-2}{2}.
\end{align*}
The base values $\delta_1=0$ and $\delta_2=2$ complete the
induction for the auxiliary bound \eqref{eq:diff}.
\end{proof}

\subsection{Identification with the classical Igusa tower}
Igusa's characteristic-two Kummer-coordinate extensions have separable
degree $2^{m-2}$ for $m\ge2$, and their separable subextensions are cyclic
Galois extensions of that degree
\cite[pp.~103--105]{igusa}. In the parameter $x=j^{-1}$, multiplying
both affine coordinates by $x$ transforms his curve
$Y^2+XY=j^{-1}X^3+j$ into
\[
 E:\quad Y^2+XY=X^3+x,\qquad j(E)=x^{-1}.
\]
For a point $P=(X,Y)$ with $X\ne0$ and tangent slope $\lambda=X+Y/X$, the duplication formula in these coordinates reads
\begin{align*}
 X([2]P)&=\lambda^2+\lambda\\
 &=X^2+Y^2/X^2+X+Y/X\\
 &=X^2+x/X^2.
\end{align*}
Choose compatible geometric points $P_m$ of exact order $2^m$ satisfying
$[2]P_m=P_{m-1}$, and set $T_m=X(P_m)^{2^m}$. The unique nonzero
geometric point of order two has $X$-coordinate zero, so $T_2=x$. For
$m\ge3$, the duplication formula gives
\begin{align*}
 T_{m-1}&=\bigl(X(P_m)^2+x/X(P_m)^2\bigr)^{2^{m-1}}
 =T_m+x^{2^{m-1}}/T_m,\\
 T_m^2+T_{m-1}T_m+x^{2^{m-1}}&=0.
\end{align*}
With $X_2:=x$, the elements $X_m$ constructed above satisfy the same
recurrence: $X_3=xu_{3,1}^2$ and $u_{3,1}^2+u_{3,1}=x$ together give
$X_3^2+xX_3+x^4=0$. Let $Q$ denote the nonzero geometric point of order
two. For $m\ge3$, the two geometric preimages of $P_{m-1}$ are $P_m$
and $P_m+Q$. If their first coordinates coincided, then $P_m+Q=-P_m$
and hence
\[
 2P_m=Q,
\]
contradicting the fact that $P_{m-1}$ has order $2^{m-1}\ge4$. The
$2^m$th powers of their first coordinates are therefore distinct and
are precisely the two roots of the displayed quadratic. Inductively
choose the compatible preimage with $T_m=X_m$ and set $d=2^{m-2}$ for
$m\ge3$. Since $X_m\notin K_{d/2}$ and $K_d$ is cyclic of degree $d$,
we deduce that
\[
 \kk(x)(T_m)=\kk(x)(X_m)=K_{2^{m-2}}.
\]
The recurrence thus identifies the auxiliary theta tower with the
separable Kummer tower of \cite{igusa}. Proposition~\ref{prop:actual}
supplies the link to the Ising model by recovering the base-changed
fields from the reductions modulo two of the normalized Hasse
derivatives of the normalized partition function per site.

\subsection{Normalized local Hasse estimates}
\begin{proof}[Proof of Lemma~\ref{lem:local}]
The valuation of the linear term in the normalized change of
coordinates controls the denominators in its inverse. We compute
that valuation from the different, then estimate the Taylor
coefficients after substituting the inverse.

Choose a uniformizer $t$ of the extension and write
$w=1/x=t^e\epsilon(t)$, where $\epsilon$ is a unit in the
complete local ring. Define
\[
 B(T)=\frac{w(t(1+T))}{w(t)}-1=\sum_{i\ge1}b_iT^i.
\]
To apply the different formula, pass to the unramified subextension
sharing the residue field of the given extension. Its different
vanishes, and the minimal polynomial $Q(T)$ of $t$ over this subextension
is Eisenstein. Write $w=W(t)$, where $W(T)=T^e\epsilon(T)$ over the
residue field. Division in the complete power-series ring by the monic
Eisenstein polynomial $Q(T)$ yields
\[
 W(T)-w=A(T)Q(T)+R(T),\qquad \deg_T R<e.
\]
Reducing $T^n$ modulo $Q(T)$ introduces a factor of $w$ each time
the degree decreases by at most $e$. The truncated remainders
therefore converge $w$-adically. The monic division terms originating
from degree $n$ have $(w,T)$-adic order at least
$\lfloor n/e\rfloor-1$, so the quotients converge in the
$(w,T)$-adic topology. Evaluating at $T=t$ gives $R(t)=0$,
whence $R=0$ by minimality. Modulo $w$, we have $Q(T)\equiv T^e$ and
$W(T)=T^e\epsilon(T)$, so $A(T)\equiv\epsilon(T)\pmod w$ is a unit.
Therefore,
\begin{align*}
 W'(t)&=A(t)Q_T(t),\\
 \delta&=v(Q_T(t))=v(W'(t))=v(\dd w/\dd t),
\end{align*}
by the different formula \cite[Theorem~3.5.10 and Proposition~3.5.12]{stichtenoth}
and transitivity of the different \cite[Corollary~3.4.12]{stichtenoth},
while the inequality $\delta\ge e-1$ follows from
\cite[Theorem~3.5.1]{stichtenoth}. Consequently,
\[
 v(b_i)\ge0,\qquad b_1=\frac{t}{w}\frac{\dd w}{\dd t},\qquad
 v(b_1)=1-e+\delta=\eta\ge0.
\]
Let $C(S)=\sum_{n\ge1}c_nS^n$ be the compositional inverse
satisfying $B(C(S))=S$. Comparing coefficients gives a recursion in
which each coefficient depends on those of smaller index:
\begin{align*}
 c_1&=b_1^{-1},\\
 c_n&=-b_1^{-1}\sum_{i=2}^n b_i
 \sum_{\substack{n_1+\cdots+n_i=n\\ n_j\ge1}}c_{n_1}\cdots c_{n_i}.
\end{align*}
If $v(c_j)\ge-(2j-1)\eta$ for all $j<n$, then each summand in the
latter expression satisfies
\[
 v(b_1^{-1}b_i c_{n_1}\cdots c_{n_i})
 \ge-\eta-\sum_{k=1}^i(2n_k-1)\eta=-(2n-i+1)\eta\ge-(2n-1)\eta.
\]
By induction, the bound therefore holds for all $n$. For any $h=t^a\epsilon_h(t)\ne0$ with $a\in\ZZ$ and $\epsilon_h$ a unit, write
\[
 \frac{h(t(1+T))}{h(t)}=\sum_{i\ge0}h_iT^i,\qquad v(h_i)\ge0.
\]
Substitution yields
\begin{align*}
 \sum_{j\ge0} w^j\frac{D_w^{[j]}h}{h}S^j&=\sum_{i\ge0}h_i C(S)^i,\\
 v\left([S^j]\sum_i h_i C(S)^i\right)&\ge\min_{1\le i\le j}(-(2j-i)\eta)\ge-(2j-1)\eta.
\end{align*}
For a function algebraic over the rational field, local inversion gives
the same Taylor homomorphism as the rational-coordinate Hasse
construction: both take the same value at zero and solve the same
separable minimal-polynomial equation coefficient by coefficient. Under
the normalized increment $x\mapsto x(1+Z)$, the corresponding parameter
$S=(1+Z)^{-1}-1\in Z\kk[[Z]]$ has integral coefficients and order one,
whence
\[
 v\left([Z^j]\frac{h(x(1+Z))}{h(x)}\right)\ge\min_{1\le i\le j}(-(2i-1)\eta)=-(2j-1)\eta,
\]
which is \eqref{eq:local}.
\end{proof}

\addtocontents{toc}{\protect\setcounter{tocdepth}{2}}

\end{document}